\documentclass[11pt]{article}
\usepackage[a4paper,margin=1in]{geometry}
\usepackage[T1]{fontenc}
\usepackage{lmodern}
\usepackage{microtype}
\usepackage{amsmath,amssymb,amsthm,mathtools}
\usepackage{enumitem}
\usepackage{booktabs,tabularx,longtable,array}
\usepackage{xcolor}
\usepackage{tikz}
\usepackage{listings}
\usetikzlibrary{arrows.meta,positioning,calc,patterns,shapes.geometric}
\usepackage[colorlinks,linkcolor=blue!50!black,citecolor=blue!50!black,urlcolor=blue!50!black]{hyperref}
\usepackage[capitalise,noabbrev]{cleveref}

\newtheorem{theorem}{Theorem}[section]
\newtheorem{lemma}[theorem]{Lemma}
\newtheorem{proposition}[theorem]{Proposition}
\newtheorem{corollary}[theorem]{Corollary}
\theoremstyle{definition}
\newtheorem{definition}[theorem]{Definition}
\newtheorem{example}[theorem]{Example}
\theoremstyle{remark}

\AddToHook{env/lemma/begin}{\crefalias{theorem}{lemma}}
\AddToHook{env/proposition/begin}{\crefalias{theorem}{proposition}}
\AddToHook{env/corollary/begin}{\crefalias{theorem}{corollary}}
\AddToHook{env/definition/begin}{\crefalias{theorem}{definition}}
\AddToHook{env/example/begin}{\crefalias{theorem}{example}}
\AddToHook{env/remark/begin}{\crefalias{theorem}{remark}}
\numberwithin{equation}{section}
\setlist[enumerate]{label=\textup{(\roman*)},leftmargin=2.2em}
\setlist[itemize]{leftmargin=1.6em}

\newcommand{\R}{\mathbb{R}}

\newcommand{\EFXo}{\textup{EFX}\ensuremath{_0}}
\newcommand{\tr}[2]{V^{-}_{#1}(#2)}          
\newcommand{\pos}[1]{(#1)^{+}}
\newcommand{\ceil}[1]{\lceil #1\rceil}
\newcommand{\cceil}[1]{\lceil #1\rceil^{+}}
\newcommand{\bx}{\bar x}
\newcommand{\by}{\bar y}
\newcommand{\Cone}{\mathrm{C}_1}
\newcommand{\Conem}{\mathrm{C}_1^{-}}
\newcommand{\Ctwo}{\mathrm{C}_2}
\newcommand{\lean}[1]{\texttt{\small #1}}
\newcommand{\step}[1]{\medskip\noindent\textbf{#1}\ }
\newenvironment{proofof}[1]{\begin{proof}[Proof of #1]}{\end{proof}}

\title{EFX Allocations Exist for Three Types of Goods}
\author{Linwei Song\\ \small University of New South Wales (UNSW Sydney)\\ \small\href{mailto:linwei.song@student.unsw.edu.au}{\texttt{linwei.song@student.unsw.edu.au}}}
\date{December 2026}

\hypersetup{pdftitle={EFX Allocations Exist for Three Types of Goods},pdfauthor={Linwei Song},
  pdfsubject={Fair division of indivisible goods},
  pdfkeywords={EFX, envy-freeness up to any good, fair division, additive valuations, Lean 4, formal verification}}

\begin{document}
\maketitle
\begin{abstract}
We study the allocation of indivisible goods among agents with additive valuations under envy-freeness up to any
good (EFX). Whether complete EFX allocations always exist is open already for four agents. Gorantla, Marwaha and
Velusamy (SODA 2023) proved existence for any number of agents when there are at most two types of goods, and asked
about three or more types. We settle the case of three types: for every number of agents, every multiplicity of each
type and all nonnegative additive valuations there is a complete allocation in which envy disappears after the removal
of any single good, even one of value zero to the envious agent (\EFXo). To the best of our knowledge this is the
first such result for three types and arbitrarily many agents. For additive chores, in contrast, He and Tao recently
gave instances with three types and no EFX allocation for every $n\ge4$.

In the proof two types carry prices, the scarce third type acts as a token, and a common clock tells each agent when to
take the next good. In the relevant price range every state of this process is \EFXo, so it suffices to find a price
at which both priced types run out together. If there is none, then at a critical price the type that runs out first
changes, because one agent switches type or two agents exchange a token. We resolve these events by inserting the
leftover goods one at a time, using envy-cycle elimination and a covering lemma. The result is existential; we make no
claim about efficient computation.

The theorem is formalized in Lean~4 using only the standard axioms. The proof and its formalization were produced by an
AI system (Claude, Anthropic); we describe its role in detail.
\end{abstract}

\tableofcontents
\section{Introduction}\label{sec:intro}

\subsection{The problem and the result}

A set of indivisible goods is to be divided among $n$ agents. Every agent has a nonnegative value for every good, and
values add up over the goods of a bundle. An allocation is \emph{envy-free up to any good} (EFX) if, whenever an agent
prefers the bundle of somebody else to her own, this preference disappears as soon as a single good, no matter which
one, is removed from the other bundle. The notion was introduced by Caragiannis et al.~\cite{CKMPSW19}, who
left open whether an EFX allocation that hands out all the goods always exists. For additive valuations this is known for
three agents~\cite{CGM24} and for any number of agents with at most three different valuations~\cite{HGNV25}; for four
agents with arbitrary additive valuations it is open.

This paper is about a restriction on the goods instead of the agents. The goods are of $t$ \emph{types}, and goods of
the same type are identical for everybody. Think of a stock of apples, a stock of pears and a stock of plums: each
agent has her own three prices in mind, and there may be any number of each fruit. Gorantla, Marwaha and
Velusamy~\cite{GMV23} introduced this model, proved that complete EFX allocations exist for $t\le 2$ and any number of
agents, and asked: ``Do complete EFX allocations exist for $t\ge3$ when agents have additive valuations?'' We answer
this question for $t=3$.

\begin{theorem}[Main theorem]\label{thm:main}
Let $n\ge1$ agents have additive nonnegative valuations on a finite set of goods of three types, with any number of
goods of each type. Then there is an allocation of all the goods that is \EFXo: for all agents $i\ne j$ and every good
$g$ in the bundle $A_j$ of agent $j$,
\[ v_i(A_j\setminus\{g\})\le v_i(A_i). \]
\end{theorem}

The subscript in \EFXo{} emphasizes that $g$ may be any good of $A_j$, including one of value zero to agent~$i$; this
is the strong form of the definition used by Plaut and Roughgarden~\cite{PR20}. The definition
in~\cite{CKMPSW19} only considers goods with $v_i(g)>0$, so \EFXo{} implies EFX in either convention.

Three types are a natural place to look at. For additive \emph{chores} (items that everybody dislikes), complete EFX
allocations exist for two types~\cite{ALRS23}, but He and Tao~\cite{HT26} recently constructed, for every $n\ge4$,
instances with only three types of chores and two types of agents that have no EFX allocation. \Cref{thm:main} shows
that the picture for goods is different at exactly this point.

\subsection{The idea of the proof}\label{sec:idea}

We describe the proof informally; all notions are defined precisely later.

\paragraph{Prices and clocks.}
By removing rounds in which everybody receives a favourite good, we may assume that one type, called $a$, is
\emph{contested}: more agents like it best than there are goods of it. So a good $a$ is a scarce prize, and nobody
will receive two of them. The other two types are given prices: a good $b$ costs $1$ and a good $c$ costs $E$. At these
prices each agent has a preferred type among $b$ and $c$, the one that gives her more value per unit of money. Let
$T$ be the number of goods $a$. The $T$ agents who are willing to pay most for a good $a$ receive one each, as a
\emph{token}, and $D$ denotes the price at which exactly $T$ agents still want it. Now start a clock. An agent without
a token buys the next good of her preferred type as soon as the money spent so far is at most the time on the clock. An
agent with a token has already spent $D$, so she pauses until time $D$ and then does the same.

At any time all agents have spent about the same amount, everybody has spent it well, and the last good of every bundle
was bought recently. This makes the allocation \EFXo{} at any time and for (almost) any price~$E$
(\cref{lem:level}). The only problem is to use up all the goods: the clock hands out goods $b$ and $c$ at certain rates,
and the two stocks need not run out at the same time.

\paragraph{Changing the price.}
If $c$ runs out first, then $c$ is too cheap, and we raise $E$. If at some price both stocks run out together, we are
done. Otherwise there is a critical price at which the type that runs out first jumps from $c$ to $b$. The timetable
depends continuously on $E$ except when an agent changes her preferred type, or when an agent with a token and an agent
without one change roles. So at the critical price there are two timetables that differ only for one agent or for two
agents; under the first one $c$ runs out first, under the second one $b$ does.

\begin{figure}[t]
\centering
\begin{tikzpicture}[x=1.55cm,y=0.62cm,>=Stealth]
 \draw[->] (-0.4,0) -- (6.6,0) node[right,font=\small] {scale $e$ (price minus $t$)};
 \foreach \x/\l in {0/{$X_0$},0.8/{$X_1$},2.5/{$X_2$},3.1/{$X_3$},5.2/{$Y$}}
  {\fill (\x,0) circle (2pt); \node[below,font=\small] at (\x,-0.15) {\l};}
 \draw[very thick,blue!60!black,|-|] (0,1) -- (1,1); \node[font=\scriptsize,above] at (0.5,1) {$q_{X_0}=1$};
 \draw[very thick,blue!60!black,|-|] (0.8,2.1) -- (2.8,2.1); \node[font=\scriptsize,above] at (1.8,2.1) {$q_{X_1}=2$};
 \draw[very thick,blue!60!black,|-|] (2.5,1) -- (3.5,1); \node[font=\scriptsize,above] at (3.0,1) {$q_{X_2}=1$};
 \draw[very thick,blue!60!black,|-|] (3.1,3.2) -- (6.1,3.2); \node[font=\scriptsize,above] at (4.6,3.2) {$q_{X_3}=3$};
 \draw[dashed] (0,-0.1) -- (0,4.2); \draw[dashed] (5.2,-0.1) -- (5.2,4.2);
 \draw[<->,thick,red!65!black] (0,4.1) -- (5.2,4.1);
 \node[font=\small,red!55!black,fill=white,inner sep=1.5pt] at (2.3,4.1) {must be covered};
\end{tikzpicture}
\caption{The covering lemma (schematic). Each bundle $X$ that has received $q_X$ goods covers an interval of length $q_X$ that starts
at $e_X$. If the procedure is stuck and $Y$ is the cheapest source, the whole interval from $e_{X_0}$ to $e_Y$ is covered.}
\label{fig:cover}
\end{figure}
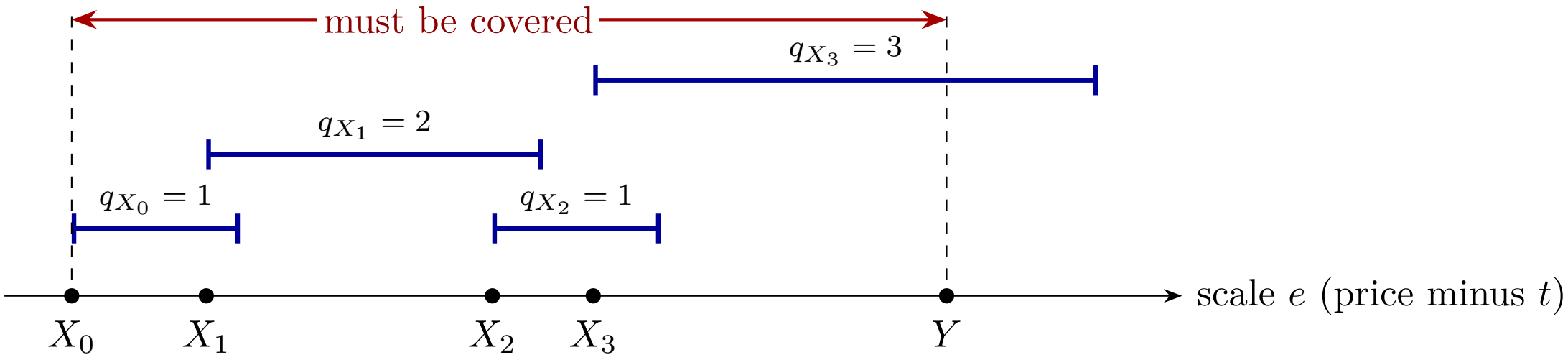

\paragraph{Repairing a critical price.}
Take out the one or two agents concerned and let the others follow the timetable, which is the same for both. At some
moment the goods that are left are just enough for the agents who were taken out. They receive what they need, and then
fewer than $E$ goods $b$ may be left over. We hand these out one at a time by the envy-cycle procedure of Lipton et al.~\cite{LMMS04}. This procedure may get stuck, because
some agent values $a$ or $c$ less than $b$ and then objects to a bundle although she does not envy it. The
\emph{covering lemma} (\cref{lem:cover}) says that it can only get stuck late: the bundles that have received goods
must cover, on the scale of prices, the whole way up to the cheapest bundle that nobody envies. This costs more than
$E$ goods, so the procedure finishes first. \Cref{fig:cover} shows the picture.

For a single agent who changes type this is a short argument, and it also gives a new proof for two types of goods
(\cref{thm:two}). The exchange of a token is much harder and takes up the larger part of the paper: there are two agents to
satisfy, the leftover goods can be divided in several ways, and in one last case (\cref{sec:last}) the price of $c$ has
to be lowered again, for some agents only.

\subsection{Formal verification and the use of AI}

\Cref{thm:main} has been formalized and proved in Lean~4~\cite{dMU21} on top of the library Mathlib~\cite{mathlib20}.
The paper contains a complete proof that does not refer to the formalization, and \cref{sec:lean} explains how the two
are related and what exactly the formal proof guarantees. The theorem, the proof, the formalization and the text of
this paper were produced by an AI system, Claude, developed by Anthropic; \cref{sec:ai} describes what was done by the
system and what was done by the human author. As far as we know the paper proof has not been checked line by line by a
human, and it has not been peer reviewed. This is why we consider the formal proof an essential part of this work.

\subsection{Related work}\label{sec:related}

\paragraph{EFX for additive goods.}
Plaut and Roughgarden~\cite{PR20} proved existence for two agents and for agents with identical valuations, even for
general valuations. Chaudhury, Garg and Mehlhorn~\cite{CGM24} proved it for three additive agents. For any number of
agents, complete EFX allocations are known to exist for two~\cite{Mah23} and for three~\cite{HGNV25} different additive
valuations, for goods that take at most two different values~\cite{ABFHV21}, for at most $n+3$ goods~\cite{Mah24}, recently improved to $n+4$
goods~\cite{CWW26} (both even for monotone valuations) and in a manuscript to $n+5$ goods~\cite{Bra26}, and for agents who assign a positive value to at most two,
three or four goods each~\cite{LO26,Lin26a,Lin26b}. For four
agents, computer-assisted proofs cover at most nine goods~\cite{AFM26} and, in a recent preprint, at most ten
goods~\cite{Li26}. Beyond additive valuations existence fails: Akrami et al.~\cite{AMMMSSW26} give a counterexample with
three agents and eight goods, which can be realized with submodular valuations. For arbitrary additive valuations the
best approximation factor we are aware of is $1/\sqrt2$~\cite{AAAHST26}; an earlier bound is $(\sqrt5-1)/2$~\cite{AMN20}.

\paragraph{Few types of goods.}
Gorantla, Marwaha and Velusamy~\cite{GMV23} introduced the parameter $t$. They also show by an example that the main lemma of their second, geometric proof is no longer true for $t\ge3$. Besides EFX for $t\le2$, they show that an
envy-free allocation exists if every type has sufficiently many goods and at least one agent has a unique valuation;
explicit bounds for the number of goods needed are given by Gagushin, Mertzanidis and Psomas~\cite{GMP25}. Davidiuk,
Dementiev, Ignatiev and Sagunov~\cite{DDIS26} show that for two types and positive valuations there are EFX allocations
that are also Pareto optimal, computable in quasilinear time, and they list three types of goods as an open case. The most direct predecessor of our result is the work of
Atashbar~\cite{Ata26}, who proves the existence of \EFXo{} allocations for three types of goods and a fixed number of
goods: at most $15$ goods for four agents, $12$ goods for five agents and $10$ goods for six agents. The proof consists of
exact certificates found and checked by computer; the case of arbitrary multiplicities is explicitly left open there.
Peng~\cite{Peng26} studies abundant goods for any number of types: for fixed nonnegative valuations there is a type such that
\EFXo{} allocations exist whenever there are sufficiently many goods of this type, whatever the numbers of the other goods are.
The number needed depends on the valuations, and existence for all multiplicities is said to be open there as well.
To the best of our knowledge (as of December 2026), \cref{thm:main} is the first existence result for three types of goods that holds for
arbitrary $n$ and arbitrary multiplicities. The theorem of~\cite{HGNV25} on three types of \emph{agents} concerns the
transposed situation; neither result implies the other.

\paragraph{Prices.}
Prices are a well-known tool for fair and efficient allocations of indivisible goods. Barman, Krishnamurthy and Vaish~\cite{BKV18} work
with equilibria of Fisher markets, in which every agent only buys goods of maximum value per unit of money, and
observe that such an allocation is envy-free up to one good if the \emph{amounts spent} are equal up to one good. The
first half of our proof rests on the same observation, for the stronger notion EFX. What is different, and why our
allocations are not equilibria in general, is discussed in \cref{sec:market}.

\paragraph{Machine-checked proofs.}
Proof assistants have been used for EFX before. The three main theorems of He and Tao~\cite{HT26} on chores, among them an existence
theorem for four agents with bi-valued costs, are reported to be formalized in Lean. Akrami et
al.~\cite{AMMMSSW26} describe a Lean verification of the encoding that led to their first counterexample, and a Lean
formalization of the existence of complete $\alpha$-EFX allocations with $\alpha\approx0.647$ is
available~\cite{PHVlean26}. There are also Lean proofs of the existence of exact \EFXo{} allocations for an unbounded number of
agents: for agents who assign a positive value to at most two, three or four goods each~\cite{LO26,Lin26a,Lin26b}, for at most $n+4$~\cite{CWW26} and $n+5$ goods~\cite{Bra26},
and for two types of goods~\cite{Uma26}. We have read the descriptions of these projects and, for two types of goods, the
formal statement, but we have not checked the proofs ourselves. We are not aware of an earlier machine-checked proof for three types of goods.

\subsection{Organization}

\Cref{sec:prelim} contains the definitions and two reductions. \Cref{sec:clocks} introduces prices and clocks,
\cref{sec:insertion} the insertion procedure and the covering lemma. \Cref{sec:one} treats a single agent who changes
type and completes the proof for two types. \Cref{sec:two-regimes,sec:second} organize the search for the
price when a third, contested type is present. \Cref{sec:exchange} analyses the exchange of a token and reduces it to
three constructions, called windows, and one last case, which is solved in \cref{sec:last}. \Cref{sec:assembly}
assembles the proof. The longer verifications are in \cref{app:K1,app:K2b,app:table}. \Cref{sec:lean,app:statement}
are about the formalization, \cref{sec:ai} is about the use of AI, and \cref{sec:discussion} contains open problems.

A reader who wants to see the method at work without the technical part can read
\cref{sec:prelim,sec:clocks,sec:insertion,sec:one}, which contain a complete proof for two types of goods.

\section{Preliminaries}\label{sec:prelim}

\subsection{Bundles and trimmed values}

There are $n\ge1$ agents, numbered $1,\dots,n$, and three types of goods, $a$, $b$ and $c$, with $N_a,N_b,N_c\ge0$ goods.
Agent $l$ values a good of these types at $A_l,B_l,C_l\ge0$. Since goods of the same type are identical, a bundle is
described by three numbers; we write $a^sc^xb^q$ for the bundle of $s$ goods $a$, $x$ goods $c$ and $q$ goods $b$.
An allocation assigns a bundle $X_l$ to each agent $l$, and it is \emph{complete} if the bundles contain $N_a$, $N_b$
and $N_c$ goods of the three types in total. For a real number $z$ we write $\pos z=\max(z,0)$ and $\cceil z=\max(\ceil z,0)$.

Let $V_l(X)$ be the value of the bundle $X$ for agent $l$, and let $\tr lX$ be its \emph{trimmed value}, the value of
$X$ for $l$ after removing the good of $X$ that is cheapest for $l$; we set $\tr l\emptyset=0$. The trimmed value
of a bundle with one good is $0$. If $\tr l{X}>u$ we say that an agent $l$ with utility $u$ \emph{objects} to $X$.
By definition, an allocation is \EFXo{} if and only if no agent objects to the bundle of another agent, that is,
\begin{equation}\label{eq:efx}
 \tr l{X_k}\le V_l(X_l)\qquad\text{for all agents } l\ne k .
\end{equation}

\subsection{Generic values}\label{sec:generic}

For fixed numbers $N_a,N_b,N_c$ there are only finitely many allocations, and for each of them \eqref{eq:efx} is a
finite set of non-strict linear inequalities in the values, one for every ordered pair of agents $l\ne k$ and every type of goods present in
$X_k$. So the set of values $(A_l,B_l,C_l)_l\in\R_{\ge0}^{3n}$ for which a complete \EFXo{} allocation
exists is a finite union of closed sets, hence closed. Therefore it suffices to prove \cref{thm:main} for a dense set
of values. We use the following one.

\begin{definition}\label{def:generic}
The values are \emph{generic} if all $3n$ of them are positive and the following holds: if a product of at most three
of them (with repetitions allowed) equals another product of the same number of them, then the two products
consist of the same factors.
\end{definition}

The values that are not generic lie in the zero set of finitely many nonzero polynomials, which has a dense complement
in $\R_{\ge0}^{3n}$. \emph{From now on the values are generic.} We use a good $b$ as the unit of value for every agent and set
\[ \alpha_l=A_l/B_l,\qquad \rho_l=C_l/B_l,\qquad V_l(a^sc^xb^q)=\alpha_ls+\rho_lx+q . \]
Dividing the values of an agent by a positive number does not affect~\eqref{eq:efx}. Genericity is
used only through the following consequences:
\begin{equation}\label{eq:gen}
\begin{gathered}
\rho_l\ne1,\quad \alpha_l\ne1,\quad \alpha_l\ne\rho_l\ \text{ for all } l;\qquad
\rho_j\ne\alpha_k \text{ for all }j,k;\\
\alpha_i\ne\alpha_l,\quad \rho_i\ne\rho_l,\quad \alpha_i\rho_l\ne\alpha_l,\quad
\alpha_i\rho_l\ne\alpha_l\rho_i\ \text{ for } i\ne l;\\
\rho_j\alpha_l\ne\alpha_i\rho_l\ \text{ for } i\ne l \text{ and all } j .
\end{gathered}
\end{equation}
For example, $\rho_j\alpha_l=\alpha_i\rho_l$ means $C_jA_lB_i=A_iC_lB_j$, and the two sides have different factors
if $i\neq l$. The conditions in \cref{def:generic} do not change if the types are renamed.

\subsection{Removing rounds of favourites}

\begin{lemma}\label{lem:rounds}
Let $(X_l)$ be an \EFXo{} allocation, and give each agent $l$ one more good of a type $g_l$ that is most valuable to
her. The new allocation is \EFXo.
\end{lemma}
\begin{proof}
Let $l\ne k$ and let $m$ be the value of $g_l$ for $l$. Agent $l$ now has utility $V_l(X_l)+m$. If $X_k$ is empty, the new
bundle of $k$ has trimmed value $0$. Otherwise remove a good from the new bundle $X_k\cup\{g_k\}$. If it is
the new good, the rest is $X_k$, whose value is $\tr l{X_k}$ plus the value of one good, so at most $V_l(X_l)+m$. If
it is a good of $X_k$, the rest consists of $X_k$ without this good and $g_k$, so again its value is at most
$V_l(X_l)+m$.
\end{proof}

If every type has at least as many goods as there are agents whose favourite it is, we take away one favourite good for each
agent; by \cref{lem:rounds} it suffices to find a complete \EFXo{} allocation of the remaining goods. We repeat this as
often as possible. When it stops, either some type has no goods left, or all three types have goods left and some
type is \emph{contested}: there are fewer goods of this type than agents whose favourite it is. In the first case we have an
instance with at most two types, which is treated in \cref{sec:one}. In the second case we call the
contested type $a$. Agent $l$ likes $a$ best if and only if $\alpha_l>\max(1,\rho_l)$. So with $T:=N_a$ we have
\begin{equation}\label{eq:contested}
 1\le T<\#\{l:\alpha_l>\max(1,\rho_l)\},\qquad N_b\ge1,\quad N_c\ge1 .
\end{equation}
In particular $n\ge2$. The condition is symmetric in $b$ and $c$.

\section{Prices and clocks}\label{sec:clocks}

In this section we define the timetables, show that all their states are \EFXo, and explain what happens when the price
changes. There are $T$ goods $a$, where $0\le T\le n$. We allow $T=0$; then there are only two types, $b$ and $c$, no bundle contains a good $a$, and everything concerning tokens is void.

\subsection{Prices, bids and tokens}

A good $b$ has price $1$ and a good $c$ has price $E>0$. (Prices $E<1$ only occur in the proof of \cref{thm:two}.) For an agent $l$ let
\[ \lambda_l=\max(1,\rho_l/E),\qquad \beta_l=\alpha_l/\lambda_l=\min(\alpha_l,\,E\alpha_l/\rho_l). \]
So $\lambda_l$ is the best value per unit of money that $l$ can get from $b$ and $c$, and $\beta_l$, her \emph{bid},
is the price up to which a good $a$ is at least as good a deal. If $T\ge1$, let $D$ be the $T$-th largest bid, and use $D$
as the price of a good $a$. The \emph{surplus} of agent $l$ is
\[ u_l=\pos{\alpha_l-\lambda_lD}, \qquad\text{and}\qquad u_l=0\ \text{ if } T=0 . \]

\begin{definition}\label{def:world}
A \emph{world} at price $E$ consists of
\begin{itemize}
\item a \emph{side}, $b$ or $c$, for every agent $l$, where the $b$-side is allowed if $\rho_l\le E$ and the $c$-side is
 allowed if $\rho_l\ge E$;
\item a set of $T$ agents, the \emph{holders}, such that $\beta_l\ge D$ for every holder $l$ and $\beta_l\le D$ for all
 other agents.
\end{itemize}
Each agent has a \emph{position}, which is determined by a starting time (it is $D$ for a holder and $0$ for the others)
and by the type she buys. The positions are called $b$-token, $c$-token (for holders), $b$-stack and $c$-stack (for the others). In the
timetable of the world, a position with starting time $s$ buys goods of unit price $p$ at the times
$s,\,s+p,\,s+2p,\dots$, and a holder has one good $a$ in addition. A \emph{state at level $t\ge0$} assigns to every
position a number $k$ of goods bought such that
\begin{equation}\label{eq:state}
 t\le s+pk\qquad\text{and}\qquad s+p(k-1)\le t\ \text{ if } k\ge1 .
\end{equation}
\end{definition}

So at level $t$ everything that was due before time $t$ has been bought and nothing has been bought that is due later;
goods that are due exactly at time $t$ may or may not have been bought. In a state at level $t$ the bundles are
\begin{center}
\begin{tabular}{llll}
\toprule
position & bundle & number of goods bought & price of the bundle\\
\midrule
$b$-stack & $b^{y}$ & $y-1\le t\le y$ & $y$\\
$c$-stack & $c^{x}$ & $E(x-1)\le t\le Ex$ & $Ex$\\
$b$-token & $a\,b^{y}$ & $D+y-1\le t\le D+y$ & $D+y$\\
$c$-token & $a\,c^{x}$ & $D+E(x-1)\le t\le D+Ex$ & $D+Ex$\\
\bottomrule
\end{tabular}
\end{center}
where the left inequality is only required if at least one good has been bought. Before time $D$ the bundle of a holder is the single good $a$. The \emph{price} of a bundle is
$\pi(a^sc^xb^q)=sD+xE+q$, and by~\eqref{eq:state}, all bundles in a state at level $t$ have price at least $t$. We set
\[ U_l(t)=\lambda_lt+u_l . \]

\begin{lemma}\label{lem:price}
Let $E\ge1$, and suppose that either $T\ge1$, $D\ge1$ and the bundle $X$ contains at most one good $a$, or $T=0$ and $X$ contains no good $a$. Then
$V_l(X)\le\lambda_l\pi(X)+u_l$, and if a good of price $p$ is removed from $X$, then the rest is worth at most
$\lambda_l(\pi(X)-p)+u_l$ to $l$. In particular $\tr l{X}\le\lambda_l(\pi(X)-1)+u_l$ if $X\neq\emptyset$.
\end{lemma}
\begin{proof}
We have $\alpha_l\le\lambda_lD+u_l$, $\rho_l\le\lambda_lE$ and $1\le\lambda_l$. Add these inequalities over
the goods of the bundle. All prices are at least $1$.
\end{proof}

\begin{lemma}[Every state is \EFXo]\label{lem:level}
Let $E\ge1$, and let $T=0$ or $D\ge E$. In every state at level $t$ of a world at price $E$, the owner $l$ of a bundle $X$ has utility
exactly $\lambda_l\pi(X)+u_l\ge U_l(t)$, and $\tr l{X}\le U_l(t)$ for every bundle $X$ and every agent
$l$. So the state is an \EFXo{} allocation of the goods it contains.
\end{lemma}
\begin{proof}
An agent on the $b$-side has $\lambda_l=1$, and an agent on the $c$-side has $\lambda_l=\rho_l/E$. A holder has
$\alpha_l=\lambda_lD+u_l$ because $\beta_l\ge D$, and the other agents have $u_l=0$. So every owner gets value $\lambda_l$
for each unit of money, plus $u_l$, and the price of the bundle is at least $t$.

For the second claim it suffices, by \cref{lem:price}, that after the removal of any good the price of the rest is at most $t$.
Let $p\le E$ be the unit price and $k$ the number of goods bought by the position with bundle $X$. If $k=0$, then $X$ is empty or a single good
$a$. If $k\ge1$, removing a bought good leaves price $s+p(k-1)\le t$. Removing the good $a$ of a holder leaves price
$pk\le t-D+p\le t-D+E\le t$.
\end{proof}

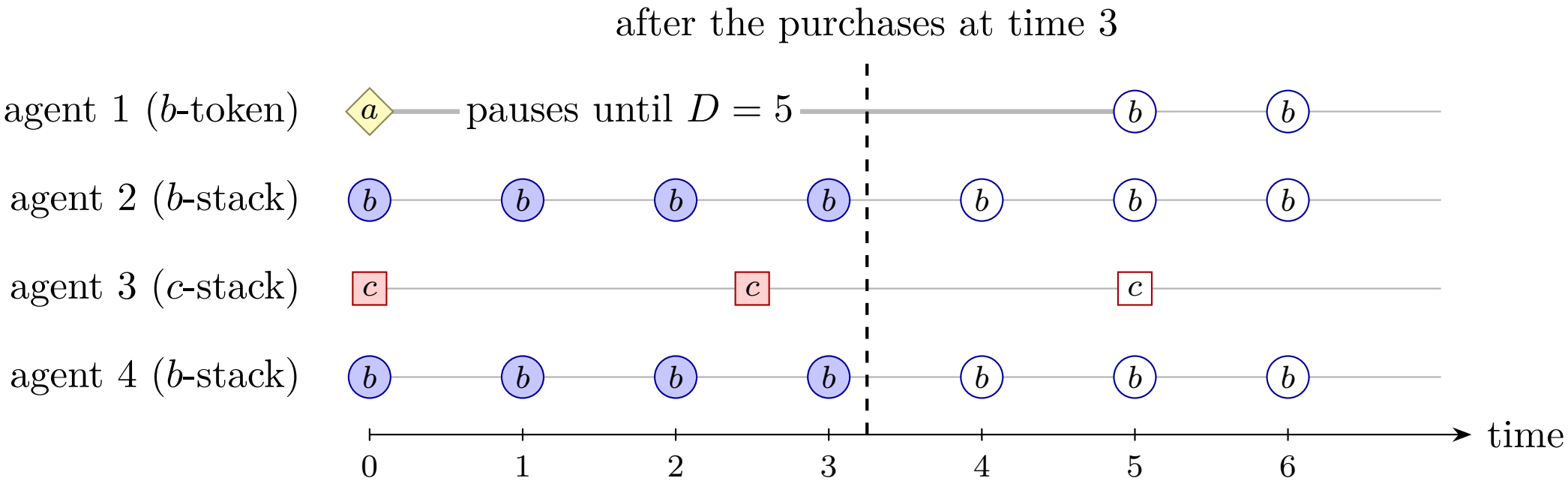
\begin{figure}[t]
\centering
\begin{tikzpicture}[x=1.35cm,y=0.78cm,>=Stealth]
 \foreach \y/\n/\d in {4/1/{$b$-token},3/2/{$b$-stack},2/3/{$c$-stack},1/4/{$b$-stack}}
  {\draw[gray!60] (0,\y) -- (7.0,\y); \node[left,font=\small] at (-0.35,\y) {agent \n\ (\d)};}
 \draw[very thick,gray!55] (0,4) -- (5,4);
 \node[diamond,draw=yellow!45!black,fill=yellow!30,inner sep=1pt,font=\scriptsize] at (0,4) {$a$};
 \node[font=\small,fill=white,inner sep=1.5pt] at (1.7,4) {pauses until $D=5$};
 \foreach \x in {5,6} \node[circle,draw=blue!60!black,fill=white,inner sep=1.4pt,font=\scriptsize] at (\x,4) {$b$};
 \foreach \y in {3,1} {
  \foreach \x in {0,1,2,3} \node[circle,draw=blue!60!black,fill=blue!22,inner sep=1.4pt,font=\scriptsize] at (\x,\y) {$b$};
  \foreach \x in {4,5,6} \node[circle,draw=blue!60!black,fill=white,inner sep=1.4pt,font=\scriptsize] at (\x,\y) {$b$};}
 \foreach \x in {0,2.5} \node[rectangle,draw=red!65!black,fill=red!18,inner sep=2.4pt,font=\scriptsize] at (\x,2) {$c$};
 \foreach \x in {5} \node[rectangle,draw=red!65!black,fill=white,inner sep=2.4pt,font=\scriptsize] at (\x,2) {$c$};
 \draw[dashed,thick] (3.25,0.35) -- (3.25,4.6);
 \node[font=\small,above] at (3.25,4.6) {after the purchases at time $3$};
 \draw[->] (0,0.35) -- (7.2,0.35) node[right,font=\small] {time};
 \foreach \x in {0,1,...,6} {\draw (\x,0.42) -- (\x,0.28); \node[below,font=\scriptsize] at (\x,0.28) {\x};}
\end{tikzpicture}
\caption{The timetable of \cref{ex:running} at price $E=5/2$. Shaded goods have been bought when the purchases at time $3$ are
done: the good $a$, eight goods $b$ and two goods $c$. The next good $b$ is due at time $4$, the next good $c$ at time $5$.}
\label{fig:clock}
\end{figure}

\begin{example}\label{ex:running}
We use the following instance with four agents and one good $a$ (so $T=1$) to illustrate the definitions.
\begin{center}
\begin{tabular}{lcccc}
\toprule
agent & 1 & 2 & 3 & 4\\
\midrule
$\alpha_l$ (value of $a$) & $5$ & $3$ & $4$ & $5/2$\\
$\rho_l$ (value of $c$) & $1/2$ & $4/5$ & $3$ & $12/5$\\
\bottomrule
\end{tabular}
\end{center}
At price $E=5/2$ only agent~3 is on the $c$-side; her value per unit of money is $\lambda_3=6/5$. The
bids are $5$, $3$, $10/3$ and $5/2$, so agent~1 is the holder and $D=5$. \Cref{fig:clock} shows the timetable. If there
are $N_b=8$ goods $b$ and $N_c=2$ goods $c$, then at level $t=3$ all of them have been handed out, and the bundles
$a$, $b^4$, $c^2$, $b^4$ form a complete \EFXo{} allocation.

We have chosen simple numbers for our examples, and they need not be generic; here $\rho_3=\alpha_2$. The computations in the examples do not use genericity.
\end{example}

\subsection{Which type runs out first?}\label{sec:trichotomy}

Let $\tau_b(k)$ be the time at which the $k$-th good $b$ is bought in the timetable of a given world, counting goods that are due at the same time one by one, and
similarly $\tau_c(k)$. We set $\tau_b(0)=\tau_c(0)=-\infty$, and $\tau_b(k)=\infty$ for $k\ge1$ if nobody buys $b$, and similarly for $c$. The
stock of $b$ consists of $N_b$ goods, so exactly this number of goods $b$ is out during the interval
$[\tau_b(N_b),\tau_b(N_b+1)]$. The two stocks can be used up together if the corresponding intervals for $b$ and $c$
intersect. We distinguish the following cases:
\begin{align*}
 (\mathrm P)&\quad \tau_b(N_b)>\tau_c(N_c+1) && \text{($c$ runs out first),}\\
 (\mathrm Q)&\quad \tau_c(N_c)>\tau_b(N_b+1) && \text{($b$ runs out first),}
\end{align*}
and we call the world \emph{compatible} if neither (P) nor (Q) holds.

\begin{lemma}\label{lem:tri}
\textup{(P)} and \textup{(Q)} exclude each other. If a world is compatible, then its timetable has a state in which exactly $N_b$ goods $b$ and
$N_c$ goods $c$ have been bought. So if the world has price $E\ge1$, and $T=0$ or $D\ge E$, a compatible world yields a complete \EFXo{} allocation.
\end{lemma}
\begin{proof}
(P) and (Q) together would give $\tau_b(N_b)>\tau_c(N_c+1)\ge\tau_c(N_c)>\tau_b(N_b+1)\ge\tau_b(N_b)$. If the world is
compatible, let $t=\max(\tau_b(N_b),\tau_c(N_c),0)$. This is finite: if, say, $\tau_c(N_c)=\infty$, then somebody buys $b$, so
$\tau_b(N_b+1)<\infty$ and (Q) holds. Since $\tau_b(N_b)\le\tau_b(N_b+1)$ and $\tau_c(N_c)\le\tau_b(N_b+1)$, we have
$t\le\tau_b(N_b+1)$, and similarly $t\le\tau_c(N_c+1)$. So the first $N_b$ purchases of $b$ and the first $N_c$ purchases
of $c$ form a state at level $t$. The last claim follows from \cref{lem:level}.
\end{proof}

We will also use the following obvious remark: if a state at level $t$ contains at least $k$ goods $b$, then
$\tau_b(k)\le t$, and if it contains at most $k$ goods $b$, then $\tau_b(k+1)\ge t$. The same holds for $c$.

\subsection{Critical prices}\label{sec:critical}

We now vary the price. The next lemma is stated for a general parameter $E$ because it will be used for several
kinds of timetables.

\begin{lemma}[Critical pair]\label{lem:pair}
Let $I=[E_0,E_1]$ be an interval and $\mathcal S$ a finite set of worlds. Suppose that every $S\in\mathcal S$ is
\emph{admissible} on a closed set $I_S\subseteq I$, that these sets cover $I$, and that on $I_S$ the starting times and the
\textup(positive\textup) unit prices of the positions of $S$ are continuous functions of $E$. Assume that some world admissible at $E_0$ satisfies \textup{(P)}, that
some world admissible at $E_1$ satisfies \textup{(Q)}, and that no $S\in\mathcal S$ is compatible at any $E\in I_S$. Then there are $E\in I$ and worlds
$S_1,S_2\in\mathcal S$, both admissible at $E$, such that at $E$ the world $S_1$ satisfies \textup{(P)} and $S_2$ satisfies \textup{(Q)}.
\end{lemma}
\begin{proof}
Fix $S$. The time $\tau_b(k)$ is the $k$-th smallest of finitely many continuous functions of $E\in I_S$, or constant, and the same is true for
$\tau_c(k)$. So the sets $\mathcal P_S,\mathcal Q_S\subseteq I_S$ of parameters where $S$ satisfies (P) and (Q) are
relatively open in $I_S$. As $S$ is never compatible, they are complements of each other in $I_S$, so they are also
closed. Hence $\mathcal P=\bigcup_S\mathcal P_S$ and $\mathcal Q=\bigcup_S\mathcal Q_S$ are closed sets that cover
$I$, with $E_0\in\mathcal P$ and $E_1\in\mathcal Q$. Since $I$ is connected, there is an $E\in\mathcal P\cap\mathcal Q$.
\end{proof}

For the worlds of \cref{def:world}, a world is admissible at the prices at which it satisfies the conditions of the definition. These sets are closed and cover all prices, and
the bids and their $T$-th largest value $D$ are continuous functions of $E$. So \cref{lem:pair} applies. The next
lemma describes the two worlds that it produces.

\begin{lemma}[Critical events]\label{lem:events}
Let $S_1$ and $S_2$ be worlds at the same price $E>0$ such that $S_1$ satisfies \textup{(P)} and $S_2$ satisfies \textup{(Q)}. Then one of the following
holds, and all agents who are not mentioned have the same position in $S_1$ and $S_2$.
\begin{description}[leftmargin=1.2em]
\item[One-agent event.] There is an agent $j$ with $\rho_j=E$ who buys $c$ in $S_1$ and $b$ in $S_2$; she is a holder in both worlds or in neither.
\item[Exchange event.] There are agents $i_0$ and $l_0$ with $\rho_{i_0}<E<\rho_{l_0}$ and
 $\beta_{i_0}=\beta_{l_0}=D$. In $S_1$ agent $i_0$ has a $b$-token and $l_0$ a $c$-stack; in $S_2$ agent $i_0$ has a
 $b$-stack and $l_0$ a $c$-token.
\end{description}
\end{lemma}
\begin{proof}
The worlds are different by \cref{lem:tri}. If the sides of an agent $j$ differ, then $\rho_j=E$, and by~\eqref{eq:gen} there is at most one such
agent. If the sets of holders differ, then at least two agents have bid $D$. The bid of an agent who may be on the $b$-side is $\alpha_l$,
and the bid of an agent who may be on the $c$-side is $E\alpha_l/\rho_l$. By~\eqref{eq:gen} two agents with the same bid
cannot both be allowed on the $b$-side, nor both on the $c$-side. So exactly two agents $i_0,l_0$ have bid $D$, and
$\rho_{i_0}<E<\rho_{l_0}$. Then $E=\alpha_{i_0}\rho_{l_0}/\alpha_{l_0}$, and by the last condition in~\eqref{eq:gen} no agent has
$\rho_j=E$. So either exactly one agent changes sides, or $i_0$ and $l_0$ exchange a token, and not both.

It remains to see which of the two worlds is $S_1$. Let $S'$ be the world in which $j$ buys $b$, or in which $l_0$ has the token, and let $S''$ be
the other one. If we pass from $S'$ to $S''$, no purchase of $c$ becomes later and no purchase of $b$ becomes
earlier: agent $j$ stops buying $b$ and buys $c$ instead, or agent $i_0$ starts buying $b$ at time $D$
instead of $0$ and $l_0$ starts buying $c$ at time $0$ instead of $D$. So if $S'$ satisfies (P), then $S''$ satisfies (P) as well. As one of the worlds
satisfies (P) and the other one (Q), we have $S_1=S''$ and $S_2=S'$.
\end{proof}

\begin{figure}[t]
\centering
\begin{tikzpicture}[x=3.9cm,y=0.52cm,>=Stealth]
 \draw[->] (1,0) -- (3.2,0) node[right,font=\small] {price $E$};
 \draw[->] (1,0) -- (1,9.6) node[above,font=\small] {time};
 \foreach \x/\l in {1.5/{3/2},2/2,2.4/{12/5},3/3} {\draw (\x,0.1) -- (\x,-0.1); \node[below,font=\scriptsize] at (\x,-0.15) {$\l$};}
 \foreach \y in {2,4,6,8} {\draw (1.012,\y) -- (0.988,\y); \node[left,font=\scriptsize] at (0.985,\y) {\y};}
 \fill[blue!18] (1,6) rectangle (2.4,7);
 \draw[blue!60!black,thick] (1,6) -- (2.4,6) (1,7) -- (2.4,7);
 \draw[red!65!black,very thick] (1,1) -- (2.4,2.4);
 \draw[blue!60!black,very thick] (2.4,4) -- (3,4);
 \fill[red!14] (2.4,4.8) -- (3,6) -- (3,9) -- (2.4,7.2) -- cycle;
 \draw[red!65!black,thick] (2.4,4.8) -- (3,6) (2.4,7.2) -- (3,9);
 \draw[dashed] (2.4,0) -- (2.4,9.2);
 \node[font=\small,blue!50!black] at (1.62,6.5) {exactly $9$ goods $b$ out};
 \node[font=\small,red!55!black,align=center] at (1.86,1.05) {exactly $3$ goods $c$ out};
 \node[font=\small,red!55!black] at (2.71,6.7) {$3$ goods $c$};
 \node[font=\small,blue!50!black] at (2.71,3.4) {$9$ goods $b$};
 \node[font=\small] at (1.7,8.6) {(P): $c$ runs out first};
 \node[font=\small,anchor=west] at (2.44,1.6) {(Q): $b$ runs out first};
\end{tikzpicture}
\caption{The time intervals $[\tau_b(9),\tau_b(10)]$ and $[\tau_c(3),\tau_c(4)]$ in \cref{ex:critical} as functions of
the price. Two of them are single points. A price would be compatible if the two intervals met. At $E=12/5$ both jump, because agent~4 stops
buying $c$ and starts buying $b$.}
\label{fig:critical}
\end{figure}
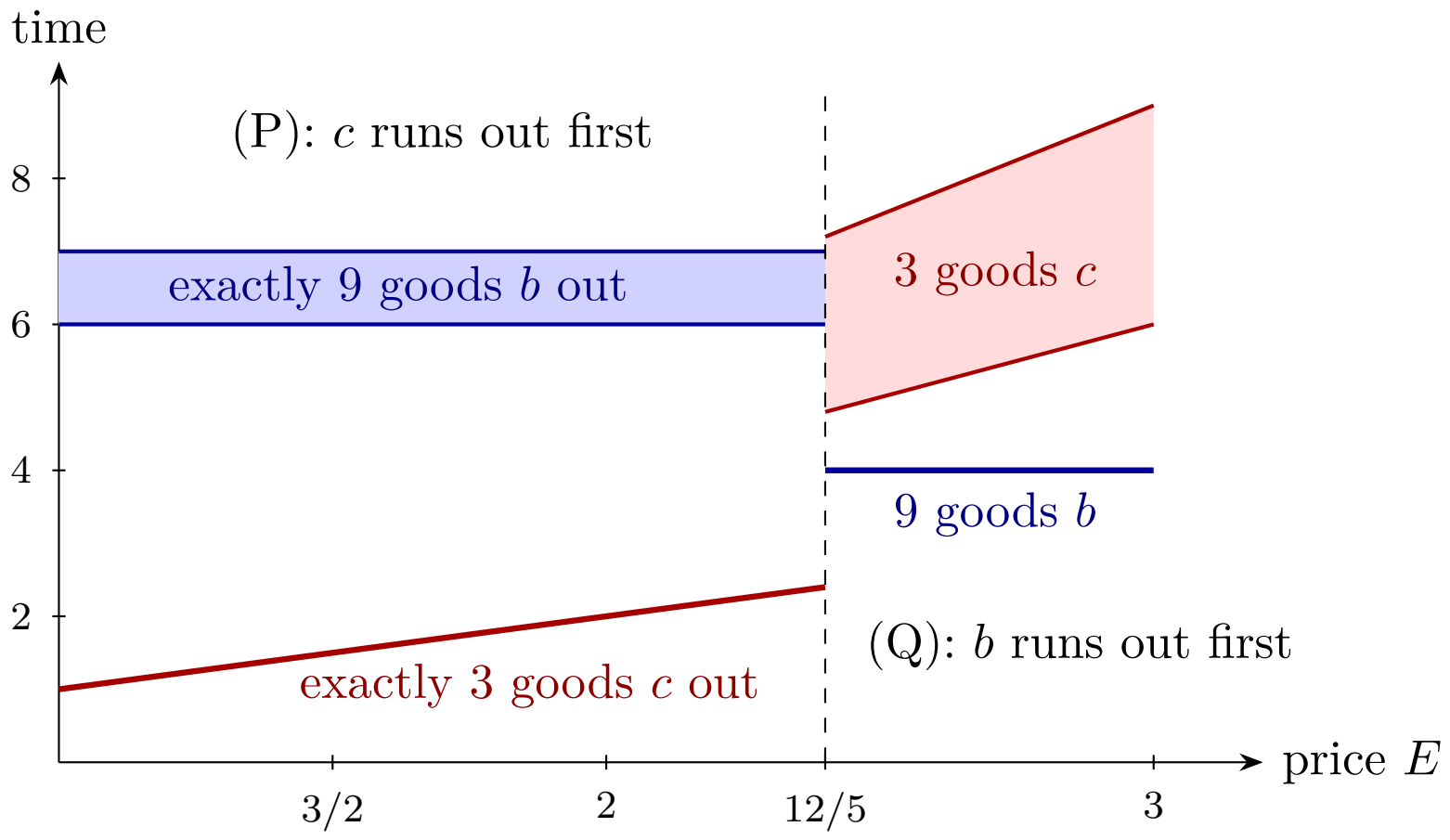

\begin{example}\label{ex:critical}
Consider the instance of \cref{ex:running} with $N_b=9$ and $N_c=3$. For $1<E<3$ agent~1 is the holder and $D=5$. If $E<12/5$, then
agents~3 and~4 buy $c$; the third and the fourth good $c$ are both due at time $E$, but the ninth good $b$ is only due at
time $6$, so $c$ runs out first. If $12/5<E<3$, then agent~4 buys $b$; now the ninth and the tenth good $b$ are due at time $4$,
but the third good $c$ is only due at time $2E>4$, so $b$ runs out first. The critical price is $E=12/5$, with a
one-agent event for $j=4$; see \cref{fig:critical}. We solve this event in \cref{ex:solved}.
\end{example}

\section{Inserting the leftover goods}\label{sec:insertion}

Suppose we have an \EFXo{} allocation of a part of the goods, and the remaining goods are all of one type $g\in\{b,c\}$. In this section we
study what happens if they are handed out one at a time.

\subsection{The procedure}

We start from an \EFXo{} allocation, called the \emph{base}, and $\Lambda$ further goods of type $g$. During the procedure
the bundles of the base grow and change hands. A bundle keeps its identity: if $X$ is a bundle of the base,
we write $q_X$ for the number of goods that have been added to it so far, and we speak of its \emph{base owner}
and its \emph{present owner}. When we need to distinguish, $X$ denotes the base bundle and $X+q_Xg$ the present one.

Agent $j$ \emph{sees} a bundle if every good in it is worth at least as much to $j$ as a good $g$. Adding goods $g$
does not change this. If $j$ sees $X$, then $g$ is a cheapest good of $X+g$ for $j$, and hence
\begin{equation}\label{eq:sees}
 \tr j{X+g}=V_j(X).
\end{equation}
Agent $j$ \emph{envies} $X$ if she sees $X$ and values it strictly more than the bundle she holds. So in this paper
envy is only counted if the envious agent sees the bundle. A bundle that nobody envies is a \emph{source}. We
repeat the following step until all goods are handed out.
\begin{itemize}
\item If there is a cycle of agents, each of whom envies the bundle of the next one, then each of them receives the
 bundle that she envies.
\item Otherwise, if there is a bundle $X$ such that no agent except its present owner objects to $X+g$, add a good $g$ to such a bundle.
\item Otherwise we are \emph{stuck}.
\end{itemize}

\begin{lemma}\label{lem:procedure}
All allocations that occur are \EFXo, the utility of an agent never decreases, and the procedure ends after finitely many steps. If it is
stuck, then goods are left over, there is no cycle of envy \textup(so there is at least one source\textup), and every source $X$ is \emph{blocked}: some agent who
does not see $X$ and does not hold it objects to $X+g$.
\end{lemma}
\begin{proof}
After an exchange along a cycle the bundles are the same, the agents on the cycle are strictly better off and the others are as before,
so nobody objects to a bundle that she did not hold before, and an agent on the cycle does not object to her former bundle, which
is worth less to her than her new one. A good is only added if nobody
objects. Between two additions the sum of the utilities strictly increases with every exchange, and only finitely many
allocations are possible; so the procedure ends. If it is stuck and $X$ is a source, then some agent $l$ who does not hold $X$
objects to $X+g$. If $l$ saw $X$, then $V_l(X)=\tr l{X+g}$ would be larger than her utility by \eqref{eq:sees}, so she would envy $X$, but $X$ is a source.
\end{proof}

At a given moment we say that agent $j$ \emph{uses} a bundle $X$ if she holds it or envies it. The following
observation is used many times.

\begin{lemma}\label{lem:uses}
If $j$ uses a bundle $X$ that is not her own base bundle, then $j$ sees $X$, and the present value of $X$ for $j$ is
strictly larger than her utility in the base.
\end{lemma}
\begin{proof}
If $j$ envies $X$, this is clear since her utility never decreases. If she holds $X$, then she received it in an exchange, when she envied it; afterwards
the bundle has only grown.
\end{proof}

The procedure is the envy-cycle procedure of Lipton et al.~\cite{LMMS04} with a restricted notion of envy. The original procedure is never stuck, but it only guarantees envy-freeness up to one good. Here is
the smallest example of a base for which ours is stuck.

\begin{example}\label{ex:stuck}
Two agents have $\alpha_1=1/2$, $\rho_1=2/5$ and $\alpha_2=10$, $\rho_2=2$. In the base agent~1 has a good $a$, agent~2
has a good $c$, and one good $b$ is to be added. Agent~2 envies the bundle $a$, and agent~1 does not envy the bundle
$c$, so there is no cycle, and $c$ is the only source. It is blocked: agent~1 does not see it, because $c$ is worth less to
her than $b$, and $\tr1{cb}=1$ is larger than her utility $1/2$. If the two agents start with each other's bundles, there is no problem. So whether the
procedure succeeds depends on a good base, and this is what the timetables provide.
\end{example}

\subsection{The covering lemma}

In this subsection the inserted goods are of type $b$, so each of them adds $1$ to the value of a bundle for every agent. If
the base comes from a timetable, then there is a common scale on which the bundles can be compared, for example their
prices. The covering lemma says that a stuck procedure has used many goods, measured on this scale.

\begin{lemma}[Covering lemma]\label{lem:cover}
Suppose that the insertion of goods $b$ is stuck. Let $e_X$ be a real number for each base bundle $X$, and let $X_0$ be a base bundle.
Assume that
\begin{equation}\label{eq:cover-cond}
 V_r(X')\le V_r(X)-(e_X-e_{X'})
\end{equation}
holds for the values in the base, whenever $r$ is the base owner of a bundle $X$ with $e_X>e_{X_0}$ and uses a bundle $X'$ with $e_{X'}<e_X$. Let $Y$
be a source for which $e_Y$ is minimal. Then for every $\theta$ with $e_{X_0}<\theta\le e_Y$ there are bundles $X,X'$ such that the base owner of $X$ uses $X'$ and
\[ e_{X'}<\theta\le e_X,\qquad \theta<e_{X'}+q_{X'} . \]
In particular $\sum_{X\ne Y}q_X\ge e_Y-e_{X_0}$.
\end{lemma}
\begin{proof}
Let $\mathcal U$ be the set of bundles $X$ with $e_X\ge\theta$. It contains all sources but not $X_0$. We claim that the
base owner of some bundle in $\mathcal U$ uses a bundle outside $\mathcal U$. Suppose not. Then the base owners of the bundles in $\mathcal U$ hold
exactly the bundles in $\mathcal U$, and they do not envy any bundle outside. Since $X_0$ is not a source, somebody
envies it; she holds a bundle outside $\mathcal U$. This bundle is not a source either, so somebody envies it, and she holds a
bundle outside $\mathcal U$ as well. Continuing like this we find a cycle of envy, but there is none when the procedure is stuck.

So let $r$ be the base owner of $X$ with $e_X\ge\theta$, and suppose that $r$ uses $X'$ with $e_{X'}<\theta$. By
\cref{lem:uses} the present value $V_r(X')+q_{X'}$ is larger than $V_r(X)$, and by \eqref{eq:cover-cond} this gives
$q_{X'}>e_X-e_{X'}\ge\theta-e_{X'}$.

For the last claim note that $X'\ne Y$ because $e_{X'}<\theta\le e_Y$. So the intervals $(e_X,e_X+q_X]$ with $X\ne Y$ cover the interval $(e_{X_0},e_Y]$, and their
total length is at least $e_Y-e_{X_0}$.
\end{proof}

\subsection{Blocked sources are expensive}

Now let the base be, up to one exceptional bundle, a state of a timetable. The next lemma is the second half of the
counting argument. It says that a blocked source has a high price, or has already received many goods.

\begin{lemma}\label{lem:blocked}
Let $E\ge1$, and let $T=0$ or $D\ge E$. Consider the insertion of goods $b$ into a base in which every bundle has at most one good $a$ (and no good $a$ if $T=0$) and every
agent $l$ has utility at least $U_l(t)$. If the source $Y$ is blocked and has base price $t+e_Y$, then
\begin{equation}\label{eq:blocked}
 1+q_Y+e_Y>E .
\end{equation}
\end{lemma}
\begin{proof}
Let $l$ be the agent who objects to $Y+b$ and does not see it. For her the cheapest good in $Y+b$ is worth less than a good $b$, so it is a good $a$ or $c$, and its
price is $p\ge E$. By \cref{lem:price} the rest is worth at most $\lambda_l(t+e_Y+q_Y+1-p)+u_l$ to her. As she
objects, this is larger than $U_l(t)=\lambda_lt+u_l$, and hence $e_Y+q_Y+1>p\ge E$.
\end{proof}

\begin{lemma}\label{lem:due}
Under the assumptions of \cref{lem:blocked}, if the present price of a bundle $X$ is at most $t$, then nobody
objects to $X+b$.
\end{lemma}
\begin{proof}
By \cref{lem:price}, $\tr l{X+b}\le\lambda_l(\pi(X)+1-1)+u_l\le U_l(t)$ for every agent $l$.
\end{proof}

If their assumptions are satisfied, \cref{lem:cover,lem:blocked} together give the following principle, which we will use in several variations. Let $X_0$ be a
bundle with $e_{X_0}=0$, that is, with price $t$. If the procedure is stuck and $Y$ is a source with minimal $e_Y\geq 0$, then the number
$\Lambda$ of leftover goods satisfies
\begin{equation}\label{eq:principle}
 \Lambda\ \ge\ 1+q_Y+\sum_{X\ne Y}q_X\ \ge\ 1+q_Y+e_Y\ >\ E ,
\end{equation}
where the summand $1$ is for the good that could not be placed. So \emph{if fewer than $E$ goods $b$ are left over, the procedure is
never stuck.}

\section{One agent changes her type}\label{sec:one}

\begin{proposition}\label{prop:one}
Let $S_1,S_2$ be the worlds of a one-agent event at a price $E\ge1$, and let $T=0$ or $D\ge E$. Then there is a complete \EFXo{} allocation.
\end{proposition}
\begin{proof}
Let $j$ be the agent with $\rho_j=E$, who buys $c$ in $S_1$ and $b$ in $S_2$, and let $s_j\in\{0,D\}$ be her
starting time. We have $\lambda_j=1$, so at these prices $j$ does not care whether she spends her money on $b$ or on $c$. We take $j$ out and let the other
agents buy according to the timetable, one good after the other. At any moment let $f$ and $w$ be the numbers of goods $b$ and $c$ that are left. Consider the condition
\begin{equation}\label{eq:one-C}
 f+Ew\ge t-s_j,
\end{equation}
which says that all the leftover goods together (and a good $a$ if $j$ is a holder) satisfy $j$ at level $t$. It holds in the beginning, and it
fails when $t$ is large.

\step{No shortage.} We claim that as long as \eqref{eq:one-C} holds, no agent wants to buy a good that is not there. Suppose that
somebody wants to buy a good $b$ at time $t$, but $f=0$. Then $Ew\ge t-s_j$. In $S_1$ agent $j$ buys
$\cceil{(t-s_j)/E}\le w$ goods $c$ before time $t$, and the other agents have bought at most $N_c-w$ until now. So in $S_1$ at most $N_c$
goods $c$ are bought before time $t$, that is, $\tau_c(N_c+1)\ge t$. On the other hand the other agents have already bought all $N_b$ goods $b$, so
$\tau_b(N_b)\le t$. This contradicts (P). If somebody wants to buy a good $c$ but $w=0$, then $f\ge t-s_j$, and the same argument
for $S_2$ gives $\tau_b(N_b+1)\ge t\ge\tau_c(N_c)$, which contradicts (Q).

So \eqref{eq:one-C} fails for the first time either between two purchases, because $t$ grows, or as the result of a
purchase. We consider the last state in which it holds. Let $t$ be its level.

\step{Case 1: equality, or a purchase of $b$.} In the first case $f+Ew=t-s_j$. In the second case somebody is about to buy a
good $b$ at time $t$, and $f+Ew\ge t-s_j>f-1+Ew$ with $f\ge1$. Agent $j$ receives all the leftover goods, that is, the bundle $X=c^wb^f$, together with
a good $a$ if she is a holder. She has $V_j(X)=\pi(X)+u_j\ge U_j(t)$ by \eqref{eq:one-C}. In the first case $\pi(X)=t$, in the second case $\pi(X)-1<t$. So by \cref{lem:price}
$\tr l{X}\le U_l(t)$ for all agents~$l$. The bundles of the other agents belong to a state at level $t$, so \cref{lem:level} shows that
the allocation is \EFXo. It is complete.

\step{Case 2: a purchase of $c$.} Some agent $L$ on the $c$-side is about to buy a good $c$ at time $t$, and
\[ w\ge1,\qquad f+Ew\ge t-s_j>f+E(w-1). \]
Agent $j$ receives the bundle $W=c^wb^q$ with $q=\cceil{t-s_j-Ew}$, together with a good $a$ if she is a holder. By~\eqref{eq:one-C} $q\le f$, so there are enough goods
$b$. There remain
\[ \Lambda=f-q<E \]
goods $b$. Consider the allocation in which $j$ has $W$ and the other agents have their bundles in the state at level $t$, before the purchase of $L$. This
is \EFXo: if $q\ge1$, then $\pi(W)-1<t$ and \cref{lem:price} shows that nobody objects to $W$. If $q=0$, then
$s_j+E(w-1)<t$, and $W$ is a bundle that also occurs for a $c$-position at level $t$ (it need not be the position of $j$ in one of the two worlds, but the proof of
\cref{lem:level} applies). We insert the $\Lambda$ goods $b$ into this base.

For a base bundle $X$ let $e_X=\pi(X)-t\ge0$. The base owner $r$ of $X$ has utility exactly $\lambda_r\pi(X)+u_r$. For $r\neq j$ this is
\cref{lem:level}, and for $j$ it holds since $\lambda_j=1$ and $\rho_j=E$. By \cref{lem:price} every other base bundle $X'$ with $e_{X'}<e_X$ satisfies
\[ V_r(X')\le\lambda_r\pi(X')+u_r=V_r(X)-\lambda_r(e_X-e_{X'})\le V_r(X)-(e_X-e_{X'}) , \]
which is \eqref{eq:cover-cond}. The position $L$ is due to buy at time $t$, so its bundle has price exactly $t$, and we can take it for $X_0$, with $e_{X_0}=0$. Since $\Lambda<E$,
\eqref{eq:principle} shows that the insertion is never stuck. It ends with a complete \EFXo{} allocation.
\end{proof}

\begin{example}\label{ex:solved}
We solve the instance of \cref{ex:critical}, with $j=4$, $s_j=0$, $E=12/5$. The other three agents buy as follows, where
the pairs are the leftover goods $(f,w)$ after the purchases at the given time:
\begin{center}
\begin{tabular}{lcccccc}
\toprule
time & $0$ & $1$ & $2$ & $12/5$ & $3$ & $4$\\
\midrule
bought & $b$ and $c$ & $b$ & $b$ & $c$ & $b$ & $b$\\
$(f,w)$ & $(8,2)$ & $(7,2)$ & $(6,2)$ & $(6,1)$ & $(5,1)$ & $(4,1)$\\
\bottomrule
\end{tabular}
\end{center}
At time $t=24/5$ agent~3 wants to buy the last good $c$. Before this purchase $f+Ew=4+12/5\ge t$, but afterwards only $4$ is left, which is less than
$24/5$. So we are in Case~2, and agent~4 receives $W=c\,b^q$ with $q=\ceil{24/5-12/5}=3$. The base consists of the bundles
$a$, $b^5$, $c^2$ and $cb^3$, and $\Lambda=1<E$ good $b$ is left. It can be added to the bundle of agent~1. The result is $ab$, $b^5$, $c^2$, $cb^3$.
\end{example}

\begin{theorem}\label{thm:two}
For two types of goods, any number of goods of each type, any number of agents and all nonnegative additive valuations there is a
complete \EFXo{} allocation.
\end{theorem}
\begin{proof}
As in \cref{sec:generic} we may assume that the values are generic. If one type has no goods, distribute the goods of the other type as evenly
as possible. Otherwise call the types $b$ and $c$, with $N_b,N_c\ge1$, and let $T=0$. A
world at a price $E>0$ is given by the sides. For $E<\min_l\rho_l$ nobody buys $b$, so $\tau_b(N_b)=\infty$ and (P) holds. For
$E>\max_l\rho_l$ nobody buys $c$ and (Q) holds. By \cref{lem:pair} there is a compatible world at some price, or there are two worlds at the same price
$E$, one with (P) and one with (Q). In the second case, \cref{lem:events} shows that we have
a one-agent event.

If $E<1$, exchange the names of $b$ and $c$, and measure values and time in units of the new type $b$. Then the price of the new type $c$ is
$1/E>1$, the timetable is the same up to the unit of time, and (P) and (Q) change places. The agent $j$ of a one-agent event still buys the new type $c$ in the world with (P) and
the new type $b$ in the world with (Q). So we may assume $E\ge1$. Now \cref{lem:tri} or \cref{prop:one} gives the allocation.
\end{proof}

\section{A contested type: the search for the price}\label{sec:two-regimes}

From now on there are three types and $a$ is contested, that is, \eqref{eq:contested} holds. In this section we let the price
of $c$ grow from $1$ upwards. As long as $E\le D$, \cref{lem:level} applies. We will see that this covers a first regime $1\le E\le F$. Then
either we change the names of two types and start again, or we enter a second regime, in which the timetable is modified and which is the subject of
\cref{sec:second}.

\subsection{The first regime}\label{sec:first}

At $E=1$ there is exactly one world, because $\rho_l\ne1$ for all $l$ and no two agents have the same bid, by~\eqref{eq:gen}. If it satisfies (Q), we
exchange the names of $b$ and $c$. This does not change the timetable at price $1$, but (Q) becomes (P); condition~\eqref{eq:contested} is symmetric in $b$ and $c$. So we may assume that the world at $E=1$ is compatible or
satisfies (P).

Let $F$ be the $T$-th largest number in the family $\{\alpha_l:\alpha_l>\rho_l\}$. By~\eqref{eq:contested} more than $T$
agents have $\alpha_l>\max(1,\rho_l)$, hence $F>1$.

\begin{lemma}\label{lem:first}
\begin{enumerate}
\item For $1\le E<F$ we have $D>E$.
\item At $E=F$ there is exactly one world. In it $D=F$, the holders are the $T$ agents in
 \[ H=\{l:\alpha_l\ge F,\ \alpha_l>\rho_l\}, \]
 and the $c$-stacks belong to the agents in $C=\{l:\rho_l>\max(F,\alpha_l)\}$. The agents outside $H\cup C$ satisfy $\max(\alpha_l,\rho_l)<F$.
\end{enumerate}
\end{lemma}
\begin{proof}
(i) The $T$ agents in $H$ have $\alpha_l\ge F>E$ and $E\alpha_l/\rho_l>E$, so their bids are larger than $E$.

(ii) No $\rho_j$ is equal to $F$, since $F$ is one of the $\alpha_k$; so the sides are determined. The bid
$\min(\alpha_l,F\alpha_l/\rho_l)$ is at least $F$ if and only if $l\in H$, with equality only for the agent with $\alpha_l=F$. So $D=F$ and $H$ is
the set of holders. An agent $l\notin H$ on the $c$-side has $\rho_l>F$, and $\alpha_l<F$ or $\alpha_l<\rho_l$; in both
cases $\rho_l>\max(F,\alpha_l)$. Conversely an agent in $C$ is on the $c$-side and not in $H$. Finally let $l\notin H\cup C$. If $\alpha_l\ge F$, then $\alpha_l<\rho_l$ because $l\notin H$, but
then $l\in C$. So $\alpha_l<F$, and then $\rho_l<F$ because $l\notin C$.
\end{proof}

\begin{proposition}\label{prop:first}
One of the following holds.
\begin{enumerate}
\item There is a compatible world at some price $E\in[1,F]$, and hence a complete \EFXo{} allocation.
\item There is a one-agent event or an exchange event at some price $E$ with $1<E<F$, and $D>E$.
\item The world at $E=F$ satisfies \textup{(P)}.
\end{enumerate}
\end{proposition}
\begin{proof}
If the first and the third statement are false, then the world at $E=1$ satisfies (P) and the world at $E=F$ satisfies (Q). \Cref{lem:pair,lem:events} give an event
at a price $E\in[1,F]$. There are two worlds at this price, so $E\ne1$ and $E\ne F$. By \cref{lem:first} $D>E$.
\end{proof}

One-agent events are solved by \cref{prop:one}, and exchange events will be solved in \cref{sec:exchange,sec:last}. So let us assume that the third case holds. We will see in \cref{sec:second} that then the price can be
raised further, provided that the $c$-stacks can really get their first good, that is, if $N_c\ge|C|$.

\subsection{If $c$ is too scarce, rename}\label{sec:rename}

Suppose that the world at $E=F$ satisfies (P) and $N_c<|C|$. Then there are fewer goods $c$ than agents who like $c$ best and
value it at more than $F$, so $c$ is contested as well, and we exchange the names of $a$ and $c$. Quantities with respect to the new names are marked with a prime:
\begin{center}
\begin{tabular}{lll}
\toprule
& new names & in terms of the old names\\
\midrule
types & $a'$, $b'$, $c'$ & $c$, $b$, $a$\\
values & $\alpha'_l$, $\rho'_l$ & $\rho_l$, $\alpha_l$\\
number of tokens & $T'=N_{a'}$ & $N_c$\\
stock of the priced type & $N_{c'}$ & $T$\\
threshold & $F'$ & $T'$-th largest number in $\{\rho_l:\rho_l>\alpha_l\}$\\
\bottomrule
\end{tabular}
\end{center}

\begin{proposition}\label{prop:rename}
In this situation condition \eqref{eq:contested} holds for the new names, $F'>F$, and one of the following holds with respect to the new names.
\begin{enumerate}
\item There is a compatible world at a price $E'\in[F,F']$ with $D'\ge E'$, and hence a complete \EFXo{} allocation.
\item There is a one-agent event or an exchange event at a price $E'$ with $F\le E'<F'$ and $D'>E'$.
\item The world at price $F'$ satisfies \textup{(P)}, and $N_{c'}\ge|C'|$, where $C'=\{l:\rho'_l>\max(F',\alpha'_l)\}$.
\end{enumerate}
\end{proposition}
\begin{proof}
The $|C|>T'$ agents in $C$ have $\alpha'_l=\rho_l>\max(F,\alpha_l)\ge\max(1,\rho'_l)$, and $T'=N_c\ge1$, so \eqref{eq:contested} holds. They also show that $F'>F$. \Cref{lem:first} holds for
the new names; in particular $D'>E'$ for $F\le E'<F'$.

Consider the price $E'=F$ and a world in which all agents with $\rho'_l=\alpha_l\ge F$ are on the $c'$-side. (Only the agent with $\alpha_l=F$ has a choice.) We claim that it does not satisfy (Q).
An agent whose bid $\min(\rho_l,F\rho_l/\alpha_l)$ is larger than $F$ belongs to $C$. As $D'>F$, all holders are in $C$, and so no agent in $H$ is a holder.
Therefore the $T$ agents in $H$ have $c'$-stacks, and each of them buys a good $c'$ at time $0$. There are only $N_{c'}=T$ goods $c'$. So $\tau_{c'}(N_{c'})=0\le\tau_b(N_b+1)$, and (Q) does not hold.

If the first statement is false, then this world satisfies (P). If the world at price $F'$ satisfies (Q), then \cref{lem:pair,lem:events} give an event
at a price $E'\in[F,F']$, and $E'\ne F'$ because there is only one world at price $F'$. If it satisfies (P), we have the third case, because
\[ |C'|=\#\{l:\alpha_l>\max(F',\rho_l)\}\le\#\{l:\alpha_l>F,\ \alpha_l>\rho_l\}=T-1<N_{c'}.\qedhere \]
\end{proof}

We summarize what remains to be done.

\begin{corollary}\label{cor:remaining}
Suppose that $a$ is contested. Then there is a complete \EFXo{} allocation if, for all choices of the names of the types for which $a$ is contested, there is one
in each of the following two situations.
\begin{enumerate}
\item There is an exchange event at a price $E>1$, and $D>E$.
\item The world at price $F$ satisfies \textup{(P)} and $N_c\ge|C|$.
\end{enumerate}
\end{corollary}

\section{The second regime}\label{sec:second}

We now treat the situation of \cref{cor:remaining}~(ii): the world at price $F$ satisfies (P), and $N_c\ge|C|$. We use the sets $H$ and $C$
from \cref{lem:first}. For $E>F$ the threshold $D$ may be smaller than $E$, and then the states of the timetable are no longer \EFXo. Therefore we change the timetable. In
a first round each agent in $H$ receives a good $a$ and each agent in $C$ receives a good $c$, and \emph{all these goods are paid for with the same price $F$}, although a good $c$
that is bought later costs $E$.

\subsection{The modified timetable}

The agents in $H\cup C$ are called \emph{winners}. Let $g_l$ be the good that the winner $l$ receives in the first round ($a$ or~$c$), and let
$M_l=\max(\alpha_l,\rho_l)$ be its value for her. By \cref{lem:first},
\begin{equation}\label{eq:M}
 M_l\ge F\ \text{ for winners},\qquad \max(\alpha_l,\rho_l)<F\ \text{ for all other agents.}
\end{equation}
There remain $N_b$ goods $b$ and $N_c':=N_c-|C|\ge0$ goods $c$. For a price $E\ge F$ we use the following timetable. The agents who are not winners buy a good $b$ at the times $0,1,2,\dots$. A winner starts at time $F$.
If $\rho_l<E$, she buys goods $b$, at the times $F,F+1,\dots$; if $\rho_l>E$, she buys goods $c$, at the times $F,F+E,F+2E,\dots$. If $\rho_l=E$, both are allowed. States and the conditions (P) and (Q) are defined as in
\cref{sec:clocks}, with $N_c'$ in place of $N_c$. The first round is not counted here. For $t\ge0$ let
\[ U_l(t)=\begin{cases} M_l+\lambda_l\pos{t-F} & \text{if $l$ is a winner},\\ t & \text{otherwise,}\end{cases}\qquad\text{where }\lambda_l=\max(1,\rho_l/E). \]
We have $\lambda_l=1$ if $l$ is not a winner, and $U_l(t)\ge t$ for all $l$.

\begin{lemma}\label{lem:level2}
For $E\ge F$ every state at level $t$ of this timetable is \EFXo{}. More precisely, the owner $l$ of a bundle has utility at least $U_l(t)$, and $\tr lX\le U_l(t)$ for all agents $l$ and all bundles $X$ of the state.
\end{lemma}
\begin{proof}
The first claim is clear from the definition, because $\rho_l=\lambda_lE$ if $l$ buys $c$. The bundles of a state are the following, where $g\in\{a,c\}$ is a good of the first round, whose value satisfies
$V_l(g)\le M_l$ if $l$ is a winner, and $V_l(g)<F$ otherwise.

\emph{Bundles $b^y$ with $y-1\le t$.} Here $\tr l{b^y}\le y-1\le t\le U_l(t)$.

\emph{A single good $g$.} The trimmed value is $0$.

\emph{Bundles $g\,b^y$ with $y\ge1$ and $F+y-1\le t$.} If a good $b$ is removed, the rest is worth $V_l(g)+y-1\le V_l(g)+t-F$,
which is at most $U_l(t)$ in both cases. If $g$ is removed, the rest is worth $y\le t-F+1\le t$.

\emph{Bundles $g\,c^x$ with $x\ge1$ and $F+E(x-1)\le t$.} For every agent $V_l(g)+\rho_l(x-1)\le U_l(t)$. For a winner this holds because $\rho_l\le\lambda_lE$, and for the
others because $\rho_l<F\le E$ and $V_l(g)<F$. This settles the case that a good $c$ is removed. If $g$ is removed, the rest is worth $\rho_lx=\rho_l+\rho_l(x-1)$. This is at most $U_l(t)$ by the
same computation, since $\rho_l\le M_l$ for winners and $\rho_l<F$ for the others.
\end{proof}

\begin{proposition}\label{prop:second}
If the world at price $F$ satisfies \textup{(P)} and $N_c\ge|C|$, then there is a complete \EFXo{} allocation.
\end{proposition}

The proof takes up the rest of this section. At $E=F$ the modified timetable is the same as the one in \cref{lem:first}~(ii). Indeed there $D=F$, so the agents in $H$ start at time $F$, and the agents in $C$ buy
their first good $c$ at time $0$ and the later ones at the times $F,2F,\dots$. So at $E=F$ condition (P) holds for the modified timetable. If $E>\max_l\rho_l$, then nobody buys goods $c$ after the first round, so $\tau_c(N_c'+1)=\infty$, and (P) does not hold.
If at some price $E\ge F$ there is a compatible world, then \cref{lem:tri,lem:level2} give a complete \EFXo{} allocation. Otherwise \cref{lem:pair} gives a price $E$ and two
worlds, one with (P) and one with (Q). They differ only in the type that is bought by one winner $j$, with $\rho_j=E$, since the numbers $\rho_l$ are different. As in the proof of \cref{lem:events} the
world $S_1$ with (P) is the one in which $j$ buys $c$. In the world $S_2$ with (Q) she buys $b$.

\subsection{The critical event}

We take $j$ out, except that she keeps her first good $g_j$, and let the other agents buy one good after the other. Let $f$ and $w$ be the numbers of goods $b$ and $c$ that are left. We consider the condition
\begin{equation}\label{eq:C2nd}
 f+Ew\ge t-F .
\end{equation}
Since $\lambda_j=1$ and $\rho_j=E$, it says that $g_j$ and all the leftover goods satisfy $j$ at level $t$. As in the proof of \cref{prop:one}, with $s_j=F$, conditions (P) for $S_1$ and
(Q) for $S_2$ imply that no agent wants to buy a good that is not there as long as \eqref{eq:C2nd} holds. Consider the last state in which \eqref{eq:C2nd} holds, and let $t$ be its level. We have $t\ge F$.

\step{Case 1: equality, $f+Ew=t-F$.} Agent $j$ receives $X=g_jc^wb^f$. Every agent $l$ has $V_l(X)\le V_l(g_j)+\lambda_l(Ew+f)=V_l(g_j)+\lambda_l(t-F)\le U_l(t)$ by~\eqref{eq:M}, so nobody objects.

\step{Case 2: a purchase of $b$.} Now $f\ge1$ and $f+Ew\ge t-F>f-1+Ew$, and $j$ again receives $X=g_jc^wb^f$. The other agents have their bundles at level $t$, before the purchase. Let $l$ be an agent.
If a good $b$ is removed from $X$, the rest is worth $V_l(g_j)+\rho_lw+f-1\le V_l(g_j)+\lambda_l(f-1+Ew)<V_l(g_j)+\lambda_l(t-F)\leq U_l(t)$.
A good $c$ is a cheapest good only if $\rho_l<1$. Then, if it is removed, the rest is worth $V_l(g_j)+\rho_l(w-1)+f\le V_l(g_j)+(f-1+Ew)+1-E$, and since $E\ge1$ and $\lambda_l=1$, this is again smaller than $U_l(t)$. If $g_j$ is removed, the rest is worth
$\rho_lw+f\leq\lambda_l(f+Ew)<\lambda_l(t-F+1)$. If $l$ is not a winner, this is at most $t$. If $l$ is a winner, it is at most $U_l(t)=M_l+\lambda_l(t-F)$, because $M_l\ge\max(F,\rho_l)\ge\lambda_l$. So nobody objects to $X$.

In both cases all goods have been handed out, and the allocation is \EFXo{} by \cref{lem:level2}.

\step{Case 3: a purchase of $c$.} Here $w\ge1$ and $f+Ew\ge t-F>f+E(w-1)$, and some winner is about to buy a good $c$. So $t=F+kE$ for some integer $k\ge0$, and $f+E(w-1)<kE$ shows that
$1\le w\le k$. Agent $j$ receives
\[ W=g_jc^wb^q\qquad\text{with } q=\ceil{E(k-w)}\le f . \]
So no good $c$ is left, and there remain $\Lambda=f-q<E$ goods $b$. Consider the winners on the $c$-side, except~$j$. Those who have made their purchase at time $t$ have a bundle $g\,c^{k+1}$; we call them \emph{served}. The others have a bundle
$g\,c^k$; we call them \emph{unserved}. There is at least one unserved winner. Instead of the general insertion procedure
we now simply go on with the timetable of $b$, for levels $t'\in[t,t+E)$:
\begin{itemize}
\item the agents who buy $b$ go on according to the timetable;
\item an unserved winner has $g\,c^kb^{y}$ with $y=\ceil{t'-t}$ (goods $b$ at the times $t,t+1,\dots$);
\item agent $j$ has $g_jc^wb^{q'}$ with $q'=\ceil{t'-F-Ew}$;
\item the served winners do not get anything.
\end{itemize}
As before, goods that are due exactly at time $t'$ may or may not have been bought. When $t'$ approaches $t+E$, a single unserved winner alone has bought $\ceil E\ge E>\Lambda$ goods. So at some
$t'\in[t,t+E)$ all the goods have been handed out. It remains to show that the allocation is \EFXo.

\begin{lemma}\label{lem:level3}
Let $U'_l=U_l(t)+(t'-t)$. In every such state each agent $l$ has utility at least $U'_l$ and $\tr lX\le U_l'$ for every bundle $X$.
\end{lemma}
\begin{proof}
\emph{Utilities.} A served winner has $M_l+\rho_l(k+1)=U_l(t)+\rho_l>U_l(t)+E>U'_l$. For an unserved winner and for $j$ the claim is clear, since
$\rho_l=\lambda_lE$ and $t-F=kE$. The other agents have $\lambda_l=1$ and follow the timetable.

\emph{Bundles.} Let $l$ be an agent. We have $U'_l\ge t'$. The bundles $b^y$, $g\,b^y$ of the agents who buy $b$ are treated as in the proof of \cref{lem:level2}, with $t'$ in place of $t$. The bundle $g\,c^{k+1}$ of a
served winner occurs in a state at level $t$, so $\tr l{gc^{k+1}}\le U_l(t)$, and the same holds for $g\,c^k$.

\emph{Unserved winners:} $X=g\,c^kb^y$ with $y\ge1$ and $y-1\le t'-t$. We have $V_l(g)+\rho_lk\le U_l(t)$: for winners this holds since $\rho_lk\le\lambda_lEk$, and for the others since $V_l(g)+\rho_lk<F+Ek=t$. If a good
$b$ is removed, the rest is worth $V_l(g)+\rho_lk+y-1\le U'_l$. If a good $c$ with $\rho_l<1$ is removed, the rest is worth
\[ V_l(g)+\rho_l(k-1)+y\le V_l(g)+E(k-1)+1+(t'-t)\le V_l(g)+Ek+(t'-t)\le U'_l . \]
If $g$ is removed, the rest is worth $\rho_lk+y\le\rho_lk+1+(t'-t)$, which is at most $U'_l$ because $1\le F\le M_l$ for winners, and $\rho_lk+1\le Ek+F=t$ for the others.

\emph{Agent $j$:} $W'=g_jc^wb^{q'}$ with $1\le w\le k$. If $q'=0$, then as in \cref{lem:level2} $\tr l{W'}\le U_l(t)$, because $g_jc^w$ with $w\le k$ occurs in a state at a level $\leq t$. Let $q'\ge1$. Then $q'-1\le t'-F-Ew$. If a good $b$ is removed, the rest is
worth at most $V_l(g_j)+\rho_lw+t'-F-Ew$. For $\rho_l\le E$ this is at most $V_l(g_j)+t'-F\le U'_l$. For $\rho_l>E$ the agent is a winner, and $(\rho_l-E)w\le(\rho_l-E)k$, so the rest is worth at most
\[ V_l(g_j)+(\rho_l-E)k+t'-F=V_l(g_j)+\rho_lk+(t'-t)\le U'_l . \]
If a good $c$ with $\rho_l<1$ is removed, the rest is worth at most $V_l(g_j)+\rho_l(w-1)+1+t'-F-Ew\le V_l(g_j)+(t'-F)+1-E\le U'_l$. If $g_j$ is removed, the rest is worth at most $\rho_lw+1+t'-F-Ew$. This is estimated like
the case of a good $b$, with $V_l(g_j)$ replaced by $1$, and $1\le F$, $1\le M_l$.
\end{proof}

This finishes the proof of \cref{prop:second}.\qed

\section{Two agents exchange a token}\label{sec:exchange}

We now begin with the hardest part of the proof, the exchange events of \cref{cor:remaining}~(i). In this section we set up the notation, describe three ways to divide the leftover goods, and
explain how they are combined.

\subsection{Two worlds and what they have in common}\label{sec:two-worlds}

Let $E>1$ be the critical price, $D>E$, and let $S_1,S_2$ be the two worlds of an exchange event with agents $i_0$ and $l_0$ (\cref{lem:events}):
\begin{center}
\begin{tabular}{lccl}
\toprule
& agent $i_0$, $\rho_{i_0}<E$ & agent $l_0$, $\rho_{l_0}>E$ & \\
\midrule
$S_1$ & $b$-token & $c$-stack & (P): $c$ runs out first\\
$S_2$ & $b$-stack & $c$-token & (Q): $b$ runs out first\\
\bottomrule
\end{tabular}
\end{center}
We have $\beta_{i_0}=\beta_{l_0}=D$, hence $\alpha_{i_0}=D$, $\alpha_{l_0}=\lambda_{l_0}D$ and $u_{i_0}=u_{l_0}=0$. There is no agent with $\rho_l=E$ and no third agent with bid $D$. We
call an agent $l$
\begin{center}
 \emph{poor} if $\rho_l<1$,\qquad \emph{flexible} if $1<\rho_l<E$.
\end{center}
So the $b$-side consists of the poor and the flexible agents, and the other agents form the $c$-side. Poor agents value a good $c$ less than a good $b$, and this will be the main source of trouble.

\step{The common part.} We take $i_0$ and $l_0$ out and let the other $n-2$ agents buy according to their common timetable. Let $f$ and $w$ be the numbers of goods $b$ and $c$ that are left. In addition we
follow two \emph{virtual tokens}: $\by$ is the number of goods $b$ that a $b$-token has bought (that is, $i_0$ in $S_1$), and $\bx$ is the number of goods $c$ that a $c$-token has bought (that is, $l_0$ in
$S_2$). These purchases are only counted; they do not change $f$ and $w$. We put
\[ h=f-\by,\qquad v=w-\bx . \]
If $i_0$ really receives her token bundle $ab^{\by}$, then $h$ goods $b$ and $w$ goods $c$ are left; if $l_0$ really receives $ac^{\bx}$, then $f$ goods $b$ and $v$ goods $c$ are left.

If several goods are due at the same time, all goods $b$ are bought before the goods $c$, and the virtual purchase of $c$ is the last one. A \emph{moment} is a state that occurs in the course of this
process together with its level $t$.

By definition of the virtual tokens, $\by=\bx=0$ for $t<D$, and $D+\by-1\le t\le D+\by$ if $\by\ge1$, $D+E(\bx-1)\le t\le D+E\bx$ if $\bx\ge1$. This gives the following inequalities at every moment, where $\rho$ is a real number:
\begin{equation}\label{eq:counts}
 \rho(\bx-1)\le\by\ \text{ for } 0\le\rho\le E,\qquad\qquad \by-1\le\rho\bx\ \text{ for }\rho\ge E .
\end{equation}
Indeed, if $\bx\ge1$, then $E(\bx-1)\le t-D\le\by$, and if $\by\ge1$, then $\by-1\le t-D\le E\bx$.

\begin{lemma}\label{lem:PQ}
At every moment the following holds.
\begin{enumerate}
\item If $h\le0$, then $w<t/E$. In particular $\rho_lw<U_l(t)$ for every agent $l$ on the $c$-side.
\item If $v\le0$, then $f<t$.
\end{enumerate}
\end{lemma}
\begin{proof}
(i) In $S_1$ the goods $b$ are bought by the common agents and by the token of $i_0$. At this moment these have bought $N_b-f+\by\ge N_b$ goods $b$, so $\tau_b(N_b)\le t$ in $S_1$. By (P) we have $\tau_c(N_c+1)<t$, that is, at least $N_c+1$
goods $c$ are due before time $t$ in $S_1$. At most $N_c-w$ of them are bought by the common agents, and $\ceil{t/E}$ of them by the $c$-stack of $l_0$. So $N_c-w+\ceil{t/E}\ge N_c+1$, that is, $w\le\ceil{t/E}-1<t/E$. For $l$ on the $c$-side,
$\rho_lw<\rho_lt/E=\lambda_lt\le U_l(t)$.

(ii) In $S_2$ at least $N_c$ goods $c$ have been bought at time $t$ by the common agents and the token of $l_0$. So $\tau_c(N_c)\le t$, and by (Q) at least $N_b+1$ goods $b$ are due before time $t$ in $S_2$, at most $N_b-f$ by the common agents and $\ceil t$
by the $b$-stack of $i_0$. Hence $f\le\ceil t-1<t$.
\end{proof}

\subsection{Who can live on the leftover goods?}\label{sec:conditions}

There are two natural ways to finish. In the first one $i_0$ gets the token, and the $h$ goods $b$ and $w$ goods $c$ that are left must satisfy somebody on the $c$-side: either $l_0$ herself, or another agent
on the $c$-side, whose position $l_0$ then takes. In the second one $l_0$ gets the token, and $f$ goods $b$ and $v$ goods $c$ must satisfy somebody on the $b$-side. So we consider
the following conditions on a moment.
\begin{itemize}
\item[$\Cone$:] $h\ge0$, and some agent $l$ on the $c$-side has $h+\rho_lw\ge U_l(t)$.
\item[$\Conem$:] $h\ge0$, $w\ge1$, and some agent $l$ on the $c$-side has $h+\rho_l(w-1)\ge U_l(t)$.
\item[$\Ctwo$:] $f\ge0$, $v\ge0$, and some agent $g$ on the $b$-side has $f+\rho_gv\ge U_g(t)$.
\end{itemize}
Here $l=l_0$ and $g=i_0$ are allowed. Clearly $\Conem$ implies $\Cone$. During the process $f,h,w,v$ never increase, and
$U_l(t)$ never decreases. So each condition, once it fails, fails forever. In the beginning, at $t=0$ before the first purchase, $\Conem$ holds with $l=l_0$ and $\Ctwo$ holds with $g=i_0$, because $U_{l_0}(0)=U_{i_0}(0)=0$ and $N_c\ge1$.

\begin{lemma}\label{lem:short}
\begin{enumerate}
\item If $\Ctwo$ holds at a moment and a good $b$ is due for a common agent, then $f\ge1$. If $\Ctwo$ holds and a good $c$ is due, for a common agent or the virtual token, then $v\ge1$.
\item If $\Conem$ holds and a good $b$ is due, for a common agent or the virtual token, then $h\ge1$.
\item If $\Cone$ holds, then $w\ge\max(\bx,1)$.
\end{enumerate}
In particular, as long as $\Conem$ or $\Ctwo$ holds, no common agent wants to buy a good that is not there.
\end{lemma}
\begin{proof}
(i) Suppose that $\Ctwo$ holds with the agent $g$, and $f=0$. Then $h\le0$, so $w<t/E$ by \cref{lem:PQ}, and $\rho_gv\le Ew<t\le U_g(t)$, a contradiction. If $\Ctwo$ holds and $v=0$, then
$f\ge U_g(t)\ge t$, which contradicts \cref{lem:PQ}. These statements do not depend on which good is due.

(ii) If $\Conem$ holds with $l$ and $h=0$, then $\rho_l(w-1)\ge U_l(t)\ge\rho_lt/E$, so $w-1\ge t/E$, which contradicts \cref{lem:PQ}.

(iii) Let $\Cone$ hold with $l$. Suppose first that $w=\bx=0$. Then $h\ge U_l(t)\ge t$, but $h\le f<t$ by \cref{lem:PQ}. Now suppose that $w<\bx$. Again $v\le0$, so $f<t$. We have
$Ew\le E(\bx-1)\le t-D$ and hence $h\ge\lambda_lt-\rho_lw=\lambda_l(t-Ew)\ge\lambda_lD\ge D$. But $h=f-\by<t-\by\le D$.
\end{proof}

\subsection{Three windows}\label{sec:windows}

At a suitable moment we stop the process and divide the leftover goods. We use three constructions, which we call windows. In each of them the agent who lives on the leftover goods is chosen such that she needs as few goods $b$ as possible.

\begin{description}[leftmargin=0.6em]
\item[Window 1] (at a moment with $\Cone$). Agent $i_0$ receives the token bundle $ab^{\by}$. Let $\kappa$ be the agent on the $c$-side for whom $U_l(t)-\rho_lw$ is minimal. She receives
 \[ W=c^wb^p,\qquad p=\cceil{U_\kappa(t)-\rho_\kappa w}\le h, \]
 and if $\kappa\ne l_0$, then $l_0$ receives the previous bundle of $\kappa$. The common agents other than $\kappa$ keep their bundles. There remain $h-p$ goods $b$, which are inserted by the procedure of \cref{sec:insertion}.
\item[Window 2] (at a moment with $\Ctwo$). Agent $l_0$ receives the token bundle $ac^{\bx}$. Let $\gamma$ be the agent on the $b$-side for whom $U_g(t)-\rho_gv$ is minimal. She receives
 \[ W=c^vb^p,\qquad p=\cceil{U_\gamma(t)-\rho_\gamma v}\le f, \]
 and if $\gamma\ne i_0$, then $i_0$ receives the previous bundle of $\gamma$. There remain $f-p$ goods $b$, which are inserted.
\item[Window 3] (at a moment with $\Ctwo$). As window~2, but $\gamma$ is any agent on the $b$-side with $f+\rho_\gamma v\ge U_\gamma(t)$, and she receives all the leftover goods, $W=c^vb^f$. Nothing remains.
\end{description}

The allocation before the insertion is the \emph{base} of the window. All its bundles except $W$ occur in states at level $t$ of $S_1$ or $S_2$. Since $u_{i_0}=u_{l_0}=0$ and $l_0$ and $\kappa$ are on the same side, as are $i_0$ and $\gamma$,
\cref{lem:level} shows that every owner $l$ of a bundle $X\ne W$ has utility exactly $\lambda_l\pi(X)+u_l\ge U_l(t)$, and that $\tr l{X}\le U_l(t)$ for all agents $l$. The owner of $W$ has utility at least $U_\kappa(t)$, or $U_\gamma(t)$, by the choice of $p$. So the
base is \EFXo{} if $\tr l{W}\le U_l(t)$ for all agents $l$. In this section and the next one, we say that \emph{$l$ objects to $W$} if $\tr lW>U_l(t)$, and we call the window \emph{valid} if nobody objects to $W$.

For the insertion to succeed we need that the window is opened late enough. This is expressed by the following inequalities, in which $l$ runs through the $c$-side and $g$ through the $b$-side:
\begin{align}
 h+\rho_l(w-1)&\le U_l(t)\quad\text{for all }l, \label{eq:H2}\\
 f+\rho_gv&\le U_g(t)\quad\text{for all }g, \label{eq:H3}\\
 f+\rho_g(v-1)&\le U_g(t)\quad\text{for all }g. \label{eq:H4}
\end{align}
The first one says essentially that $\Conem$ has just ended, the second one that $\Ctwo$ has ended, and the third one that $\Ctwo$ would end with the next purchase of a good $c$.

\begin{proposition}[Window 1]\label{prop:K1}
Suppose that at some moment $\Cone$ and \eqref{eq:H2} hold, that window~1 is valid, and that
\begin{itemize}
\item either \eqref{eq:H3} holds,
\item or \eqref{eq:H4} holds, $v\ge1$, and the next purchase of the process is that of a good $c$ by a common agent at time $t$.
\end{itemize}
Then the insertion in window~1 is never stuck, so there is a complete \EFXo{} allocation.
\end{proposition}

\begin{proposition}[Window 2]\label{prop:K2b}
Suppose that at some moment $\Ctwo$ and \eqref{eq:H4} hold, $v\ge1$, and that a good $c$ is due at time $t$, for a common agent or for the virtual token. Suppose further that one of the following conditions holds.
\begin{itemize}
\item[$(\alpha)$] $\Cone$ does not hold.
\item[$(\beta)$] $U_l(t)-\rho_lv>U_\gamma(t)-\rho_\gamma v$ for all agents $l$ on the $c$-side.
\end{itemize}
Then window~2 is valid and the insertion is never stuck, so there is a complete \EFXo{} allocation.
\end{proposition}

The proofs are given in \cref{app:K1,app:K2b}. They follow the principle \eqref{eq:principle}. For window~2 this is quite direct: fewer than $E$ goods are left over, and there is a bundle of price exactly $t$. For window~1 more than $E$ goods may be left over. There one has to show
first that only very special bundles can be blocked, by very special agents, and then compare the number of leftover goods with \eqref{eq:H2}.

Window~3 needs no proof: it gives a complete \EFXo{} allocation whenever it is valid. There is one situation in which none of the windows works.

\begin{proposition}[The last case]\label{prop:last}
Suppose that at some moment $f\ge1$ and $v\ge1$, and that
\begin{align}
 f-1+\rho_gv&<U_g(t)\quad\text{for all agents $g$ on the $b$-side,}\label{eq:W1}\\
 f-1+\rho_lv&\le U_l(t)\quad\text{for all agents $l$ on the $c$-side,}\label{eq:W2}\\
 f+\rho_kv-\rho_k&>U_k(t)\quad\text{for some poor agent $k$.}\label{eq:W3}
\end{align}
Then there is a complete \EFXo{} allocation.
\end{proposition}

By \eqref{eq:W3} condition $\Ctwo$ holds at this moment, and by \eqref{eq:W1} it ends with the next purchase of a good $b$. Moreover \eqref{eq:W3} says that the poor agent $k$ objects to the bundle $c^vb^f$ of window~3; for a poor agent a good $c$ is cheaper than a good $b$, so she
considers the bundle without one good $c$. \Cref{prop:last} is proved in \cref{sec:last}.

\subsection{Which window to use}\label{sec:which}

\begin{proposition}\label{prop:exchange}
For every exchange event at a price $E>1$ with $D>E$ there is a complete \EFXo{} allocation.
\end{proposition}

To prove this, one compares the last moments at which $\Conem$ and $\Ctwo$ hold. Such a condition can end in two ways: either
\emph{tightly}, that is, no purchase is due and it holds with equality, but not at any later time; or it is \emph{destroyed} by the next purchase. \Cref{tab:cases} shows which window is used in each case. The verification uses only the
inequalities above. It is carried out completely in \cref{app:table}.

\begin{table}[t]
\centering
\small
\renewcommand{\arraystretch}{1.25}
\begin{tabularx}{\textwidth}{@{}l>{\raggedright\arraybackslash}p{4.6cm}>{\raggedright\arraybackslash}X@{}}
\toprule
& what happens & solution\\
\midrule
A & $\Ctwo$ ends before $\Conem$ & window 1 when $\Conem$ has ended\\
A$'$ & $\Conem$ and $\Ctwo$ are destroyed by the same purchase, of a good $c$ & window 1 after the purchase; if it is not valid, window~2~$(\beta)$ before the purchase\\
B1 & $\Ctwo$ ends tightly, and $\Conem$ ends earlier or at the same moment & window 3; if an agent on the $c$-side objects, window~1 at the same moment\\
B2 & $\Ctwo$ ends last, destroyed by a common agent who buys $c$ & window 1 before the purchase, if $\Cone$ holds and it is valid; otherwise window 2 before the purchase\\
B3 & $\Ctwo$ ends last, destroyed by the virtual purchase of $c$ & window 1 after the purchase, if $\Cone$ holds and it is valid; otherwise window 2 before the purchase\\
B4 & $\Ctwo$ is destroyed by a purchase of $b$, and $\Conem$ ends earlier or with the same purchase & window 3 before the purchase; if an agent on the $c$-side objects, window~1 after the purchase, or before it with $p=h$; if only poor agents object, the last case (\cref{prop:last})\\
\bottomrule
\end{tabularx}
\caption{The cases of an exchange event.}
\label{tab:cases}
\end{table}

\begin{example}\label{ex:exchange}
Let $E=2$ and let there be three agents: $i_0$ with $(\alpha,\rho)=(4,1/2)$, $l_0$ with $(8,4)$, and a poor agent $k$ with $(2,3/5)$. There are one good $a$, five goods $b$ and one good $c$. The bids are $4,4,2$, so $D=4$. In $S_1$ the second good $c$ would be due at time $2$, before the
fifth good $b$ at time $4$, so (P) holds. In $S_2$ the first good $c$ is due at time $4$, but the sixth good $b$ at time $2$, so (Q) holds. The only common agent is $k$, with a $b$-stack. Before time $D$ we have $\by=\bx=0$, so $h=f$ and $v=w=1$. Condition $\Conem$ is $f\ge U_{l_0}(t)=2t$. It ends tightly at time
$3/2$ with $f=3$. After the purchase at time $2$ we have $f=2$. Now $\Ctwo$ is $2+3/5\ge t$, with $g=k$. It ends tightly at $t=13/5$. This is case~B1. In window~3 agent $k$ receives $W=c\,b^2$, the token goes to $l_0$, and $i_0$ takes the $b$-stack of $k$, which contains $b^3$. The result is
the complete \EFXo{} allocation with bundles $b^3$, $a$, $c\,b^2$ for $i_0$, $l_0$, $k$.
\end{example}

\section{The last case}\label{sec:last}

In this section we prove \cref{prop:last}. The level of the given moment is called $t_0$, and the numbers of leftover goods are $f_0$ and $v_0$; so the assumptions are $f_0\ge1$, $v_0\ge1$ and
\begin{align}
 f_0-1+\rho_gv_0&<U_g(t_0)\quad\text{for all $g$ on the $b$-side,}\tag{\ref{eq:W1}}\\
 f_0-1+\rho_lv_0&\le U_l(t_0)\quad\text{for all $l$ on the $c$-side,}\tag{\ref{eq:W2}}\\
 f_0+\rho_k(v_0-1)&>U_k(t_0)\quad\text{for some poor agent $k$.}\tag{\ref{eq:W3}}
\end{align}
As in window~2, agent $l_0$ has the token bundle $ac^{\bx}$, agent $i_0$ has no bundle at first, and the other agents have their common positions. The $f_0$ goods $b$ and $v_0$ goods $c$ that are left are called the \emph{pool}. By \eqref{eq:W1} for $g=i_0$ we have
$t_0=U_{i_0}(t_0)>0$.

\paragraph{What is the difficulty?} A poor agent considers the pool as too good for the others, because she would remove a good $c$, which she does not like, before looking at it. So the goods $c$ of the pool have to be distributed
among more agents. If the goods $c$ are inserted one by one, this works as long as no flexible agent has a bundle with goods $b$ (\cref{sec:lemmaM}). Flexible agents, who prefer $b$ to $c$ at the price $E$, would be
willing to buy $c$ if $c$ were cheaper. So otherwise we lower the price of $c$ until this happens (\cref{sec:rworlds,sec:path}).

\begin{lemma}\label{lem:flexible-holders}
All flexible agents are holders. The agent $i_0$ and all agents with a $b$-stack are poor.
\end{lemma}
\begin{proof}
Let $j$ be flexible. Since $\rho_j>1>\rho_k$ and $v_0\ge1$, we have $f_0-1+\rho_jv_0-(f_0+\rho_k(v_0-1))=(\rho_j-\rho_k)(v_0-1)+\rho_j-1>0$. With \eqref{eq:W1} and \eqref{eq:W3} we get
$U_j(t_0)>U_k(t_0)\ge t_0$. So $u_j>0$, that is, $\alpha_j>D$, and $j$ is a holder. The second claim follows, because $u_{i_0}=0$.
\end{proof}

\subsection{Inserting goods of type \texorpdfstring{$c$}{c}}\label{sec:lemmaM}

The following lemma is about an allocation that need not come from a timetable. Poor and non-poor agents play very different roles in it.

\begin{lemma}\label{lem:M}
Let $t>0$ and let $U_l\ge t$ be a number for each agent $l$. Suppose that $i_0$ is poor and has no bundle, that every other agent has a bundle of one of the following four kinds,
\begin{enumerate}[label=\textup{(\arabic*)}]
\item $b^y$ with $1\le y\le t+1$, and the owner is poor;
\item $c^x$ with $x<t+1$, and the owner is not poor;
\item $ac^x$ with $0\le x<t$, and the owner is poor or has $\alpha_l>\rho_l$;
\item $ab^o$ with $1\le o\le t-D+1$, and the owner is poor;
\end{enumerate}
and that at least one of the bundles contains no good $b$. Suppose that every owner $l$ has utility at least $U_l$, that the bundle of every poor owner is worth at least $U_{i_0}$ to $i_0$, and that $\tr lX\le U_l$ for every agent $l$ \textup(including $i_0$\textup) and every bundle
$X$. Let $f\ge1$ goods $b$ and $v\ge0$ goods $c$ be left over, such that $v<D$ if there is a bundle of kind \textup{(4)} with $o\ge f$, and such that
\begin{align}
 f-1+\rho_lv&\le U_l\quad\text{for all agents } l,\label{eq:INQ}\\
 f+\rho_lv&\ge U_l\quad\text{for some poor agent } l.\label{eq:C3}
\end{align}
Then there is a complete \EFXo{} allocation.
\end{lemma}
\begin{proof}
Let $z\ge0$ be the smallest integer such that $f+\rho_\kappa z\ge U_\kappa$ for some poor agent $\kappa$. By \eqref{eq:C3} $z\le v$. Agent $\kappa$ receives $W=b^fc^z$, and if $\kappa\ne i_0$, then $i_0$ receives the previous bundle of $\kappa$. Now every agent $l$ has utility at least $U_l$.
Nobody objects to $W$: without a good $b$ it is worth $f-1+\rho_lz\le U_l$ by \eqref{eq:INQ}. Without a good $c$ (if $z\ge1$) it is worth $f+\rho_l(z-1)$. This is less than $U_l$ for poor agents by the choice of $z$, and at most $f-1+\rho_lz\le U_l$
for the other agents. So we have an \EFXo{} allocation. We insert the remaining $v-z$ goods $c$ with the procedure of \cref{sec:insertion}, where now $g=c$.

Suppose that the procedure is stuck, and let $q_X$ be the number of goods $c$ added to $X$. At least one good is left, so
\begin{equation}\label{eq:M-count}
 \sum_Xq_X+z+1\le v,\qquad\text{and}\qquad t\le U_\kappa\le f+\rho_\kappa z\le f+z .
\end{equation}
An agent sees a bundle if all its goods are worth at least as much to her as a good $c$. So an agent who is not poor does not see bundles that contain a good $b$. As her base bundle does not contain $b$ either, she never uses a bundle that contains~$b$. A poor agent sees $b$ and $c$, and she sees $a$ if and only if
$\alpha_l\ge\rho_l$. We will show that no bundle is a source. This is a contradiction, because there is no cycle of envy. We use the following consequence of \eqref{eq:INQ}:
\begin{equation}\label{eq:M0}
 \text{if $l$ is poor and $\rho_lm>U_l$ for an integer $m$, then } m\ge v+f .
\end{equation}
Indeed, $\rho_l(m-v)>f-1\ge0$ and $\rho_l<1$ imply $m-v>f-1$.

\step{(a) $W$ is not a source.} If $W$ is a source, it is blocked by an agent $l$ who does not see it. She is not poor, and $f-1+\rho_l(z+q_W+1)>U_l$. But $z+q_W+1\le v$, so this contradicts \eqref{eq:INQ}.

\step{(b) A bundle $X=b^y$ of kind \textup{(1)} is not a source.} Suppose that it is blocked by $l$. She is not poor. With \eqref{eq:INQ} and \eqref{eq:M-count}
\[ y-1+\rho_l(q_X+1)>U_l\ge f-1+\rho_l(q_X+q_W+z+1), \]
so $y>f+q_W+z$. On the other hand $y\le t+1\le f+\rho_\kappa z+1$. Hence $q_W+z\le\rho_\kappa z$, which is only possible for $z=q_W=0$, and then $f\le y-1\le t$. So $W=b^f$ is worth at most $t$ to everybody, nobody envies $W$, and $W$ is a source. This contradicts~(a).

\step{(c) A bundle of kind \textup{(2)} is not a source,} because everybody sees it, so it cannot be blocked.

\step{(d) A poor agent $j$ never uses a bundle $X=c^x$ of kind \textup{(2)}.} Otherwise $\rho_j(x+q_X)>U_j$ by \cref{lem:uses}. By \eqref{eq:M0} and \eqref{eq:M-count} $x+q_X\ge v+f\ge q_X+z+1+f$, so $x\ge f+z+1\ge t+1$, a contradiction.

\step{(e) A bundle $X=ac^x$ of kind \textup{(3)} is not a source.} Suppose that it is blocked by $l$. Then $\alpha_l<\rho_l$, and $\rho_l(x+q_X+1)$ is larger than the utility of $l$. If $l$ is poor, then \eqref{eq:M0} and \eqref{eq:M-count} give $x\ge f+z\ge t$, a contradiction. So $l$ is not poor. Then she holds a bundle of kind (2) or (3). A non-poor agent who holds a bundle of kind (3) has $\alpha\ge\rho$, by assumption if it is
her base bundle and because she sees it otherwise. So $l$ holds a bundle of kind (2) with at most $x+q_X$ goods. Let $X_1$ be a bundle of kind (2) with the smallest present number $m_1\le x+q_X$ of goods. By (c) somebody envies it. By~(d) she is not poor, and she does not hold a bundle of kind (2) by the choice of $X_1$. So she is an agent $j$ with a bundle $ac^m$, and $\alpha_j+\rho_jm<\rho_jm_1$, so $m<m_1$. But
$j$ sees the source $X$ and does not envy it, so $x+q_X\le m<m_1\le x+q_X$, a contradiction.

\step{(f) A bundle $X=ab^o$ of kind \textup{(4)} is not a source.} Suppose that it is blocked by $l$. First let $l$ be poor. Then $\alpha_l<\rho_l$ and
\[ o+\rho_l(q_X+1)>U_l\ge f-1+\rho_l(q_X+z+1), \]
so $o>f-1$, that is, $o\ge f$, and hence $v<D$. But $t\le f+z\le o+z\le t-D+1+z$, so $v\ge z+1\ge D$, a contradiction.

So $l$ is not poor. Since she objects to $X$ with one more good $c$,
\begin{equation}\label{eq:Mstar}
 \text{the utility of $l$ is smaller than }\max(\alpha_l,1)+o-1+\rho_l(q_X+1) .
\end{equation}
Consider all bundles that do not contain a good $b$. Since there is no cycle of envy, one of them, say $Z$, is not envied by any agent who holds a bundle without $b$. By (c) and (e) $Z$ is not a source, so it is envied by an agent $j$ who holds a bundle with a good $b$; thus $j$ is poor. By (d) $Z$ is not of kind~(2). So $Z=ac^m$, where $m$ includes the added goods, and
$\alpha_j\ge\rho_j$. Agent $j$ also sees the source $X$ and does not envy it. Hence $\alpha_j+o+\rho_jq_X<\alpha_j+\rho_jm$, and so $m-q_X\ge o+1$.

If $l$ holds $Z$, then $\alpha_l\ge\rho_l>1$, and \eqref{eq:Mstar} gives $\rho_l(m-q_X-1)<o-1$, a contradiction. If she does not hold $Z$, then she does not object to it, because the present allocation is \EFXo. So her utility is at least $\rho_lm$ and at least $\alpha_l+\rho_l(m-1)$. If $\alpha_l\le1$, the first bound and \eqref{eq:Mstar} give $\rho_l(m-q_X-1)<o$. If $\alpha_l\ge1$, the second bound gives
$\rho_l(m-q_X-2)<o-1$. Both contradict $m-q_X\ge o+1$.
\end{proof}

\begin{corollary}\label{cor:easy}
\Cref{prop:last} holds if $t_0<D$ or if there are no flexible agents.
\end{corollary}
\begin{proof}
We apply \cref{lem:M} with $t=t_0$, $U_l=U_l(t_0)$, $f=f_0$, $v=v_0$. The bundles belong to a state at level $t_0$ of $S_2$, so by \cref{lem:level} the owners have utility at least $U_l$, and nobody objects. Conditions \eqref{eq:INQ} and \eqref{eq:C3} follow from \eqref{eq:W1}--\eqref{eq:W3}. The bundles are of the four kinds:

A $b$-stack has a poor owner by \cref{lem:flexible-holders}, and $t_0\le y\le t_0+1$ with $t_0>0$. So it is of kind (1). A $c$-stack is of kind (2) because $x\le t_0/E+1<t_0+1$. A bundle $ac^x$ or $a$ is of kind (3): if $x\ge1$, then $x\le(t_0-D)/E+1<t_0$ because $D>1$; a holder $l$ on the $c$-side has $\alpha_l\ge\lambda_lD>\rho_l$, and a flexible holder has $\alpha_l\ge D>E>\rho_l$. A bundle $ab^o$ with
$o\ge1$ exists only if $t_0\ge D$. Then by assumption there are no flexible agents, so the owner is poor, and $o\le t_0-D+1$. So it is of kind (4).

Let $ab^o$ be a bundle of kind (4) with $o\ge f_0$. In $S_1$ agent $i_0$ has a $b$-token and may have $o$ goods $b$ at level $t_0$ as well. So there is a state of $S_1$ at level $t_0$ with at least $N_b-f_0+o\ge N_b$ goods $b$, and $\tau_b(N_b)\le t_0$ in $S_1$. As in the proof of \cref{lem:PQ}~(i), we get $v_0+\bx+1\le\ceil{t_0/E}$ from (P). Since $\bx\ge(t_0-D)/E$ this implies
$v_0<D/E<D$.

The bundles of poor owners are $b^y$ and $ab^o$ with $o\ge0$. Their values for $i_0$ are $y$ and $D+o$, so at least $t_0=U_{i_0}(t_0)$. The bundle of $l_0$ contains no good $b$.
\end{proof}

\emph{From now on we assume that $t_0\ge D$ and that there is at least one flexible agent.} So \cref{lem:M} does not apply directly, because a flexible agent has a bundle $ab^o$.

\subsection{Lowering the price for some agents}\label{sec:rworlds}

Let $d=D/E$; so $1<d<D$. We now consider timetables in which goods $c$ have a price $r$ with $1\le r\le E$, but the holders stay the same as in $S_2$, and the starting times of the $c$-stacks are changed.

\begin{definition}\label{def:rworld}
Let $1\le r\le E$. An \emph{$r$-world} is given as follows. Poor agents buy $b$, and the agents on the $c$-side \textup(that is, with $\rho_l>E$\textup) buy $c$. A flexible agent $j$ buys $b$, which is allowed if $\rho_j\le r$, or $c$, which is allowed if $\rho_j\ge r$. The holders are the same as in $S_2$ and have the starting time $D$. The
other agents who buy $b$ start at time $0$. The other agents who buy $c$ start at time $D-rd$. The unit prices are $1$ for $b$ and $r$ for $c$. States are defined by \eqref{eq:state}.
\end{definition}

For $r=E$ no flexible agent is allowed to buy $c$, the $c$-stacks start at time $0$, and the only $E$-world is $S_2$. The starting time $D-rd\ge0$ is chosen such that at time $D$ an agent with a $c$-stack has spent an amount of about $rd$, which is the price of ``$d$ goods $c$'', whatever the price $r$ is. For nonempty bundles of the following forms let
\[ \sigma(b^y)=y\ \ (y\ge1),\qquad \sigma(c^x)=D-rd+rx\ \ (x\ge1),\qquad\sigma(ab^qc^x)=D+q+rx\ \ (q,x\ge0) . \]
Let $t\ge D$. In a state at level $t$ no bundle is empty, because the $b$-stacks and the $c$-stacks start before time $D$, and all bundles have $\sigma(X)\ge t$ by \eqref{eq:state}. Let
\[ U_l^r(t)=\begin{cases} t+\pos{\alpha_l-D} & \text{if $l$ buys $b$,}\\ \rho_l\bigl(d+\tfrac{t-D}r\bigr)+\pos{\alpha_l-\rho_ld} &\text{if $l$ buys $c$.}\end{cases} \]
For a flexible agent $j$ with $\rho_j=r$ both formulas give $\alpha_j+t-D$, since $\alpha_j\ge D\ge\rho_jd$.

\begin{lemma}\label{lem:rworld}
Consider an $r$-world, and let $t\ge D$.
\begin{enumerate}
\item The function $U_l^r$ has slope at least $1$, and $U_l^r(t)\ge\max(t,U_l(t))$. For poor agents $U_l^r(t)=U_l(t)$.
\item The owner $l$ of a bundle $X$ in a state at level $t$ has utility exactly $U_l^r(\sigma(X))\ge U^r_l(t)$. For all other bundles $X'$ with at most one good $a$ and $\sigma(X')\ge D$ we have $V_l(X')\le U_l^r(\sigma(X'))$, if $X'$ is of the form $b^y$, $c^x$ or $ab^qc^x$.
\item The trimmed value of the following bundles is at most $U^r_l(t)$ for every agent $l$: $b^y$ with $y-1\le t$; $c^x$ with $D-rd+r(x-1)\le t$; $ab^qc^x$ with $q\ge1$ and $D+(q-1)+rx\le t$; $ac^x$ with $x=0$ or $D+r(x-1)\le t$.
\end{enumerate}
In particular every state at level $t\ge D$ is \EFXo.
\end{lemma}
\begin{proof}
First let $l$ buy $b$, and let $u=\pos{\alpha_l-D}$. We have $\rho_l\le r$, $\alpha_l\le D+u$, with equality if $l$ is a holder, and $u=0$ otherwise. Since $\lambda_l=1$, $U_l^r(t)=t+u=U_l(t)$. This shows (i). (ii) is clear for bundles $b^y$ and $ab^qc^x$, and $\rho_lx\le rx\le\sigma(c^x)$ because $D\ge rd$. For (iii) we check what remains if a good is removed: $b^{y-1}$ is worth
$y-1\le t$, and $c^{x-1}$ at most $r(x-1)\le t-D+rd\le t$. If $a$ is removed from $ab^qc^x$, the rest is worth at most $q+rx\le t-D+\max(1,r)\le t$. If a good $b$ is removed, the rest is worth at most $D+u+(q-1)+rx\le t+u$. If a good $c$ is removed, the rest is worth at most $D+u+q+r(x-1)\le t+u$, where we use $r\ge1$ if $q\ge1$.

Now let $l$ buy $c$, and let $u=\pos{\alpha_l-\rho_ld}$. We have $\rho_l\ge r$ and
\begin{equation}\label{eq:cbuyer}
 \alpha_l\le\rho_ld+u,\qquad D\le\rho_ld+u .
\end{equation}
The second inequality is clear for agents on the $c$-side, since $\rho_ld>Ed=D$. A flexible agent is a holder and has $\alpha_l\geq D$, so it follows from the first one. For holders we have equality in the first inequality: on the $c$-side $\alpha_l\ge\lambda_lD=\rho_ld$, and for flexible agents $\alpha_l\ge D>\rho_ld$. If $l$ is not a holder, she is on the $c$-side, $\alpha_l\le\lambda_lD=\rho_ld$ and $u=0$.

(i) The slope is $\rho_l/r\ge1$, and by \eqref{eq:cbuyer} $U_l^r(t)\ge D+(t-D)=t$. For $l$ on the $c$-side $U_l(t)=\lambda_lt+u=\rho_l(d+\frac{t-D}E)+u\le U_l^r(t)$. For a flexible agent $U_l(t)=\alpha_l+t-D\le\alpha_l+\rho_l\frac{t-D}r=U_l^r(t)$.

(ii) For the bundles $c^x$ and $ac^x$ of owners the equation follows from the definition and the remarks above. For the second claim, $V_l(b^y)=y\le U_l^r(y)$ for $y\ge D$ by (i), $V_l(c^x)=\rho_lx\le U_l^r(\sigma(c^x))$, and
$V_l(ab^qc^x)\le\rho_ld+u+\rho_l(\frac qr+x)=U_l^r(D+q+rx)$ by \eqref{eq:cbuyer} and $1\le\rho_l/r$.

(iii) Let $\eta=(t-D)/r$. The bundle $b^{y-1}$ is worth at most $t\le U_l^r(t)$, and $c^{x-1}$ is worth $\rho_l(x-1)\le\rho_l(\eta+d)$. In $ab^qc^x$ the goods $b$ are worth $q\le\rho_lq/r$. If $q\ge1$, then $\frac{q-1}r+x\le\eta$, so $\frac qr+x-1\le\eta+\frac1r-1\le\eta$; if $q=0$ and $x\geq 1$, then $x-1\le\eta$. So if a good $b$ or $c$ is removed, the rest is worth at most $\rho_ld+u+\rho_l\eta$. If $a$ is removed, the rest is worth at most
$\rho_l(\frac qr+x)\le\rho_l(\eta+1)\le\rho_l(\eta+d)$.
\end{proof}

In an $r$-world agent $i_0$ has a $b$-stack. The conditions (P) and (Q) and compatible worlds are defined as in \cref{sec:trichotomy}. The $E$-world $S_2$ satisfies (Q).

\begin{lemma}\label{lem:rcompatible}
If an $r$-world with $1\le r\le E$ is compatible, there is a complete \EFXo{} allocation.
\end{lemma}
\begin{proof}
By \cref{lem:tri} there is a state with exactly $N_b$ goods $b$ and $N_c$ goods $c$. If its level $t$ is at least $D$, we use \cref{lem:rworld}. Suppose that $t<D$. Then no holder has bought a good $c$, and an agent with a $c$-stack has at most $\ceil d$ goods $c$, since $D-rd+r(x-1)\le t<D$ implies $x-1<d$. But in $S_2$ at level $t_0\ge D$ each $c$-stack has at least $t_0/E\ge d$ goods $c$, so at least $\ceil d$. Hence
all agents together have at most as many goods $c$ as at level $t_0$ in $S_2$, that is, at most $N_c-v_0<N_c$, a contradiction.
\end{proof}

\begin{lemma}\label{lem:rswitch}
Let $1\le r\le E$, and let two $r$-worlds differ only for one flexible agent $j$ with $\rho_j=r$. If the $r$-world in which $j$ buys $c$ satisfies \textup{(P)} and the one in which she buys $b$ satisfies \textup{(Q)}, then there is a complete \EFXo{} allocation.
\end{lemma}
\begin{proof}
The proof is similar to that of \cref{prop:one}. We take $j$ out; she is a holder. Let the others buy according to the timetable, with $f$ goods $b$ and $w$ goods $c$ left, and consider the condition $f+rw\ge t-D$. As in the proof of \cref{prop:one}, (P) and (Q) imply that nobody wants to buy a good that is not there as long as it holds. Consider the last state in which it holds, and let $t$ be its level. Clearly $t\ge D$.

\emph{If we have equality or a purchase of $b$ is due}, then $j$ receives $ab^fc^w$. This is worth $\alpha_j+f+rw\ge\alpha_j+t-D=U_j^r(t)$ to her. In the first case $f+rw=t-D$, in the second case $f\ge1$ and $f-1+rw<t-D$. So nobody objects by \cref{lem:rworld}~(iii).

\emph{If a purchase of $c$ is due}, then $w\ge1$ and $f+rw\ge t-D>f+r(w-1)$. Agent $j$ receives $W=ab^qc^w$ with $q=\cceil{t-D-rw}\le f$, and $\Lambda=f-q<r$ goods $b$ are left. Again nobody objects to $W$ by \cref{lem:rworld}~(iii). We insert the $\Lambda$ goods $b$. For base bundles $X$ let $e_X=\sigma(X)-t\ge0$. By \cref{lem:rworld}~(i) and (ii), condition \eqref{eq:cover-cond} holds
for all pairs of bundles; for $j$ this is true since $V_j(W)=\alpha_j+q+rw=U_j^r(\sigma(W))$. The position that is due to buy $c$ has $e=0$.

We claim that a blocked source $Y$ satisfies $1+q_Y+e_Y>r$. Let $l$ be the agent who objects to $Y+b$ and does not see it. If a good $c$ is the cheapest good for $l$, then she is poor. By \cref{lem:rworld} and its proof, the base bundle $Y$ without one good $c$ is worth at most $\sigma(Y)-r+\pos{\alpha_l-D}$ to her, so
\[ U_l^r(t)=t+\pos{\alpha_l-D}<t+e_Y-r+\pos{\alpha_l-D}+q_Y+1 . \]
If a good $a$ is the cheapest good for $l$, then $\alpha_l<1$, she is not a holder, and $Y=ab^mc^x$ in the base, with some $m,x\ge0$. So $m+\rho_lx+q_Y+1>U_l^r(t)$. If $l$ buys $b$, then $\rho_l\le r$, and we get $t<m+rx+q_Y+1=t+e_Y-D+q_Y+1$, so $1+q_Y+e_Y>D\ge r$. If $l$ buys $c$, then with $\eta=(t-D)/r$ we have $m+\rho_lx+q_Y+1>\rho_l(\eta+d)$. In a state at level $t$, and
also for $W$, we have $x\le\eta+1$. So $m+q_Y+1>\rho_l(\eta+1-x)\ge r(\eta+1-x)=t-D+r-rx$, that is, $1+q_Y+e_Y>r$.

If the procedure is stuck, then \cref{lem:cover} gives $\Lambda\ge1+q_Y+e_Y>r$ for a source $Y$ with minimal $e_Y$, a contradiction. So the procedure ends with a complete \EFXo{} allocation.
\end{proof}

\begin{lemma}[Flip]\label{lem:flip}
Suppose that for some $r_1\in[1,E]$ there is an $r_1$-world, in which $i_0$ has a $b$-stack, with a state at a level $t\ge D$ that contains at least $N_c$ goods $c$ and at most $N_b$ goods $b$. Then there is a complete \EFXo{} allocation.
\end{lemma}
\begin{proof}
By \cref{lem:rcompatible} we may assume that there is no compatible $r$-world for $r\in[r_1,E]$. The given state shows $\tau_c(N_c)\le t\le\tau_b(N_b+1)$. So this $r_1$-world does not satisfy (Q), and hence it satisfies (P). The $E$-world $S_2$ satisfies (Q). For each choice of the types that the flexible agents buy, the set of prices $r$ at which it is allowed is closed, for each $r$ there is an allowed choice, and the starting times and prices are
continuous in $r$. So \cref{lem:pair} gives an $r\in[r_1,E]$ with an $r$-world that satisfies (P) and one that satisfies (Q). They differ only for agents with $\rho_j=r$, and by \eqref{eq:gen} there is only one such agent. If she buys $c$ instead of $b$, then $c$ is bought earlier and $b$ later, so (P) is preserved. Therefore she buys $c$ in the world with (P) and $b$ in the world with (Q). Now \cref{lem:rswitch} applies.
\end{proof}

\subsection{States with a pool}\label{sec:pool}

In the rest of this section $i_0$ has no bundle. A \emph{pool state} at price $r\in[1,E]$ and level $t\ge t_0$ consists of a choice of the types that the flexible agents buy, and a state at level $t$ for all agents except $i_0$, in which every agent on the $c$-side has at least as many goods as at the beginning (that is, in the given moment at level $t_0$ and price $E$). The remaining goods, $f\ge0$ goods $b$ and $v\ge0$
goods $c$, form the pool. At the beginning no flexible agent has a good $c$. So
\begin{equation}\label{eq:v}
 v\le v_0,\qquad\text{and}\quad v\le v_0-1 \ \text{ if some flexible agent has a good $c$.}
\end{equation}
We say that a poor agent $l$ is \emph{satisfied} by the pool if $f+\rho_lv\ge U_l(t)$, and that she \emph{objects} to the pool if $v\ge1$ and $f+\rho_l(v-1)>U_l(t)$.

\begin{lemma}\label{lem:pool}
For every pool state the following holds.
\begin{enumerate}
\item If $v\ge1$, no poor agent objects to the pool, and some poor agent is satisfied, then there is a complete \EFXo{} allocation.
\item If at the same price and level, for some allowed choice of the types that the flexible agents buy, the agents other than $i_0$ have a state with at least $N_c$ goods $c$ and at most $N_b-t$ goods $b$, then there is a complete \EFXo{} allocation. \textup(This state need not respect the stock of $c$.\textup)
\item If $o\geq f$ for an integer $o\ge0$ with $t\le D+o$, and with $D+o-1\le t$ in case $o\ge1$, then $v<d$.
\item If some poor agent is satisfied by the pool, then $f\ge1$.
\item Suppose that $f-1+\rho_lv<U_l(t)$ for all poor agents $l$, and that $v\le v_0-1$ or $(v,t)=(v_0,t_0)$. Then $f-1+\rho_lv\le U_l(t)$ for all agents $l$.
\end{enumerate}
\end{lemma}
\begin{proof}
Let $k$ be the agent from \eqref{eq:W3}. For poor agents $U_l(t)=U_l(t_0)+(t-t_0)$, and for all agents $U_l(t)\ge U_l(t_0)+(t-t_0)$.

(i) Since $k$ does not object, $f+\rho_k(v-1)\le U_k(t_0)+(t-t_0)<f_0+\rho_k(v_0-1)+(t-t_0)$. So for agents $l$ who are not poor, by \eqref{eq:W1}, \eqref{eq:W2} and $v\le v_0$
\[ f-1+\rho_lv\le(f_0-1+\rho_lv_0)+(t-t_0)-(\rho_l-\rho_k)(v_0-v)\le U_l(t) . \]
Thus also these agents do not object to the bundle $b^fc^v$. (If $f=0$, use $\rho_l(v-1)\le\rho_lv-1$.) The poor agent who is satisfied receives the whole pool, and $i_0$ receives her bundle, which is of the form $b^y$ with $y\ge t$ or $ab^o$ with $D+o\ge t$. This is worth at least $t=U_{i_0}(t)$ to $i_0$. By \cref{lem:rworld} the allocation is \EFXo.

(ii) Give $i_0$ the $b$-stack $b^{\ceil t}$. The other agents have at most $N_b-\ceil t$ goods $b$, so at most $N_b$ goods $b$ are used, and \cref{lem:flip} applies, because $t\ge t_0\ge D$.

(iii) We compare the pool state with the world $S_1$ at level $t$, in which the price is $E$, all flexible agents buy $b$, $i_0$ has a $b$-token and $l_0$ a $c$-stack. The agents who buy $b$ in the pool state have the same positions in $S_1$ and can keep their goods. The flexible agents who buy $c$ in the pool state buy $b$ in $S_1$, which can only add goods $b$. So if $i_0$ has $o$ goods $b$, then there is a state of $S_1$ at level $t$ with at least $N_b-f+o\ge N_b$ goods $b$. By (P) at least $N_c+1$ goods $c$ are due before time $t$ in $S_1$. For an agent with a $c$-stack these are $\ceil{t/E}$ goods, for an agent with a
$c$-token $\ceil{(t-D)/E}$ goods. In the pool state the $c$-stacks have at least $d+(t-D)/r\ge t/E$ goods, and the $c$-tokens, including the one of $l_0$, have at least $(t-D)/r\ge(t-D)/E$ goods. So the agents on the $c$-side other than $l_0$ have at least as many goods $c$ in the pool state as are due for them before time $t$ in $S_1$. Therefore
\[ N_c+1\le N_c-v-\tfrac{t-D}E+\ceil{t/E}<N_c-v-\tfrac{t-D}E+\tfrac tE+1, \]
that is, $v<D/E=d$.

(iv) Suppose that $f=0$ and that $l$ is satisfied. There is an integer $o\ge0$ as in (iii), so $v<d$. Hence $U_l(t)\le\rho_lv\le v<d<D\le t\le U_l(t)$, a contradiction.

(v) By assumption and \eqref{eq:W3}, $f-1+\rho_kv<U_k(t)<f_0+\rho_k(v_0-1)+(t-t_0)$. Let $l$ be an agent who is not poor. If $v\le v_0-1$, then
\begin{align*}
 f-1+\rho_lv&<f_0+(t-t_0)+\rho_k(v_0-1-v)+\rho_lv\le f_0+(t-t_0)+\rho_l(v_0-1)\\ &<(f_0-1+\rho_lv_0)+(t-t_0)\le U_l(t) .
\end{align*}
If $v=v_0$ and $t=t_0$, we get $f-1<f_0-\rho_k<f_0$, so $f\le f_0$, and the claim follows from \eqref{eq:W1} and \eqref{eq:W2}.
\end{proof}

\subsection{The path}\label{sec:path}

We now move along a path in the plane of prices and levels. First the price $r$ goes down from $E$ to $1$ while the level is $t_0$, and then the level goes up while the price is $1$. We parametrize the path by $\theta\ge0$:
\[ r(\theta)=\max(1,E-\theta),\qquad t(\theta)=t_0+\max(0,\theta-(E-1)) . \]

\begin{figure}[t]
\centering
\begin{tikzpicture}[x=1.7cm,y=0.95cm,>=Stealth]
 \draw[->] (0,0) -- (4.6,0) node[right,font=\small] {price $r$ of $c$};
 \draw[->] (0,0) -- (0,3.5) node[above,font=\small] {level $t$};
 \draw (1,0.07) -- (1,-0.07); \node[below,font=\small] at (1,-0.05) {$1$};
 \draw (3.6,0.07) -- (3.6,-0.07); \node[below,font=\small] at (3.6,-0.05) {$E$};
 \draw (0.05,1) -- (-0.05,1); \node[left,font=\small] at (-0.05,1) {$t_0$};
 \draw[very thick,blue!60!black,->] (3.6,1) -- (1.03,1);
 \draw[very thick,blue!60!black,->] (1,1) -- (1,3.2);
 \fill (3.6,1) circle (2pt); \node[above right,font=\small] at (3.6,1) {start: $S_2$ at level $t_0$};
 \foreach \x/\l in {2.9/{\rho_{j}},1.9/{\rho_{j'}}} {\draw[dashed] (\x,0) -- (\x,1); \node[below,font=\small] at (\x,-0.05) {$\l$};}
 \node[font=\small,align=left] at (2.5,1.75) {flexible agents change\\ from $b$ to $c$};
 \node[font=\small,align=left,anchor=west] at (1.1,2.75) {everybody goes on buying};
\end{tikzpicture}
\caption{The path used in the last case. While the price of $c$ is lowered, flexible agents become interested in $c$, and more goods $c$ leave the pool.}
\label{fig:path}
\end{figure}
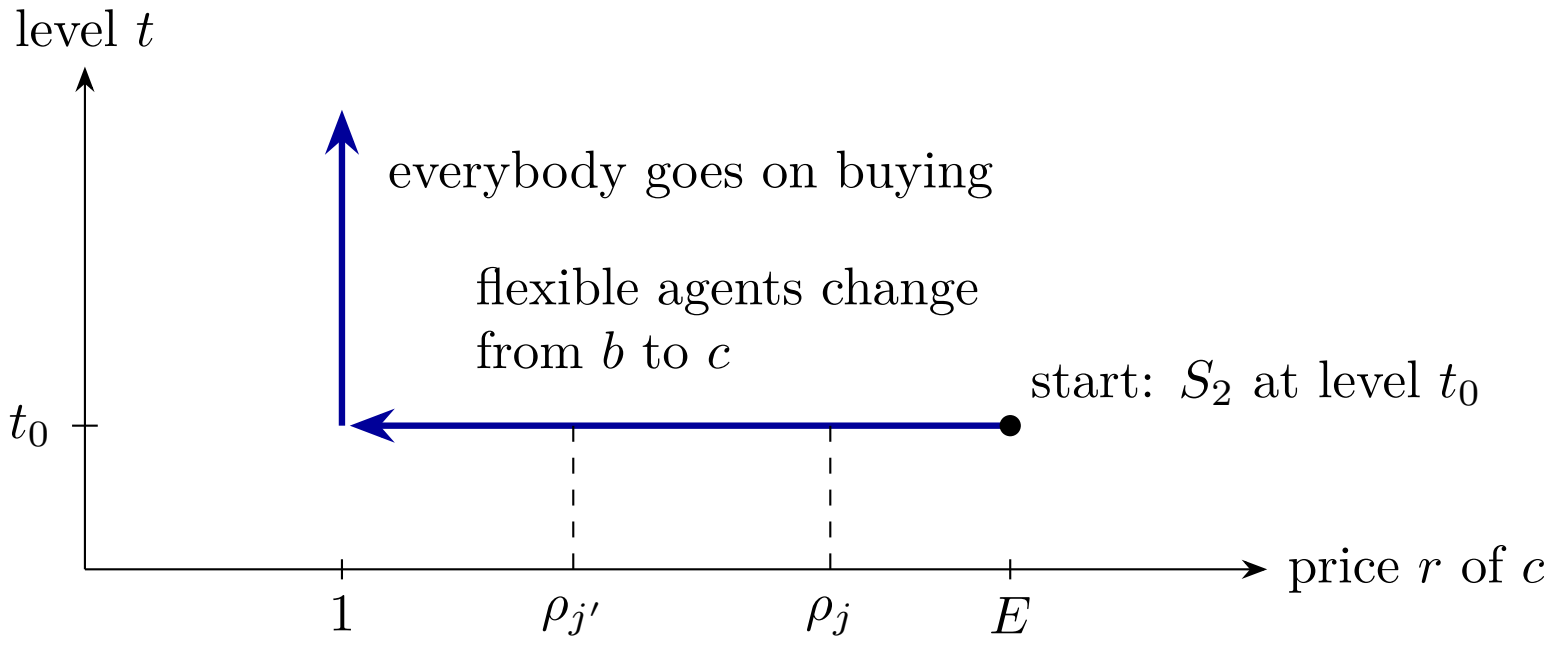

We consider pool states at price $r(\theta)$ and level $t(\theta)$ that satisfy
\begin{equation}\label{eq:C3m}
 v\ge1,\quad\text{and}\quad f+\rho_l(v-1)\ge U_l(t)\ \text{ for some poor agent } l .
\end{equation}
For $\theta=0$ the state at the beginning is an example, by \eqref{eq:W3}. There are only finitely many choices of types and numbers of goods, and for each of them the set of suitable $\theta$ is closed. It is also bounded, because \eqref{eq:C3m} implies $t(\theta)\le U_l(t)\le f+v$. So there is a maximal $\theta$ for which a pool state with \eqref{eq:C3m} exists. Among these states for the maximal $\theta$ we
choose one for which the following number, its \emph{progress}, is as large as possible: the number of agents who buy $c$, plus the number of goods $b$ and $c$ that have been bought by agents other than the flexible agents who buy $b$. Let $r$ and $t$ be the price and the level of this state, let $(f,v)$ be its pool and let $l$ be an agent as in \eqref{eq:C3m}. We show that one of the
Steps~1 to 4 gives a complete \EFXo{} allocation. Recall that $i_0$ has no bundle in a pool state; so the agents who buy goods in the following steps are different from $i_0$.

\step{Step 1: no poor agent objects to the pool.} Then \cref{lem:pool}~(i) gives a solution, since $l$ is satisfied.

\step{Step 2: some flexible agent $j$ who buys $b$ has $\rho_j=r$.} She has a bundle $ab^m$ with $m\ge t-D$. Let her buy $c$ instead, that is, she gives back the $m$ goods $b$ and wants $x$ goods $c$, where $t-D\le rx$, and $r(x-1)\le t-D$ if $x\ge1$. Then $\rho_l(x-1)\le\max(0,t-D)\le m$, and hence
\[ (f+m)+\rho_l(v-x)\ge f+\rho_l(v-1)\ge U_l(t) . \]
If $x\ge v$, then $f+m\ge U_l(t)\ge t$, so the state in which $j$ has $x$ goods $c$ contains at least $N_c$ goods $c$ and at most $N_b-t$ goods $b$, and \cref{lem:pool}~(ii) gives a solution. If $x<v$, we get a new pool state with pool $(f+m,v-x)$, $v-x\ge1$, and larger progress, even if $m=x=0$, because $j$ now buys $c$.
By the choice of our state it does not satisfy \eqref{eq:C3m}, so no poor agent objects to the new pool. But $l$ is satisfied by it, and \cref{lem:pool}~(i) gives a solution.

\step{Step 3: some agent is due to buy a good $c$ at time $t$.} We give her a good $c$. By \eqref{eq:C3m} $l$ is satisfied by the new pool $(f,v-1)$. If $v=1$, then $f\ge U_l(t)\ge t$, and the new state contains all $N_c$ goods $c$ and at most $N_b-t$ goods $b$, so \cref{lem:pool}~(ii) gives a solution. If $v\ge2$, the new state has larger progress, and we conclude as in Step~2.

\step{Step 4: $r=1$ and some agent is due to buy a good $b$ at time $t$.} All flexible agents buy $c$, since $\rho_j>1=r$. So the agent who wants to buy $b$ is poor. By \cref{lem:pool}~(iv) $f\ge1$. If she gets a good $b$, we have a pool state with pool $(f-1,v)$ and larger progress. As before, no poor agent objects to this pool. If some poor agent is satisfied by it, we are done by \cref{lem:pool}~(i). Otherwise
\[ f-1+\rho_{l'}v<U_{l'}(t)\qquad\text{for all poor agents } l' . \]
In this case we apply \cref{lem:M} to the pool state \emph{before} this purchase, with $U_{l'}=U^1_{l'}(t)$. We check the assumptions. \Cref{lem:rworld} shows that $U^1_{l'}(t)\ge t$, that all owners have sufficient utility and that nobody objects to a bundle. The bundles $b^y$ and $ab^o$ of poor agents are worth at least $t=U^1_{i_0}(t)$ to $i_0$. \eqref{eq:C3} follows from \eqref{eq:C3m}. For \eqref{eq:INQ}
we use \cref{lem:pool}~(v) and $U_{l'}(t)\le U^1_{l'}(t)$. This is possible: if $t>t_0\ge D$, then all flexible agents have at least one good $c$, and there is at least one flexible agent, so $v\le v_0-1$ by \eqref{eq:v}; if $t=t_0$, then $v\le v_0-1$ or $(v,t)=(v_0,t_0)$. The bundles are of the four kinds:
\begin{itemize}
\item $b$-stacks have poor owners and are of kind (1).
\item $c$-stacks have owners on the $c$-side, and $x\le t-D+d+1<t+1$. So they are of kind (2).
\item Bundles $a$ and $ac^x$ are of kind (3): $x\le t-D+1<t$ if $x\ge1$, and as in the proof of \cref{cor:easy} the owner is poor or satisfies $\alpha_{l'}>\rho_{l'}$.
\item Bundles $ab^o$ with $o\ge1$ belong to poor agents, and $o\le t-D+1$. So they are of kind (4), and if $o\ge f$, then $v<d<D$ by \cref{lem:pool}~(iii).
\end{itemize}
The bundle of $l_0$ contains no good $b$. So \cref{lem:M} gives a solution.

\step{Step 5: none of the above.} We show that this contradicts the choice of $\theta$, because the same choice of types and the same numbers of goods also give a pool state with \eqref{eq:C3m} for slightly larger $\theta$. Some poor agent objects to the pool, that is, a strict inequality holds, and this remains true for slightly larger~$\theta$.

Suppose first that $r>1$. Then the level stays the same and $r$ becomes slightly smaller. The choice of types is still allowed, since $\rho_j<r$ for all flexible agents $j$ who buy $b$. Nothing changes for the agents who buy $b$. Consider an agent who buys $c$, with starting time $s$ and $m$ goods. She is not due to buy, so $t<s+rm$, and this remains true. If $m\ge1$, we also need $s+r(m-1)\le t$. This is clear if $s=D$. For a $c$-stack
$s+r(m-1)=D+r(m-1-d)$. If $m-1\ge d$, this decreases with $r$; otherwise it is at most $D\le t$.

Now suppose that $r=1$. Then the price stays the same and the level $t$ becomes slightly larger. The inequalities $s+p(m-1)\le t$ remain true, and $t<s+pm$ holds for all agents, because nobody is due to buy. So it remains true as well.

This completes the proof of \cref{prop:last}.\qed

\section{Proof of the main theorem}\label{sec:assembly}

\begin{figure}[ht]
\centering
\begin{tikzpicture}[>=Stealth,font=\small,
 box/.style={draw,rounded corners=2pt,align=center,inner sep=4pt,fill=gray!7},
 sol/.style={draw=green!45!black,rounded corners=2pt,align=center,inner sep=4pt,fill=green!9}]
 \node[box] (start) at (0,0) {rounds of favourites removed\\ (\cref{lem:rounds})};
 \node[sol] (two) at (5.2,0) {two types\\ (\cref{thm:two})};
 \node[box] (first) at (0,-1.7) {contested type $a$: raise the price $E$\\ (\cref{sec:two-regimes})};
 \node[sol] (comp) at (-5.0,-3.6) {compatible price\\ (\cref{lem:tri})};
 \node[sol] (one) at (-1.75,-3.6) {one-agent event\\ (\cref{prop:one})};
 \node[box] (ex) at (1.65,-3.6) {exchange event\\ (\cref{sec:exchange})};
 \node[sol] (second) at (5.2,-3.6) {second regime\\ (\cref{prop:second})};
 \node[sol] (w1) at (-1.75,-5.5) {windows 1, 2, 3\\ (\cref{sec:windows,sec:which},\\ \cref{app:K1,app:K2b,app:table})};
 \node[sol] (last) at (3.2,-5.5) {last case\\ (\cref{sec:last})};
 \draw[->] (start) -- (two); \draw[->] (start) -- (first);
 \draw[->] (first) -- (comp); \draw[->] (first) -- (one); \draw[->] (first) -- (ex); \draw[->] (first) -- (second);
 \draw[->] (ex) -- (w1); \draw[->] (ex) -- (last);
 \draw[->] (first.east) .. controls (4.6,-1.2) and (4.6,-2.2) .. node[right,align=left] {rename $a\leftrightarrow c$\\ (at most once)} (first.south east);
\end{tikzpicture}
\caption{The structure of the proof.}
\label{fig:overview}
\end{figure}
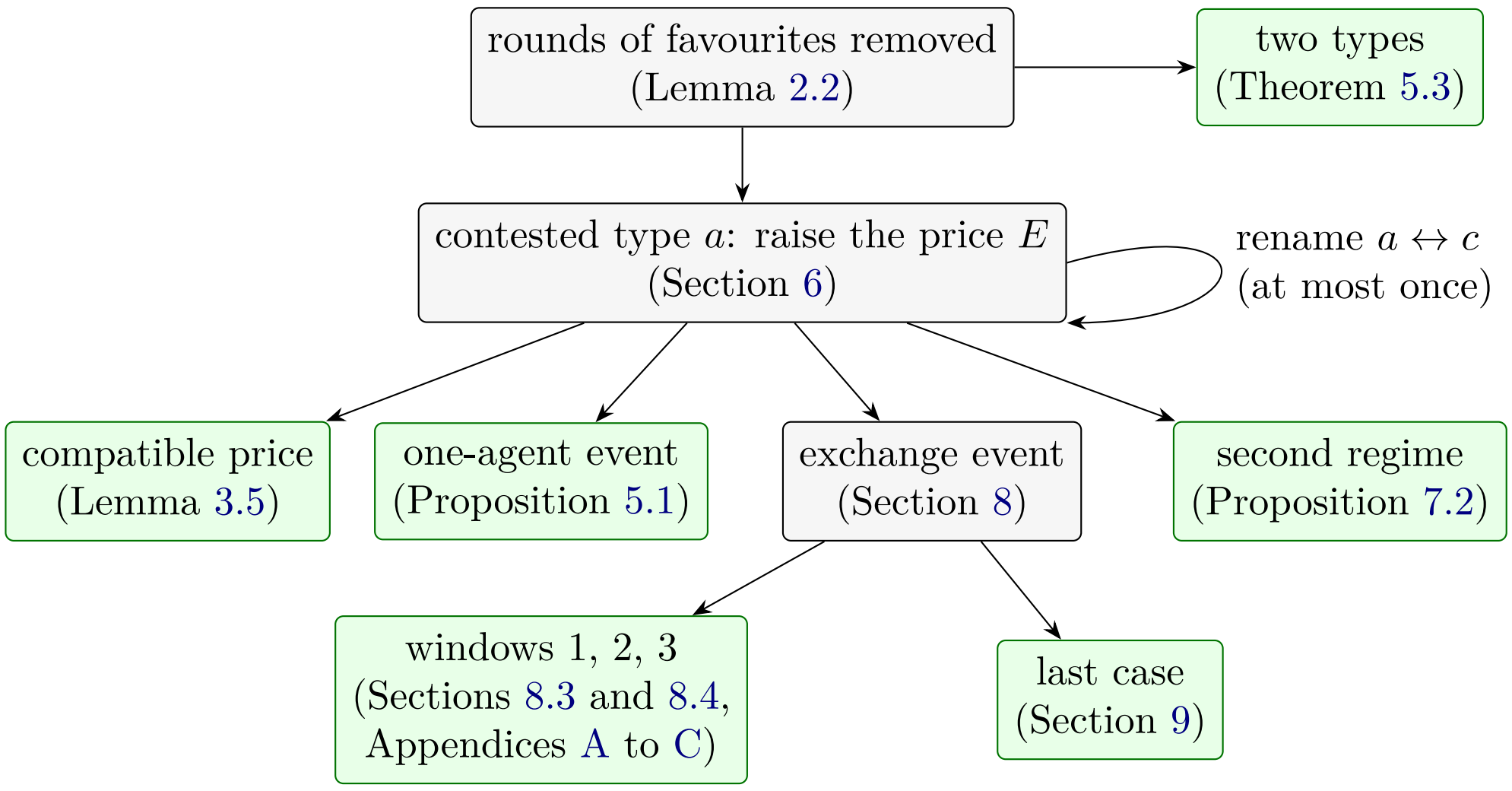

We collect the parts of the proof; \cref{fig:overview} shows how they depend on each other.

\begin{proof}[Proof of \cref{thm:main}]
By \cref{sec:generic} we may assume that the values are generic. By \cref{lem:rounds} we may take away rounds of favourite goods as long as possible. Then either at most two types are left, and \cref{thm:two} gives a complete \EFXo{} allocation, or some type is contested. We call it $a$, so that \eqref{eq:contested} holds. By \cref{cor:remaining} there are two situations to be considered. If there is an exchange event at a price $E>1$ with $D>E$, then \cref{prop:exchange} gives a complete \EFXo{}
allocation. If the world at price $F$ satisfies (P) and $N_c\ge|C|$, then \cref{prop:second} does.
\end{proof}

\section{The formal proof}\label{sec:lean}

\Cref{thm:main} has been formalized in Lean~4~\cite{dMU21}, version \lean{v4.37.0-rc2}, using Mathlib~\cite{mathlib20}, version \lean{v4.37.0-rc2}. The proof consists of 27 modules with about 10{,}500 lines. It is available, together with the sources of this paper, at
\begin{center}\url{https://github.com/Weittgenstein/efx-three-types-lean}.\end{center}
The precise statement and instructions for checking it are in \cref{app:statement}.

\subsection{What has been checked}

The formal statement is
\begin{lstlisting}
theorem EFX.Clock.three_types {n : $\mathbb{N}$} (hn : 0 < n) (sizes : Fin 3 $\to$ $\mathbb{N}$)
    (w : Fin n $\to$ Fin 3 $\to$ $\mathbb{R}$) (hw : $\forall$ i t, 0 $\le$ w i t) :
    $\exists$ owner : EFX.Goods sizes $\to$ Fin n,
      EFX.IsEFX0 (fun i g => w i g.1) owner
\end{lstlisting}
Here \lean{sizes t} is the number of goods of type $t$, a good is a pair \lean{g} whose first component \lean{g.1} is its type, and \lean{w i t} is the value of a good of type $t$ for agent $i$. An allocation is a function \lean{owner} that assigns an agent to every good, so it is automatically complete. The definition of \lean{IsEFX0} is given in \cref{app:statement} and says the same as \cref{thm:main}. A second theorem, \lean{three\_types\_goods}, states
the result for an arbitrary finite set of goods on which the valuations have at most three different columns.

\paragraph{What this guarantees.} Every step from the axioms to the two statements has been checked by the kernel of Lean. The proof contains no gaps (\lean{sorry}), and its only axioms are the three standard axioms \lean{propext}, \lean{Classical.choice} and \lean{Quot.sound} of Lean and Mathlib. It does not use \lean{native\_decide}, and it does not rely on certificates found by a computer search. The compiled modules have been replayed with the tool \lean{leanchecker}, and
the two theorems have been exported with everything they depend on and checked by two more programs, \lean{nanoda}~\cite{nanoda} and \lean{con-leche}~\cite{conleche}. The same procedure rejects versions of the proof into which an error, a \lean{sorry} or an additional axiom has been inserted on purpose. We note that \lean{con-leche} is itself written in Lean and, according to its documentation, was implemented by the AI system Claude under human
supervision; \lean{nanoda} is written in Rust.

\paragraph{What this does not guarantee.} No program can check that the formal statement is the one that we want to prove. For this the reader has to compare the statement and the few definitions in \cref{app:statement} with the usual definitions. This can be done without reading any part of the proof. The formal proof also says nothing about the correctness of the \emph{text} in \cref{sec:prelim,sec:clocks,sec:insertion,sec:one,sec:two-regimes,sec:second,sec:exchange,sec:last,sec:assembly} and
\cref{app:K1,app:K2b,app:table}. This text follows the same line of argument, but it was written for human readers, and it deviates from the formal proof in some places, which are listed below. Finally, the formal proof does not support any claims beyond the existence of the allocation, for instance about algorithms.

\subsection{How the text and the formal proof correspond}

\Cref{tab:lean} lists the main steps. All names have the prefix \lean{EFX.}, and the names of the modules are given in the last column.

\begin{table}[t]
\centering\footnotesize
\renewcommand{\arraystretch}{1.15}
\begin{tabularx}{\textwidth}{@{}>{\raggedright\arraybackslash}X>{\raggedright\arraybackslash}p{2.9cm}>{\raggedright\arraybackslash}p{4.9cm}>{\raggedright\arraybackslash}p{2.2cm}@{}}
\toprule
step & in the text & Lean & module\\
\midrule
generic values, limits & \cref{sec:generic} & \lean{Clock.exists\_gen}, \lean{Clock.good\_generic}, \lean{Clock.goodAt\_closed} & \lean{ThreeTypes}\\
rounds of favourites & \cref{lem:rounds} & \lean{Rounds.top\_round}, \lean{Reduce.goodAt\_of\_contested} & \lean{Rounds}, \lean{Reduce}\\
two types & \cref{thm:two} & \lean{TwoTypes.two\_types\_efx0} (different proof) & \lean{TwoTypes}\\
every state is \EFXo & \cref{lem:price,lem:level} & \lean{Clock.acc\_price}, \lean{Clock.acc\_level} & \lean{Clock}\\
trichotomy, critical pairs & \cref{lem:tri,lem:pair} & \lean{Sched.tri}, \lean{Sched.critical\_pair} & \lean{Sched}\\
first regime, renaming & \cref{prop:first,prop:rename} & \lean{Clock.stage1}, \lean{Clock.adjacent}, \lean{Clock.contested} & \lean{Stage1Top}, \lean{Top}\\
second regime & \cref{lem:level2,prop:second} & \lean{Clock.acc\_level2}, \lean{Clock.event2}, \lean{Clock.stage2} & \lean{Stage2}, \lean{Stage2Top}\\
insertion, covering lemma & \cref{lem:procedure,lem:cover} & \lean{Insert.insertion}, \lean{Insert.cover\_point}, \lean{Insert.cover\_sum} & \lean{Insert}\\
blocked sources & \cref{lem:blocked} & \lean{Clock.blocked\_cost} & \lean{Clock}\\
one-agent event & \cref{prop:one} & \lean{Clock.single\_event} & \lean{Single}\\
case analysis & \cref{prop:exchange} & \lean{Clock.Ev.table} & \lean{Table}\\
window 1 & \cref{prop:K1} & \lean{Clock.K1\_window} & \lean{K1}\\
windows 2 and 3 & \cref{prop:K2b} & \lean{Clock.K2b\_window}, \lean{Clock.direct\_b} & \lean{K2b}\\
inserting goods $c$ & \cref{lem:M} & \lean{Clock.MH.good} & \lean{LemmaM}\\
$r$-worlds, flip & \cref{lem:rworld,lem:rswitch,lem:flip} & \lean{Clock.good\_of\_lev}, \lean{Clock.r\_event}, \lean{Clock.flip} & \lean{Rworld}, \lean{Flip}\\
the path & \cref{sec:path} & \lean{Clock.WLH.core}, \lean{Clock.WLH.good} & \lean{WL2b}\\
main theorem & \cref{thm:main} & \lean{Clock.exchange\_solved}, \lean{Clock.goodAt\_three}, \lean{Clock.three\_types} & \lean{ThreeTypes}\\
\bottomrule
\end{tabularx}
\caption{The main steps of the proof in this paper and in the formal proof.}
\label{tab:lean}
\end{table}

The most important differences are the following.
\begin{itemize}
\item \emph{Two types.} The formal proof of \cref{thm:two} follows the algorithm of Gorantla, Marwaha and Velusamy~\cite{GMV23}. The proof in \cref{sec:one} has not been formalized separately. (The one-agent event has been, for the case with three types.)
\item \emph{Conditions \textup{(P)} and \textup{(Q)}.} In the formal proof they are not expressed by the times $\tau_b,\tau_c$ but by the states: every state at any level that contains at least $N_b$ goods $b$ contains at least $N_c+1$ goods $c$, and similarly for (Q).
\item \emph{Critical events and genericity.} In the text, genericity is used in \cref{lem:events,prop:second,lem:flip} to show that the two worlds at a critical price differ only for one or two agents. The formal proof does not need this. It connects two worlds with (P) and (Q) at the same price by a path on which, in each step, one agent changes her type or two agents exchange a token, and finds two consecutive worlds with (P) and (Q) on this path (\lean{Clock.adjacent}, \lean{Clock.stage2}, \lean{Clock.flip}). Genericity is still used in other places, for instance at the price~$F$ (\lean{Clock.exists\_F}, \lean{Clock.at\_F}) and for the exchange events (\lean{Clock.exchange\_solved}). The formal condition (\lean{Clock.GenW}) is weaker than \cref{def:generic}: two products of three values must be different if one of them has a factor that does not occur in the other.
\item \emph{Goods that are due at the same time.} In \cref{sec:two-worlds} we only require that all goods $b$ are bought before the goods $c$ and that the virtual purchase of $c$ is the last one. The formal proof (\lean{Clock.prio}) also fixes an order among the goods $b$: first the token of $i_0$, then the $b$-tokens of poor agents, then the other agents who buy $b$.
\item \emph{The order of cases.} In \cref{app:table} the cases of an exchange event are sorted by the last moments at which $\Conem$ and $\Ctwo$ hold. The formal proof considers the last state at which at least one of the two conditions holds, and distinguishes cases there. The inequalities are the same.
\item \emph{Window 1.} The two alternatives in \cref{prop:K1} are one statement with a parameter in the formal proof, similar to $\delta$ in \cref{app:K1}.
\end{itemize}

\section{The role of AI and the history of the proof}\label{sec:ai}

This section describes how the result was obtained. It is based on the records of the project.

\paragraph{What was done by the AI system.} The work was done with Claude, a family of AI models developed by Anthropic, used through the command-line tool Claude Code. The models were Claude Opus~5.5 (from 14 to 23 December 2026) and Claude Opus~5.6 (from 23 December 2026). The system proposed the statement as a goal, found the idea of prices and clocks and the covering lemma, wrote the proof, wrote programs for experiments, wrote the complete Lean formalization and the scripts for checking it, searched the
literature, and wrote the text of this paper, including this section. The proof was found and formalized between 24 and 26 December 2026.

\paragraph{What was done by the human author.} The author set the goal of the project and the rules for the work, provided the computer and approved the use of computing time, agreed to the directions proposed by the system, arranged for critical reviews in separate AI sessions and passed on their reports, and decided that the proof should be formalized and that this paper should be written. According to the records, the author did not write parts of the proof, the programs or the formalization, and did not check
the proof line by line. The author takes responsibility for this publication.

\paragraph{Reviews by AI.} There were ten rounds of critical review by separate AI sessions, which used the model Gemini~4 Neon by Google. Two of the first nine rounds concerned the theorem of this paper. The tenth was a review of the complete paper, the formal proof and the repository before publication. The early reviews found real defects: an early version of \cref{lem:M} was false as stated because assumptions were missing, the argument for another lemma was incorrect, a test program did not follow the written proof, and a checking script could be circumvented. All of them were repaired, and none of them affected the truth of the theorem. The last review found no error that affects a result, but some omissions, for instance boundary cases that were not mentioned; they have been corrected. These reviews are not a
substitute for peer review by humans, which has not taken place.

\paragraph{Errors on the way.} The first version of the proof was tested by a program that followed the case analysis on $82.9$ million cases. In 22 of them it failed. Four failures were caused by exact ties, which generic values exclude, but the other 18 revealed a real gap in the argument. More gaps were found when the proof was written down in detail and when it was formalized; in particular the treatment of the last case (\cref{sec:last}) was replaced by a new argument. We mention this because it illustrates why we
do not consider numerical experiments or an informal proof by an AI system as sufficient evidence. The experiments are not part of the proof, and they tested an older version of it.

\paragraph{Why the result can be trusted.} In our opinion the main reason is the formal proof. A reader who wants to be sure that \cref{thm:main} is true does not have to trust the AI system or the author. It is enough to compare the formal statement with the intended one and to run the checks described in \cref{app:statement}, which rely on the correctness of the proof checkers. The text of the proof is meant to explain \emph{why} the theorem is true, and we are grateful for reports of errors or unclear passages in it.

\section{Discussion}\label{sec:discussion}

\subsection{Relation to market equilibria}\label{sec:market}

In a Fisher market, agents have budgets, goods have prices, and in an equilibrium all goods are sold and every agent only buys goods with the maximum value per unit of money. Barman, Krishnamurthy and Vaish~\cite{BKV18} use integral equilibria of such markets for indivisible goods: if the amount that an agent spends is at least the amount spent by any other agent, up to the price of one good, then the allocation is envy-free up to one good. Fisher markets have also been used for EFX when the goods take only two different values~\cite{GM23,LZ26}.

In our timetables, too, every agent buys $b$ or $c$ according to the best value per unit of money, and the bundles have the same price up to the last good. For two types of goods, a compatible world is in fact an equilibrium for the budgets that are spent. The following points are different.
\begin{itemize}
\item \emph{Rationing.} The good $a$ is not sold to everybody who wants it at its price. Each agent gets at most one, and exactly $T$ agents do. A holder with $\alpha_l>\lambda_lD$ would like to spend more money on goods $a$. Instead she spends the rest on her second choice, and keeps a surplus $u_l$. So our states are not equilibria.
\item \emph{Sensitivity to the last good.} For \EFXo{} it is not enough that the amounts spent are equal up to \emph{some} good; they have to be equal up to the \emph{cheapest} good in the eyes of every other agent. This is guaranteed by the clock, which buys the goods in the order of time, together with $D\ge E\ge1$.
\item \emph{Indivisibility.} Roughly speaking, with divisible goods one could solve a critical event by splitting the purchases of one agent between $b$ and $c$, or by splitting a good $a$ between two agents. The events in \cref{sec:one,sec:exchange} are what remains of this in the indivisible setting, and most of the work in this paper is spent on them.
\end{itemize}

\subsection{Open problems}

\paragraph{Four and more types.} Whether \EFXo{} allocations exist for $t\ge4$ types of goods is open, as far as we know. Our proof uses $t=3$ in several ways. After one type has been identified as contested, only one relative price is left, and a critical price is found by a connectedness argument on an interval. At this price two timetables differ for at most two agents. With four types there are at least two relative prices, and one would need a two-dimensional substitute for \cref{lem:pair}, with more
complicated critical events. Moreover several types can be contested at the same time in more complicated ways. We do not know whether these are obstacles of the method or of the problem. For chores, three types already admit instances without EFX allocations~\cite{HT26}.

\paragraph{Algorithms.} Our theorem is about existence. The proof uses limits for non-generic values and extremal choices, for example of the parameter $\theta$ in \cref{sec:path}. The prices at which critical events can occur form an explicit finite set, given by the values, and it is conceivable that the proof can be turned into an efficient algorithm. We have not analysed this, and in particular we do not claim a polynomial running time. For two types there are efficient algorithms~\cite{GMV23,DDIS26}.

\paragraph{Efficiency.} For two types and positive valuations there are always EFX allocations that are Pareto optimal~\cite{DDIS26}. We do not know if this is true for three types. Our construction does not give any such guarantee, since the insertion procedure ignores efficiency.

\paragraph{A simpler proof.} The proof for two types is short, and so is the treatment of one-agent events. The exchange of a token takes most of the space. It would be desirable to have a more uniform argument for it, perhaps one in which the cases in \cref{tab:cases} are instances of a single choice.

\appendix
\crefalias{section}{appendix}
\crefalias{subsection}{subappendix}
\section{Window 1}\label{app:K1}

In this appendix we prove \cref{prop:K1}. We use the notation of \cref{sec:exchange}.

\subsection{Who can object to \texorpdfstring{$W$}{W}?}

We begin with a lemma that tells us who can object to the bundle $W$ of window~1. It will also be used in \cref{app:table}.

\begin{lemma}\label{lem:valid}
Suppose that $\Cone$ and \eqref{eq:H2} hold, and that one of the two alternatives in \cref{prop:K1} is satisfied. Then
\begin{equation}\label{eq:poorH2}
 h+\rho_i(w-1)\le U_i(t)\qquad\text{for all poor agents } i,
\end{equation}
and only flexible agents can object to the bundle $W=c^wb^p$ of window~1. If \eqref{eq:H3} holds, a flexible agent $g$ objects if and only if $p\ge1$ and $\rho_gw+p-1>U_g(t)$.
\end{lemma}
\begin{proof}
Let $i$ be poor. If \eqref{eq:H3} holds, then, since $f+\rho_iv=h+\by+\rho_i(w-\bx)$,
\[ h+\rho_i(w-1)\le U_i(t)+\rho_i(\bx-1)-\by\le U_i(t) \]
by \eqref{eq:counts}. In the second alternative we get in the same way $h+\rho_i(w-1)\le U_i(t)+\rho_i\bx-\by$. We have to show $\rho_i\bx\le\by$, and we may assume $\bx\ge1$. The virtual purchase of $c$ is the last one at any given time, and the next purchase at time $t$ belongs to a common agent. So the last virtual
purchase of $c$ happened before time $t$, that is, $D+E(\bx-1)<t$, and hence $\by\ge t-D>E(\bx-1)\ge\bx-1$. Since $\by$ and $\bx$ are integers, $\by\ge\bx\ge\rho_i\bx$. This proves \eqref{eq:poorH2}.

By \cref{lem:short}~(iii) $w\ge1$, so $W$ contains a good $c$. For a poor agent $i$ the cheapest good of $W$ is $c$, and $\tr iW=\rho_i(w-1)+p\le\rho_i(w-1)+h\le U_i(t)$. For an agent $l$ on the $c$-side the cheapest good is $b$ if there is one. If $p\ge1$, then
$p-1<U_\kappa(t)-\rho_\kappa w\le U_l(t)-\rho_lw$ by the choice of $\kappa$, so $\tr lW=\rho_lw+p-1<U_l(t)$. If $p=0$, then $\tr lW=\rho_l(w-1)\le U_l(t)$ by \eqref{eq:H2}.

Let $g$ be flexible. If $p\ge1$, then $\tr gW=\rho_gw+p-1$. If $p=0$ and \eqref{eq:H3} holds, then $\tr gW=\rho_g(w-1)\le U_g(t)-f+\rho_g(\bx-1)\le U_g(t)$, since $f\ge\by\ge\rho_g(\bx-1)$.
\end{proof}

\subsection{Preparations}

From now on we assume that window~1 is valid. Let $\delta=0$ in the first alternative of the proposition and $\delta=1$ in the second one. Since $f=h+\by$ and $v=w-\bx$, both alternatives say that
\begin{equation}\label{eq:H3d}
 h+\by+\rho_g(w-\delta-\bx)\le U_g(t)\qquad\text{for all $g$ on the $b$-side,}
\end{equation}
and we have $w\ge\max(\bx,1)$ by \cref{lem:short}, and $w\ge\bx+\delta$ because $v\ge1$ if $\delta=1$.

We start from the base of window~1. First we give a good $b$ to every agent who is due to buy $b$ at time $t$ and has not done so, including $i_0$ with her token bundle. The bundles of these agents have price exactly $t$, so by \cref{lem:due} nobody objects. The goods are taken from the $h-p$ leftover goods, and if these are used up, we have a complete \EFXo{} allocation. If $\delta=1$, there is nothing to do, since the goods $b$ are bought before the
goods $c$. From now on the \emph{base} is the allocation after these purchases, and $h$ and $\by$ denote the numbers after them. The number $\Lambda=h-p$ of leftover goods and the left-hand sides of \eqref{eq:poorH2}, \eqref{eq:H2} and~\eqref{eq:H3d} have not increased, so these inequalities still hold; note that $h+\by$ does not change if $i_0$ gets a good. The first two of them say that
\begin{equation}\label{eq:A3}
 h+\rho_l(w-1)\le U_l(t)\qquad\text{for all $l$ who are poor or on the $c$-side.}
\end{equation}
For $l=l_0$, where $U_{l_0}(t)=\lambda_{l_0}t$, this gives
\begin{equation}\label{eq:A2}
 E(w-1)\le t .
\end{equation}

\step{The base.} Now all $b$-stacks have the same number $y_0$ of goods, where $y_0-1\le t<y_0$. If $t\ge D$, all $b$-tokens (including that of $i_0$) have the same number $o=\by\ge1$ of goods $b$, where $D+o-1\le t<D+o$. If $t<D$, then $o=\by=0$. A $c$-token has $m\in\{\bx,\bx+1\}$ goods $c$, and $m=\bx+1$ is only possible if $t=D+E\bx$, because the virtual token buys after all others. For a base bundle $X$ let
$e_X=\pi(X)-t$. In particular $e_W=Ew+p-t$. We have $e_X\ge0$ for all $X$; for $W$ this follows from $p\ge0$ if $t\le Ew$, and from $p\ge U_\kappa(t)-\rho_\kappa w\ge\lambda_\kappa(t-Ew)\ge t-Ew$ if $t>Ew$. For $t\ge D$ let
\[ e_b=y_0-t,\qquad e_a=D+o-t;\qquad 0<e_b\le1,\quad0<e_a\le1 . \]
These are the values of $e_X$ for the $b$-stacks and the $b$-tokens.

\step{Counting.} Suppose that the insertion of the $\Lambda$ goods $b$ is stuck. Every base owner $r\ne\kappa$ of a bundle $X$ has utility exactly $\lambda_r(t+e_X)+u_r$, and by \cref{lem:price} every bundle $X'$ satisfies $V_r(X')\le\lambda_r(t+e_{X'})+u_r$. So \cref{lem:cover} can be applied with $X_0=W$; the condition \eqref{eq:cover-cond} is not needed for $r=\kappa$. Let $Y$ be a source with minimal $e_Y$. As
at least one good is left, we get
\begin{equation}\label{eq:A1count}
 h=p+\Lambda\ \ge\ p+1+q_Y+\pos{e_Y-e_W} .
\end{equation}
For every source $Z$ we have $h\ge p+1+q_Z$ and, by \cref{lem:blocked},
\begin{equation}\label{eq:A2block}
 1+q_Z+e_Z>E .
\end{equation}

\subsection{Only \texorpdfstring{$c$}{c}-tokens can be sources}

\step{(i) $W$ is not blocked.} An agent $l$ who does not see $W=c^wb^p$ is poor. If she objects to $W$ with one more good $b$, then $\rho_l(w-1)+p+q_W+1>U_l(t)$. But $p+q_W+1\le h$, so this contradicts \eqref{eq:A3}.

\step{(ii) A $c$-stack is not blocked.} Suppose that the source $Z=c^x$ is blocked by $l$. Then $l$ is poor, $x\ge1$, and
\[ \rho_l(x-1)+q_Z+1>U_l(t)\ge h+\rho_l(w-1)\ge p+1+q_Z+\rho_l(w-1), \]
so $p<\rho_l(x-w)<x-w$ and in particular $x-w\ge1$. We also know $E(x-1)\le t$. If $x-w\ge2$, then $t>Ew$ and $p\ge U_\kappa(t)-\rho_\kappa w\ge t-Ew\ge E(x-w-1)>x-w-1$, so $p\ge x-w$, a contradiction. If $x-w=1$, then $p=0$. So $\kappa$ needs no goods $b$, that is, $\lambda_\kappa t\le U_\kappa(t)\le\rho_\kappa w=\lambda_\kappa Ew$, and with $Ew=E(x-1)\le t$ we get $t=Ew$. Moreover the displayed inequality gives $h+\rho_l(w-1)<\rho_lw+q_Z+1$, so $h\le q_Z+1$. This means
that all goods inserted so far are in $Z$, and $W=c^w$ has not received any. Every agent $r$ has utility at least $U_r(t)\ge\lambda_rEw\ge\rho_rw$, so nobody envies $W$, and $W$ is a source. By (i) it is not blocked, which contradicts the assumption that we are stuck.

\step{(iii) $b$-tokens, and $c$-tokens without goods $c$, are not blocked.} Suppose that $Z=ab^{o'}$ is a base bundle with $o'\in\{0,o\}$ and that it is blocked by $l$. Then $\alpha_l<1$ and $o'+q_Z+1>U_l(t)\ge t$. But \eqref{eq:H3d} for $g=i_0$ gives $t\ge h+\by\ge p+1+q_Z+o$, a contradiction.

A $b$-stack is seen by everybody, so it is not blocked. Therefore \emph{all sources are $c$-tokens with at least one good $c$}. In particular $t\ge D$ and $o=\by\ge1$. Let $Y=ac^m$ with $m\ge1$, so
\[ e_Y=D+Em-t . \]

\subsection{The number of goods \texorpdfstring{$c$}{c} in \texorpdfstring{$W$}{W}}

\step{(iv) We have $w\ge m'+1$ for the number $m'$ of goods $c$ in any $c$-token.} By \eqref{eq:A1count} and $p-e_W=t-Ew$, and then by \eqref{eq:H3d} for $g=i_0$ and by \eqref{eq:A2block}
\begin{equation}\label{eq:A4}
 E<1+q_Y+e_Y\le h-p+e_W=h+Ew-t\le Ew-\by-\rho_{i_0}(w-\delta-\bx) .
\end{equation}
If $w=\bx$, then $\delta=0$ and $\bx\ge1$, since $w\ge\bx+\delta$ and $w\ge1$, and the right-hand side is $E\bx-\by\le E$ by \eqref{eq:counts}, a contradiction. So $w\ge\bx+1$. This is the claim if $m'=\bx$. If $m'=\bx+1$, then $t=D+E\bx$ and therefore $\by\ge t-D=E\bx$. If we had $w=\bx+1$, the right-hand side of \eqref{eq:A4} would be at most $E(\bx+1)-E\bx=E$. So $w\ge\bx+2$.

\step{(v) $Y$ is not blocked by an agent $l$ on the $c$-side.} Otherwise $\alpha_l<1$, the good $a$ is the cheapest one for $l$, and $\rho_lm+q_Y+1>U_l(t)\ge h+\rho_l(w-1)\ge p+1+q_Y+\rho_l(w-1)$. So $m>w-1$, which contradicts (iv).

\step{(vi) Some agent on the $c$-side uses a bundle without goods $c$.} In the base every bundle with a good $c$ belongs to an agent on the $c$-side. So the number of such bundles is at most the number of agents on the $c$-side. Poor agents do not see these bundles, so they never hold one. The bundle of $i_0$ in the base, a $b$-token, is not a source. We go from it to an agent who envies it, then to an agent who envies the bundle of this
agent and so on, until we reach a source, which contains a good $c$. So somewhere on this way an agent $r$ who holds a bundle with a good $c$ envies a bundle without $c$. If $r$ is on the $c$-side, we are done. Otherwise $r$ is flexible. Since she holds one of the bundles with a good $c$, at least one agent on the $c$-side does not hold such a bundle, so she holds one without $c$.

\step{(vii) $Y$ is not blocked by a flexible agent $l$.} Suppose that it is. Then $\alpha_l<1$, $u_l=0$ and $\rho_lm+q_Y+1>U_l(t)=t$. We insert \eqref{eq:A1count} in \eqref{eq:H3d} for $g=l$, and use $p-e_W=t-Ew$, $e_Y=D+Em-t$ and $\by\ge t-D$:
\[ t\ge p+1+q_Y+e_Y-e_W+\by+\rho_l(w-\delta-\bx)\ge t+1+q_Y-E(w-m)+\rho_l(w-\delta-\bx) . \]
So $1+q_Y\le E(w-m)-\rho_l(w-\delta-\bx)$, and therefore $t<\rho_lm+q_Y+1\le E(w-m)+\rho_l(m+\bx+\delta-w)$. With \eqref{eq:A2} we obtain
\[ E(m-1)<\rho_l(m+\bx+\delta-w) . \]
The left-hand side is not negative, so the bracket on the right is positive, and since $\rho_l<E$ we get $m-1<m+\bx+\delta-w$, that is, $w\le\bx+\delta$. By (iv) this is impossible for $\delta=0$. So $\delta=1$, $w=\bx+1$, and again by (iv) all $c$-tokens have exactly $\bx=m\ge1$ goods~$c$.

The agent $l$ is not a holder because $\alpha_l<1$, so she has a $b$-stack in the base. Her utility is at least $y_0$, and hence
\begin{equation}\label{eq:star}
 \rho_lm+q_Y+1>y_0 .
\end{equation}
By \eqref{eq:H3d} for $g=i_0$ we have $h+o\le t<y_0$, so $h+o+1\le y_0$. By (vi) there is an agent $g$ on the $c$-side who uses a bundle $X$ without goods $c$. Since $t\ge D>0$ and $m\ge1$, all base bundles of agents on the $c$-side contain a good $c$. So $X$ is not the base bundle of $g$, and by \cref{lem:uses} its present value for her is larger than $U_g(t)$. All $c$-tokens contain a good $c$, so $X$ is a $b$-stack or a $b$-token. Also $h\ge1+q_Y+q_X$.

If $X$ is a $b$-stack, then by \eqref{eq:A3} $y_0+q_X>U_g(t)\ge h+\rho_g(w-1)\ge1+q_Y+q_X+\rho_gm$, so $y_0>1+q_Y+\rho_gm>1+q_Y+\rho_lm$, which contradicts \eqref{eq:star}. If $X$ is a $b$-token, then $g$ sees the good $a$, so she also sees the source $Y$. She does not envy it, and her utility is at most the present value of $X$. Hence $o+q_X\ge\rho_gm+q_Y>Em+q_Y$, and
\[ y_0\ge h+o+1\ge2+q_Y+q_X+o>2+2q_Y+Em>\rho_lm+q_Y+1 , \]
which again contradicts \eqref{eq:star}.

\subsection{A poor agent blocks \texorpdfstring{$Y$}{Y}}

By (v) and (vii) the source $Y$ is blocked by a poor agent $i$. Let $v_i$ be her present utility. For her the cheapest good of $ac^mb^{q_Y+1}$ is $a$ or $c$, so
\begin{equation}\label{eq:vi}
 v_i<\max(\alpha_i,\rho_i)+\rho_i(m-1)+q_Y+1 .
\end{equation}

\step{(viii) We have}
\begin{equation}\label{eq:A8}
 1+q_Y+e_Y\ge E+\max(e_a,e_b)\qquad\text{and}\qquad 1+q_Y+e_Y>E+e_b .
\end{equation}
Agent $i$ does not see any good $c$. So now she holds a $b$-stack, a $b$-token or a $c$-token without goods $c$. We distinguish two cases.

\emph{Case 1: her base bundle is a $b$-token, or she now holds a bundle with the good $a$.} We claim that $\alpha_i\ge1$ and $v_i\ge\alpha_i+o$. This is clear if her base bundle is a $b$-token, and also if she sees and holds a $b$-token. Otherwise she has a $b$-stack in the base and now holds a $c$-token $ab^{q_X}$ without goods $c$. This is only possible for $t=D$, and then $o=1$. She sees the good $a$, so $\alpha_i\ge1$, and by \cref{lem:uses}
$\alpha_i+q_X>y_0>D\ge\alpha_i$, so $q_X\ge1=o$. This proves the claim. By \eqref{eq:vi} $o<\rho_i(m-1)+q_Y+1$. If $m=1$, this means $o\le q_Y$; if $m\ge2$, it implies $o<m+q_Y$ because $\rho_i<1$. In both cases $q_Y+m\ge o+1$. Hence
\[ 1+q_Y+e_Y=(D+o-t)+1+(q_Y+m-o)+(E-1)m\ge e_a+2+(E-1)=E+1+e_a, \]
which is larger than $E+\max(e_a,e_b)$.

\emph{Case 2: in the base and now she holds a $b$-stack.} Then $v_i\ge y_0$ and $\max(\alpha_i,\rho_i)\le D$, because she is not a holder. So \eqref{eq:vi} gives $y_0<D+\rho_i(m-1)+q_Y+1$, and
\[ 1+q_Y+e_Y>y_0-D-\rho_i(m-1)+D+Em-t\ge e_b+E . \]
Moreover $q_Y+m\ge q_Y+1+\rho_i(m-1)>y_0-D>t-D\ge o-1$, so $q_Y+m\ge o$ and $1+q_Y+e_Y=(D+o-t)+1+(q_Y+m-o)+(E-1)m\ge e_a+E$.

\step{(ix) No agent $j$ who is not poor uses a bundle of the form $ab^y$,} where $y$ includes the inserted goods. Suppose that $j$ uses such a bundle $X$. Then $\alpha_j\ge1$, because $j$ sees $X$ or is a holder in the base. So $j$ sees $Y$ as well and does not envy it. Her utility is at most the present value of $X$, hence $y\ge\rho_jm+q_Y>m+q_Y$, that is, $y-q_Y\ge m+1$. On the other hand $i$ holds $X$ or does not object to $X$, so
$v_i\ge\tr i{ab^y}=\max(\alpha_i,1)+y-1$. With \eqref{eq:vi} we get $y-q_Y<2+\rho_i(m-1)$, and so $y-q_Y\le m$, a contradiction.

\step{(x) The contradiction.} By (vi) and (ix) some agent on the $c$-side uses a $b$-stack. For an agent $g$ on the $c$-side let $e(g)$ be the number $e_X$ of her base bundle $X$ if $g\ne\kappa$, and let $e(\kappa)=0$. Among the agents on the $c$-side who use a $b$-stack we choose $g$ such that $e(g)$ is maximal. She uses $X=b^{y_0}$ with $q_X$ additional goods. Her utility in the base is at least $U_g(t)+e(g)$, so by \cref{lem:uses} and \eqref{eq:A3}
\[ y_0+q_X>U_g(t)+e(g)\ge h+\rho_g(w-1)+e(g) . \]
Let $R=\sum_{Z\ne X,Y}q_Z$. Then $h\ge p+1+q_Y+q_X+R$. Moreover $p+\rho_g(w-1)\ge p+E(w-1)=t+e_W-E$. So
\begin{equation}\label{eq:A7}
 1+q_Y+R+e_W+e(g)<E+e_b .
\end{equation}
Let $\mu=\max(e_W,e(g))\le e_W+e(g)$. For $\theta\in(\mu,e_Y]$ \cref{lem:cover}, with $X_0=W$, gives a base bundle $X_1$ whose base owner $r$ uses a bundle $X'$ such that $e_{X'}<\theta\le e_{X_1}$ and $\theta<e_{X'}+q_{X'}$. We have $X'\ne Y$. Suppose that $X'=X$, the $b$-stack from above. If $r$ were on the $c$-side, then $r\neq\kappa$ because $e_{X_1}\ge\theta>e_W$, and $e(r)=e_{X_1}\ge\theta>e(g)$ would contradict the choice of $g$. So $r$ is on the $b$-side, and her base bundle has
$e_{X_1}\in\{e_a,e_b\}$. Since $e_{X_1}\ge\theta>e_X=e_b$, it is a $b$-token, and $\theta\le e_a$. This shows that all $\theta\in(\mu,e_Y]$ outside the interval $(\max(\mu,e_b),e_a]$ are covered by the intervals $(e_{X'},e_{X'}+q_{X'})$ with $X'\ne X,Y$. Therefore
\[ R\ge e_Y-\mu-\pos{e_a-\max(\mu,e_b)} . \]
Together with \eqref{eq:A7} this gives $1+q_Y+e_Y<E+e_b+\pos{e_a-\max(\mu,e_b)}$. If $e_a\le\max(\mu,e_b)$, the right-hand side is $E+e_b$; otherwise it is at most $E+e_a$. Both contradict \eqref{eq:A8}. So the procedure is never stuck, and \cref{prop:K1} is proved.\qed

\section{Window 2}\label{app:K2b}

In this appendix we prove \cref{prop:K2b}. For all agents $l$ let $\nu_l=U_l(t)-\rho_lv$. This is the amount of goods $b$ that $l$ needs in addition to $v$ goods $c$. So $\nu_\gamma$ is minimal among the $\nu_g$ with $g$ on the $b$-side, $W=c^vb^p$ with $p=\cceil{\nu_\gamma}$, and by \eqref{eq:H4} for $g=\gamma$ we have $f\le\nu_\gamma+\rho_\gamma$. Therefore
\[ \Lambda=f-p\le\rho_\gamma<E . \]

\step{A consequence of $(\alpha)$.} If $\Cone$ does not hold, then $h+\rho_lw<U_l(t)$ for all $l$ on the $c$-side; for $h<0$ this follows from \cref{lem:PQ}~(i). Hence by \eqref{eq:counts} $f+\rho_lv=h+\rho_lw+\by-\rho_l\bx<U_l(t)+1$, that is,
\begin{equation}\label{eq:B9}
 f-1+\rho_lv<U_l(t)\qquad\text{for all $l$ on the $c$-side.}
\end{equation}

\step{The window is valid.} We show that nobody objects to $W$. If $l$ is poor, then $\tr lW=\rho_l(v-1)+p\le\rho_l(v-1)+f\le U_l(t)$ by \eqref{eq:H4}. If $l$ is flexible and $p\ge1$, then $\tr lW=\rho_lv+p-1<\rho_lv+\nu_\gamma\le U_l(t)$. If $l$ is flexible and $p=0$, then $\tr lW=\rho_l(v-1)\le U_l(t)$ by \eqref{eq:H4}. Now let $l$ be on the $c$-side. If $p\ge1$, then $\tr lW=\rho_lv+p-1$. In case $(\alpha)$ this is
smaller than $U_l(t)$ by \eqref{eq:B9}, and in case $(\beta)$ because $p-1<\nu_\gamma<\nu_l$. If $p=0$, then $\tr lW=\rho_l(v-1)$. In case $(\alpha)$ this is smaller than $U_l(t)$ by \eqref{eq:B9}, because $\rho_l>1$ and $f\ge0$. In case $(\beta)$ we have $U_l(t)-\rho_l(v-1)=\nu_l+\rho_l>\nu_\gamma+\rho_\gamma\ge f\ge0$.

\step{The covering lemma.} By assumption a good $c$ is due at time $t$, for a common agent or for the virtual token. The bundle of this agent, or the bundle $ac^{\bx}$ of $l_0$, has price exactly $t$. We call it $X_0$. For base bundles $X\ne W$ let $e_X=\pi(X)-t\ge0$; in particular $e_{X_0}=0$. For $W$ let $e_W=p-\nu_\gamma\ge0$. This means
\[ V_\gamma(W)=U_\gamma(t)+e_W . \]
We check condition \eqref{eq:cover-cond}. Suppose that the procedure is stuck. Let $r$ be the base owner of $X$, and suppose that she uses $X'$ with $e_{X'}<e_X$.
\begin{itemize}
\item If $X,X'\ne W$, then \eqref{eq:cover-cond} follows from \cref{lem:level,lem:price} as in the proof of \cref{prop:one}.
\item If $X=W$, then $r=\gamma$ and $\lambda_\gamma=1$, and $V_\gamma(X')\le t+e_{X'}+u_\gamma=V_\gamma(W)-(e_W-e_{X'})$.
\item If $X'=W$ and $r$ is on the $b$-side, then $\nu_r\ge\nu_\gamma$ and $V_r(W)=U_r(t)+p-\nu_r\le U_r(t)+e_W$. Since $V_r(X)=U_r(t)+e_X$, this is \eqref{eq:cover-cond}.
\item If $X'=W$ and $r$ is on the $c$-side, then in case $(\beta)$ we have $\nu_r>\nu_\gamma$ and $V_r(X)=U_r(t)+\lambda_re_X\ge U_r(t)+e_X$, so \eqref{eq:cover-cond} holds as before. In case $(\alpha)$ this situation does not occur: as long as goods are left over, $W$ contains at most $f-1$ goods $b$, so by \eqref{eq:B9} its value for $r$ is smaller than $U_r(t)$. By \cref{lem:uses} $r$ does not use $W$.
\end{itemize}

\step{The procedure is not stuck.} The bundle $W$ is not blocked: an agent $l$ who does not see it is poor, and $W$ with one more good $b$ contains at most $f$ goods $b$, so its trimmed value is at most $\rho_l(v-1)+f\le U_l(t)$ by \eqref{eq:H4}. If the procedure is stuck, let $Y$ be a source with minimal $e_Y$. Then $Y\ne W$, and $1+q_Y+e_Y>E$ by \cref{lem:blocked}. \Cref{lem:cover} gives
\[ \Lambda\ge1+q_Y+\sum_{X\ne Y}q_X\ge1+q_Y+e_Y>E , \]
which contradicts $\Lambda<E$. This proves \cref{prop:K2b}.\qed

\section{The cases of an exchange event}\label{app:table}

In this appendix we prove \cref{prop:exchange}, assuming \cref{prop:K1,prop:K2b,prop:last}. We use the notation of \cref{sec:exchange}; $l$ always denotes an agent on the $c$-side and $g$ an agent on the $b$-side. The question who can object to the bundle $W$ of window~1 has been answered in \cref{lem:valid}.

We will use the following remark without further mention. Suppose that $\Cone$ holds at some moment. Then $h\ge0$ and $w\ge1$ and $v\geq0$ by \cref{lem:short}, and also $f\ge h\ge0$. So if $\Conem$ does not hold at this moment, or ends tightly at it, then \eqref{eq:H2} holds; and if $\Ctwo$ does not hold at this moment, or ends tightly at it, then
\eqref{eq:H3} holds.

\begin{proofof}{\cref{prop:exchange}}
Let $m_1$ and $m_2$ be the last moments at which $\Conem$ and $\Ctwo$ hold, respectively. In both cases let $t$ be the level.

\step{Case A: $m_2$ is earlier than $m_1$.} Let $f_0,h_0,w_0,v_0,\by_0$ be the numbers at the moment $m_1$. We use window~1 at the moment $m_1$ if $\Conem$ ends tightly, and right after the purchase that destroys $\Conem$ otherwise. Let $f,h,w,v,\by$ be the numbers at the moment of
the window. A virtual purchase of $c$ does not affect $\Conem$, so $\bx$ is the same at both moments.

\emph{$\Cone$ holds.} Let $l_1$ be an agent with $h_0+\rho_{l_1}(w_0-1)\ge U_{l_1}(t)$. If $\Conem$ ends tightly, there is nothing to show. If it is destroyed by a purchase of $b$, for a common agent or for the virtual token, then $h=h_0-1\ge0$ by \cref{lem:short}, $w=w_0$ and
$h+\rho_{l_1}w=h_0+\rho_{l_1}(w_0-1)+\rho_{l_1}-1>U_{l_1}(t)$. If it is destroyed by a purchase of $c$, then $h=h_0$, $w=w_0-1$ and $h+\rho_{l_1}w\ge U_{l_1}(t)$.

So \eqref{eq:H2} and \eqref{eq:H3} hold by the remark above, because $\Ctwo$ does not hold any more. At the moment $m_1$ condition $\Cone$ holds as well and $\Ctwo$ does not, so
\begin{equation}\label{eq:A1}
 f_0+\rho_gv_0<U_g(t)\qquad\text{for all } g .
\end{equation}

\emph{The window is valid.} By \cref{lem:valid} we only have to consider a flexible agent $g$ in the case $p\ge1$. If $\Conem$ ends tightly or is destroyed by a purchase of $b$, then $w=w_0$ and
$p-1<U_\kappa(t)-\rho_\kappa w\le U_{l_1}(t)-\rho_{l_1}w_0\le h_0-\rho_{l_1}<h_0-E$. Since $h_0+\rho_gw_0=f_0+\rho_gv_0+\rho_g\bx-\by_0$, we get from \eqref{eq:A1} and \eqref{eq:counts}
\[ \rho_gw+p-1<U_g(t)+\rho_g\bx-\by_0-E<U_g(t)+\rho_g(\bx-1)-\by_0\le U_g(t). \]
If $\Conem$ is destroyed by a purchase of $c$, then $w=w_0-1$ and $p\le h=h_0$, so
\[ \rho_gw+p-1\le h_0+\rho_gw_0-\rho_g-1<U_g(t)+\rho_g(\bx-1)-\by_0-1<U_g(t). \]
So $g$ does not object, and \cref{prop:K1} applies.

\step{Case A$'$: $m_1=m_2$, and $\Conem$ and $\Ctwo$ are destroyed by the same purchase of a good $c$.} The virtual purchases of $c$ do not affect $\Conem$, so a common agent buys a good $c$. Let $f,h,w,v$ be the numbers after the purchase. As in case~A, $\Cone$ holds after the purchase, and so do \eqref{eq:H2} and \eqref{eq:H3}. If
window~1 is valid after the purchase, we use it. Otherwise by \cref{lem:valid} there is a flexible agent $g$ with
\begin{equation}\label{eq:inv}
 U_g(t)-\rho_gw<p-1<U_\kappa(t)-\rho_\kappa w\le U_l(t)-\rho_lw\qquad\text{for all } l .
\end{equation}
If $\bx=0$, then $v=w$ and \eqref{eq:H3} gives $\rho_gw+p-1\le\rho_gw+f-1<U_g(t)$, a contradiction. So $\bx\ge1$. We use window~2 \emph{before} the purchase. There $\Ctwo$ holds and a good $c$ is due, and the number of goods $c$ that are left for this window is $v_0=v+1=w+1-\bx$, which is at least $1$ by \cref{lem:short}. Condition
\eqref{eq:H4} for the moment before the purchase is the same as \eqref{eq:H3} after the purchase. Finally, $(\beta)$ holds because, by \eqref{eq:inv},
\begin{align*}
 U_l(t)-\rho_lv_0&=U_l(t)-\rho_lw+\rho_l(\bx-1)>U_g(t)-\rho_gw+\rho_g(\bx-1)\\
 &=U_g(t)-\rho_gv_0\ge U_\gamma(t)-\rho_\gamma v_0 .
\end{align*}
So \cref{prop:K2b} applies.

\step{Case B: all other cases.} Then either $m_1$ is earlier than $m_2$, or $m_1=m_2$ and both conditions end tightly, or $m_1=m_2$ and both are destroyed by the same purchase of a good $b$. (Whether a condition ends tightly or is destroyed only depends on whether a purchase is due at its last moment.) From now on let
$f,h,w,v,\by,\bx$ be the numbers at the moment $m_2$.

\step{B1: $\Ctwo$ ends tightly.} Then \eqref{eq:H3} holds, with equality for some agent $\gamma$. We consider window~3 with this $\gamma$. An agent $g$ on the $b$-side does not object, because $V_g(c^vb^f)=f+\rho_gv\le U_g(t)$. So suppose that an agent $l$ on the $c$-side objects. If $f=0$, then $h\le0$ and $V_l(c^vb^f)\le\rho_lw<U_l(t)$ by
\cref{lem:PQ}, a contradiction. So $f\ge1$, and for $l$ a good $b$ is the cheapest good, that is,
\begin{equation}\label{eq:obj}
 f-1+\rho_lv>U_l(t).
\end{equation}
Using $f=h+\by$, $v=w-\bx$ and \eqref{eq:counts} we get
\begin{equation}\label{eq:obj2}
 h+\rho_lw=f+\rho_lv+\rho_l\bx-\by>U_l(t)+1+\rho_l\bx-\by\ge U_l(t).
\end{equation}
By \cref{lem:PQ}~(i) this implies $h\ge1$. So $\Cone$ holds at the moment $m_2$. By the remark \eqref{eq:H2} holds as well, and we can use window~1 at the same moment if it is valid. Let $g$ be flexible and $p\ge1$. By the choice of $\kappa$ and \eqref{eq:obj}
\begin{equation}\label{eq:pbound}
 p-1<U_l(t)-\rho_lw<f-1+\rho_lv-\rho_lw=f-1-\rho_l\bx\le f-1-\rho_g\bx ,
\end{equation}
so $\rho_gw+p-1<f-1+\rho_gv<U_g(t)$ by \eqref{eq:H3}, and $g$ does not object.

\step{B2: $\Ctwo$ is destroyed by a common agent who buys $c$.} By \cref{lem:short} $v\ge1$. After the purchase $\Ctwo$ does not hold, although $f\ge0$ and $v-1\ge0$. So \eqref{eq:H4} holds at the moment $m_2$. If $\Cone$ does not hold at this moment, we use window~2 with~$(\alpha)$. Suppose that $\Cone$ holds. Since $\Conem$ has ended before, \eqref{eq:H2} holds. If window~1
is valid at the moment $m_2$, we can use it by the second alternative in \cref{prop:K1}. If it is not valid, then by \cref{lem:valid} a flexible agent $g$ objects. We show that $(\beta)$ holds; then we use window~2.

If $p\ge1$, then \eqref{eq:inv} holds. Adding $\rho_g\bx\le\rho_l\bx$ we get $U_g(t)-\rho_gv<U_l(t)-\rho_lv$ for all $l$, and this implies $(\beta)$. If $p=0$, then $g$ objects because $\rho_g(w-1)>U_g(t)$. By \eqref{eq:H4} $\rho_g(v-1)\le U_g(t)$, so $v<w$ and $\bx\ge1$. By \eqref{eq:H2} we have
$U_l(t)\ge\rho_l(w-1)$ and therefore
\[ U_l(t)-\rho_lv\ge\rho_l(\bx-1)\ge\rho_g(\bx-1)=\rho_g(w-1)-\rho_gv>U_g(t)-\rho_gv\qquad\text{for all } l, \]
which implies $(\beta)$.

\step{B3: $\Ctwo$ is destroyed by the virtual purchase of $c$.} Again $v\ge1$, and \eqref{eq:H4} holds at the moment $m_2$. The purchase does not change $h$ and $w$, so it does not affect $\Cone$ and $\Conem$. If $\Cone$ does not hold, we use window~2 with $(\alpha)$ at the moment $m_2$. If $\Cone$ holds, then after the purchase $\Cone$, \eqref{eq:H2} and \eqref{eq:H3} hold. If window~1 is valid after the purchase, we use it. Otherwise by
\cref{lem:valid} we have \eqref{eq:inv} for some flexible $g$. The numbers in \eqref{eq:inv} are not affected by the purchase, so we can add $\rho_g\bx\le\rho_l\bx$ with the value of $\bx$ at the moment $m_2$. As in B2 we obtain $(\beta)$ and use window~2 at the moment $m_2$.

\step{B4: $\Ctwo$ is destroyed by a purchase of $b$.} The virtual purchases of $b$ do not affect $\Ctwo$, so a common agent buys $b$. By \cref{lem:short} $f\ge1$. After the purchase $\Ctwo$ does not hold, so
\begin{equation}\label{eq:B4}
 f-1+\rho_gv<U_g(t)\qquad\text{for all } g .
\end{equation}
Also $\Conem$ does not hold after the purchase. We consider window~3 at the moment $m_2$, before the purchase. Flexible agents do not object by \eqref{eq:B4}.

\emph{Suppose that an agent $l$ on the $c$-side objects.} Then \eqref{eq:obj} holds, and as in B1 we obtain \eqref{eq:obj2}, $h\ge1$ and $\Cone$ at the moment $m_2$.

First suppose that $\Cone$ still holds after the purchase. We use window~1 after the purchase. There the numbers of goods $b$ are $f-1$ and $h-1$, and \eqref{eq:H2} and \eqref{eq:H3} hold because $\Conem$ and $\Ctwo$ do not hold any more. The window is valid: let $p\ge1$ be the number for this window. The first two inequalities in \eqref{eq:pbound} do not depend on
the purchase, so $\rho_gw+p-1<f-1+\rho_gv<U_g(t)$ for flexible agents $g$ by \eqref{eq:B4}.

Now suppose that $\Cone$ does not hold after the purchase. As $h-1\ge0$, this means
\begin{equation}\label{eq:C1fails}
 h-1+\rho_{l'}w<U_{l'}(t)\qquad\text{for all agents } l' \text{ on the $c$-side.}
\end{equation}
We use window~1 before the purchase. By \eqref{eq:C1fails} for $l'=\kappa$ we have $p>h-1$, so $p=h$, and all goods are handed out at once. It remains to show that nobody objects to $W=c^wb^h$. By \cref{lem:short} $w\ge1$. For $l'$ on the $c$-side we have $\tr{l'}W=\rho_{l'}w+h-1<U_{l'}(t)$. Subtracting \eqref{eq:C1fails} for $l'=l$ from \eqref{eq:obj} we get
$0<f-h+\rho_l(v-w)=\by-\rho_l\bx$, so $\by>\rho_l\bx\ge\bx$ and hence $\by\ge\bx+1$. For a flexible agent $g$
\[ \tr gW=\rho_gw+h-1=(f-1+\rho_gv)+\rho_g\bx-\by<U_g(t)+\rho_l\bx-\by<U_g(t) , \]
and for a poor agent $i$
\[ \tr iW=\rho_i(w-1)+h=(f-1+\rho_iv)+1-\by+\rho_i(\bx-1)<U_i(t), \]
because $1+\rho_i(\bx-1)\le\max(1,\bx)\le\by$.

\emph{Suppose that no agent on the $c$-side objects.} If nobody objects at all, window~3 solves the problem. Otherwise some poor agent $k$ objects to $c^vb^f$. By \eqref{eq:B4} $f-1<U_k(t)$, so $v\ge1$, and the objection means $f+\rho_k(v-1)>U_k(t)$. This is \eqref{eq:W3}. Moreover \eqref{eq:B4} is \eqref{eq:W1}, and \eqref{eq:W2} holds because nobody on the $c$-side objects.
So \cref{prop:last} applies.
\end{proofof}

\section{The formal statement and how to check it}\label{app:statement}

\subsection{Definitions}

The statement of the main theorem in \cref{sec:lean} depends on the following definitions and on nothing else outside of Mathlib. Here \lean{N} is a finite type of agents and \lean{G} a finite type of goods.
\begin{lstlisting}
def bundle (owner : G $\to$ N) (j : N) : Finset G :=
  univ.filter (fun g => owner g = j)

def val (v : N $\to$ G $\to$ $\mathbb{R}$) (owner : G $\to$ N) (i j : N) : $\mathbb{R}$ :=
  $\sum$ g $\in$ bundle owner j, v i g

abbrev Goods {k : $\mathbb{N}$} (sizes : Fin k $\to$ $\mathbb{N}$) := $\Sigma$ c : Fin k, Fin (sizes c)
\end{lstlisting}
So \lean{bundle owner j} is the set of goods of agent $j$, \lean{val v owner i j} is the value of the bundle of $j$ for $i$, and \lean{Goods sizes} is the disjoint union of sets with \lean{sizes c} elements, one for each type $c$. The property \EFXo{} is defined by
\begin{lstlisting}
def IsEFX0 (v : N $\to$ G $\to$ $\mathbb{R}$) (owner : G $\to$ N) : Prop :=
  $\forall$ i j, i $\ne$ j $\to$ $\forall$ g, owner g = j $\to$
    val v owner i j - v i g $\le$ val v owner i i
\end{lstlisting}
The second theorem is the following.
\begin{lstlisting}
theorem EFX.Clock.three_types_goods {n : $\mathbb{N}$} (hn : 0 < n)
    {G : Type*} [Fintype G] (v : Fin n $\to$ G $\to$ $\mathbb{R}$) (hv : $\forall$ i g, 0 $\le$ v i g)
    ($\tau$ : G $\to$ Fin 3) (h$\tau$ : $\forall$ g g', $\tau$ g = $\tau$ g' $\to$ $\forall$ i, v i g = v i g') :
    $\exists$ owner : G $\to$ Fin n, IsEFX0 v owner
\end{lstlisting}

\subsection{Checking the proof}

The folder \lean{formal} of the sources contains the 27 modules and the files that fix the versions of Lean and Mathlib; the script \lean{scripts/check\_lean.py} runs the checks described below. With an installation of the Lean version manager \lean{elan}, the commands
\begin{lstlisting}
cd formal
lake exe cache get
lake build
\end{lstlisting}
download the compiled version of Mathlib and build the proof. The axioms can be displayed by adding the line
\begin{lstlisting}
#print axioms EFX.Clock.three_types
\end{lstlisting}
to a file that imports \lean{Formal.ThreeTypes}.

The file \lean{formal/Challenge.lean} consists of the definitions above and the two theorems, with \lean{sorry} in place of the proofs, and imports only Mathlib. So this file is all that has to be read. The command \lean{lake comparator}, which is part of the Lean toolchain, compares it with the proof: the two statements must be the same, only the three standard axioms may be used, and the kernel must accept the proof.

The script (\lean{python3 scripts/check\_lean.py}, in the main folder) performs the following checks:
\begin{enumerate}
\item it determines the modules on which the theorem depends, and checks that they only import each other and Mathlib;
\item it checks that both theorems use no axioms other than the three standard axioms named in \cref{sec:lean};
\item it replays the compiled modules with \lean{leanchecker};
\item it exports both theorems with all their dependencies and lets \lean{nanoda} and \lean{con-leche} check the result; both programs must report that they have checked as many declarations as expected;
\item as a test of the procedure itself, it checks that a damaged proof, a proof with \lean{sorry}, and a proof with an additional axiom are rejected.
\end{enumerate}
In our run of this script all checks were passed. The exported file has 237 megabytes; its SHA-256 hash is given in the file \lean{formal/README.md} of the sources, so that readers can compare their own export with ours. 
This paper belongs to version \lean{v1.0.0} of the sources, which is available at
\begin{center}\url{https://github.com/Weittgenstein/efx-three-types-lean/releases/tag/v1.0.0}.\end{center}

\bibliographystyle{alphaurl}
\bibliography{refs}

\newcommand{\etalchar}[1]{$^{#1}$}
\begin{thebibliography}{AMM{\etalchar{+}}26a}

\bibitem[AAA{\etalchar{+}}26]{AAAHST26}
Mahyar Afshinmehr, Georgios Amanatidis, Arash Ashuri, Vishwa {Prakash HV}, Christodoulos Santorinaios, and Nicholas Teh.
\newblock $1/\sqrt{2}$-{EFX} allocations exist, 2026.
\newblock arXiv:2611.41829.

\bibitem[ABFR{\etalchar{+}}21]{ABFHV21}
Georgios Amanatidis, Georgios Birmpas, Aris Filos-Ratsikas, Alexandros Hollender, and Alexandros~A. Voudouris.
\newblock Maximum {N}ash welfare and other stories about {EFX}.
\newblock {\em Theoretical Computer Science}, 863:69--85, 2021.
\newblock \href {https://doi.org/10.1016/j.tcs.2021.02.020} {\path{doi:10.1016/j.tcs.2021.02.020}}.

\bibitem[AFM26]{AFM26}
Eyad Alkassar, Mahmoud Fouz, and Kurt Mehlhorn.
\newblock Complete {EFX} allocations exist for four additive agents and up to nine goods, 2026.
\newblock arXiv:2608.08590.

\bibitem[ALRS23]{ALRS23}
Haris Aziz, Jeremy Lindsay, Angus Ritossa, and Mashbat Suzuki.
\newblock Fair allocation of two types of chores.
\newblock In {\em Proceedings of the 2023 International Conference on Autonomous Agents and Multiagent Systems (AAMAS)}, pages 143--151, 2023.
\newblock Full version: arXiv:2211.00879.

\bibitem[AMM{\etalchar{+}}26a]{AMMMSSW26}
Hannaneh Akrami, Simon Mackenzie, Alexander Mayorov, Kurt Mehlhorn, Shreyas Srinivas, Mashbat Suzuki, and Christoph Weidenbach.
\newblock {EFX} need not exist, 2026.
\newblock arXiv:2604.18216, version 4.

\bibitem[{amm}26b]{nanoda}
{ammkrn}.
\newblock nanoda\_lib: an external type checker for {L}ean 4.
\newblock \url{https://github.com/ammkrn/nanoda_lib}, 2026.

\bibitem[AMN20]{AMN20}
Georgios Amanatidis, Evangelos Markakis, and Apostolos Ntokos.
\newblock Multiple birds with one stone: Beating 1/2 for {EFX} and {GMMS} via envy cycle elimination.
\newblock {\em Theoretical Computer Science}, 841:94--109, 2020.
\newblock \href {https://doi.org/10.1016/j.tcs.2020.07.006} {\path{doi:10.1016/j.tcs.2020.07.006}}.

\bibitem[Ata26]{Ata26}
Tohid Atashbar.
\newblock {EFX} allocations for three types of goods: exact certificates for four agents up to 15 goods, five agents up to 12 goods and six agents up to 10 goods, 2026.
\newblock Preprint, version 1.1, doi:10.5281/zenodo.24671958.

\bibitem[BKV18]{BKV18}
Siddharth Barman, Sanath~Kumar Krishnamurthy, and Rohit Vaish.
\newblock Finding fair and efficient allocations.
\newblock In {\em Proceedings of the 2018 ACM Conference on Economics and Computation (EC)}, pages 557--574, 2018.
\newblock Full version: arXiv:1707.04731.
\newblock \href {https://doi.org/10.1145/3219166.3219176} {\path{doi:10.1145/3219166.3219176}}.

\bibitem[Bra26]{Bra26}
J.~Bratby.
\newblock Envy-free up to any good with five more goods than agents.
\newblock Manuscript and {L}ean proof, \url{https://github.com/jb11206/EFX_five-more-goods-than-agents}, 2026.

\bibitem[CGM24]{CGM24}
Bhaskar~Ray Chaudhury, Jugal Garg, and Kurt Mehlhorn.
\newblock {EFX} exists for three agents.
\newblock {\em Journal of the ACM}, 71(1):1--27, 2024.
\newblock \href {https://doi.org/10.1145/3616009} {\path{doi:10.1145/3616009}}.

\bibitem[CKM{\etalchar{+}}19]{CKMPSW19}
Ioannis Caragiannis, David Kurokawa, Herv{\'e} Moulin, Ariel~D. Procaccia, Nisarg Shah, and Junxing Wang.
\newblock The unreasonable fairness of maximum {N}ash welfare.
\newblock {\em ACM Transactions on Economics and Computation}, 7(3):1--32, 2019.
\newblock \href {https://doi.org/10.1145/3355902} {\path{doi:10.1145/3355902}}.

\bibitem[CWW26]{CWW26}
Guanyu Cui, Zihe Wang, and Zhewei Wei.
\newblock The exact threshold for {EFX} with monotone valuations, 2026.
\newblock arXiv:2612.20620.

\bibitem[DDIS26]{DDIS26}
Vladimir Davidiuk, Yuriy Dementiev, Artur Ignatiev, and Danil Sagunov.
\newblock {EFX} and {PO} allocation exists for two types of goods.
\newblock In {\em Proceedings of the AAAI Conference on Artificial Intelligence}, volume 40(20), pages 16795--16802, 2026.
\newblock Journal version: Efficient constructions of {EFX} allocations for two types of indivisible goods, Journal of Artificial Intelligence Research 87, 2026, doi:10.1613/jair.1.22553.
\newblock \href {https://doi.org/10.1609/aaai.v40i20.38723} {\path{doi:10.1609/aaai.v40i20.38723}}.

\bibitem[dMU21]{dMU21}
Leonardo de~Moura and Sebastian Ullrich.
\newblock The {L}ean 4 theorem prover and programming language.
\newblock In {\em Automated Deduction -- CADE 28}, Lecture Notes in Computer Science, pages 625--635, 2021.
\newblock \href {https://doi.org/10.1007/978-3-030-79876-5_37} {\path{doi:10.1007/978-3-030-79876-5_37}}.

\bibitem[GM23]{GM23}
Jugal Garg and Aniket Murhekar.
\newblock Computing fair and efficient allocations with few utility values.
\newblock {\em Theoretical Computer Science}, 962:113932, 2023.
\newblock \href {https://doi.org/10.1016/j.tcs.2023.113932} {\path{doi:10.1016/j.tcs.2023.113932}}.

\bibitem[GMP25]{GMP25}
Egor Gagushin, Marios Mertzanidis, and Alexandros Psomas.
\newblock On the existence of fair allocations for goods and chores under dissimilar preferences, 2025.
\newblock arXiv:2511.03810.

\bibitem[GMV23]{GMV23}
Pranay Gorantla, Kunal Marwaha, and Santhoshini Velusamy.
\newblock Fair allocation of a multiset of indivisible items.
\newblock In {\em Proceedings of the 2023 Annual ACM-SIAM Symposium on Discrete Algorithms (SODA)}, pages 304--331, 2023.
\newblock Full version: arXiv:2202.05186.
\newblock \href {https://doi.org/10.1137/1.9781611977554.ch13} {\path{doi:10.1137/1.9781611977554.ch13}}.

\bibitem[HT26]{HT26}
Wentao He and Biaoshuai Tao.
\newblock {EFX} for additive chores: Nonexistence, {P}areto incompatibility, and bi-valued existence, 2026.
\newblock arXiv:2606.08872, version 3. Accepted at SODA 2027.

\bibitem[{lea}26]{conleche}
{leanprover}.
\newblock con-leche: an external {L}ean checker with a proof of consistency.
\newblock \url{https://github.com/leanprover/con-leche}, 2026.

\bibitem[Li26]{Li26}
Yaqiao Li.
\newblock {EFX} exists for four agents along a cycle or at most ten goods, 2026.
\newblock arXiv:2612.36871.

\bibitem[Lin26a]{Lin26b}
Evan Lin.
\newblock {EFX}$_0$ allocations with at most four relevant goods.
\newblock Manuscript and {L}ean proof, \url{https://github.com/evanlin23/efx0-four-goods-proof}, 2026.

\bibitem[Lin26b]{Lin26a}
Evan Lin.
\newblock {EFX}$_0$ allocations with at most three relevant goods.
\newblock Manuscript and {L}ean proof, \url{https://github.com/evanlin23/efx0-three-goods-proof}, 2026.

\bibitem[LMMS04]{LMMS04}
Richard~J. Lipton, Evangelos Markakis, Elchanan Mossel, and Amin Saberi.
\newblock On approximately fair allocations of indivisible goods.
\newblock In {\em Proceedings of the 5th ACM Conference on Electronic Commerce (EC)}, pages 125--131, 2004.
\newblock \href {https://doi.org/10.1145/988772.988792} {\path{doi:10.1145/988772.988792}}.

\bibitem[LO26]{LO26}
Evan Lin and Gerald Osterhaus.
\newblock Strong {EFX} allocations for 2-relevant agents: {L}ean 4 formalization, 2026.
\newblock Version 1.2.0, doi:10.5281/zenodo.22926398.

\bibitem[LZ26]{LZ26}
Hui Liu and Zhijie Zhang.
\newblock Revisiting fair and efficient allocations for bivalued goods, 2026.
\newblock arXiv:2604.08345.

\bibitem[Mah23]{Mah23}
Ryoga Mahara.
\newblock Existence of {EFX} for two additive valuations.
\newblock {\em Discrete Applied Mathematics}, 340:115--122, 2023.
\newblock \href {https://doi.org/10.1016/j.dam.2023.06.035} {\path{doi:10.1016/j.dam.2023.06.035}}.

\bibitem[Mah24]{Mah24}
Ryoga Mahara.
\newblock Extension of additive valuations to general valuations on the existence of {EFX}.
\newblock {\em Mathematics of Operations Research}, 49(2):1263--1277, 2024.
\newblock \href {https://doi.org/10.1287/moor.2022.0044} {\path{doi:10.1287/moor.2022.0044}}.

\bibitem[{Nak}26]{Uma26}
{Nakamoto Umaru}.
\newblock efx-goods-lean, 2026.
\newblock Lean library, version 1.0.0, doi:10.5281/zenodo.24852984.

\bibitem[Pen26]{Peng26}
Xuyang Peng.
\newblock Which goods must be abundant to guarantee fair division?
\newblock Hexagon preprint 2612.00534, version 1, \url{https://hexagonmath.org/2612.00534v1}, 2026.

\bibitem[PGNV25]{HGNV25}
Vishwa {Prakash HV}, Pratik Ghosal, Prajakta Nimbhorkar, and Nithin Varma.
\newblock {EFX} exists for three types of agents.
\newblock In {\em Proceedings of the 26th ACM Conference on Economics and Computation (EC)}, pages 101--128, 2025.
\newblock Full version: arXiv:2410.13580.
\newblock \href {https://doi.org/10.1145/3736252.3742509} {\path{doi:10.1145/3736252.3742509}}.

\bibitem[PR20]{PR20}
Benjamin Plaut and Tim Roughgarden.
\newblock Almost envy-freeness with general valuations.
\newblock {\em SIAM Journal on Discrete Mathematics}, 34(2):1039--1068, 2020.
\newblock \href {https://doi.org/10.1137/19M124397X} {\path{doi:10.1137/19M124397X}}.

\bibitem[{Pra}26]{PHVlean26}
Vishwa {Prakash HV}.
\newblock A {L}ean formalisation of complete $\alpha$-{EFX} allocations.
\newblock \url{https://github.com/severus-tux/alpha_efx_lean}, 2026.

\bibitem[{The}20]{mathlib20}
{The mathlib Community}.
\newblock The {L}ean mathematical library.
\newblock In {\em Proceedings of the 9th ACM SIGPLAN International Conference on Certified Programs and Proofs (CPP)}, pages 367--381, 2020.
\newblock \href {https://doi.org/10.1145/3372885.3373824} {\path{doi:10.1145/3372885.3373824}}.

\end{thebibliography}
\end{document}